\documentclass[12pt]{article}

\usepackage{amsmath, amsthm, amsfonts, amssymb, bm}
\usepackage{algorithm, algpseudocode}
\usepackage{graphicx, subcaption, epstopdf}
\usepackage{float, caption}
\usepackage{hyperref, xcolor, tabularx, multirow, booktabs, enumitem, natbib, comment}
\usepackage{placeins}
\def\spacingset#1{\renewcommand{\baselinestretch}%
{#1}\small\normalsize} \spacingset{1}
\newtheorem{theorem}{Theorem}
\newtheorem{assumption}{Assumption}
\newtheorem{lemma}{Lemma}

\newtheorem{proposition}{Proposition}

\newtheorem{definition}{Definition}

\newcommand{\E}{\mathbb{E}}

\newcommand{\HS}{\mathrm{HS}}

\def\outline{\noindent {\bf Proof outline: }}
\def\proofhead{\noindent {\bf Proof: }}
\def\eop{\hfill {\large $\Box$}}

\begin{document}

%%%%%%%%%%%%%%%%%%%%%%%%%%%%%%%%%%%%%%%%%%%%%%%%%%%%%%%%%%%%%%%%%%%%%%%%%%%%%%
\title{\Large{\textbf{Conditional Graphical Modeling of Multivariate Cox Processes}}}
\author{
\bigskip
\large{Jasen Zhang$^{1}$\thanks{Funding for this work was provided by the NIH R00AG068602 (TJZ), NIH UH3NS140730 (LL), NSF DMS-2610413 (LL), NSF DMS-2610414 (KYL), and grants from the Cure Alzheimer's Fund (TJZ/AJH), the Kavli Foundation (TJZ/AJH), and the Karen Toffler Charitable Trust (TJZ/AJH). JZ and SX are co-first authors.}\phantom{\textsuperscript{$\ast$}}, Shuoxun Xu$^{2}$, Kuang-Yao Lee$^{3}$,} \\
\large{Theodore J. Zwang$^{4}$, Andrew J. Holbrook$^{1}$\thanks{Corresponding author: Andrew J. Holbrook, aholbroo@g.ucla.edu.}\phantom{\textsuperscript{$\dagger$}}, and Lexin Li$^{2}$} \\
\normalsize{$^{1}$\textit{University of California, Los Angeles}, $^{2}$\textit{University of California, Berkeley},} \\
\normalsize{$^{3}$\textit{Temple University}, and $^{4}$\textit{Massachusetts General Hospital}} \\
}
\date{}
\maketitle

\spacingset{1}
\begin{abstract}
Replicated multivariate point process data with subject-level covariates arise in longitudinal experiments, such as multiregion spike trains recorded weekly from aging mice. A central question is how the dependence among the processes varies with the covariates. However, existing graphical models for replicated point processes estimate a single graph, while covariate-dependent graphical models require directly observed variables. In this article, we propose a conditional graphical model for replicated multivariate Cox processes, in which the log-intensities are jointly Gaussian given the covariates, and their conditional precision operator encodes the graph at each covariate value. Although the intensities are unobserved, the conditional covariance of their logarithms is determined by first- and second-order intensity moments, which can be estimated from the event times. We estimate these moments by kernel smoothing over event times and continuous covariates, and obtain the graph by blockwise thresholding in truncated Karhunen-Loève coordinates. We establish convergence rates for the moment and operator estimators and selection consistency for the estimated graph. Simulations demonstrate that the proposed method accurately recovers graphs with smoothly varying dependence structures. An application to longitudinal spike train data from tauopathy and wild-type mice illustrates how neuronal functional connectivity evolves with age and varies with behavioral state.
\end{abstract}
\bigskip

\noindent{\bf Key Words:} Functional graphical model; Kernel smoothing; Neural spike trains; Poisson process; Precision operator.

\newpage
\spacingset{1}

%%%%%%%%%%%%%%%%%%%%%%%%%%%%%%%%%%%%%%%%%%%%%%%%%%%%%%%%%%%%%%%%%%%%%%%%%%%%%%
\section{Introduction}
\label{sec:introduction}

Recent advances in neural recording technologies have made it possible to record the spiking activity of individual neurons simultaneously across multiple brain regions and to track their activity over weeks or even months \citep{fu2016stable,chung2019high,hong2019novel,steinmetz2021neuropixels}. These technologies offer an unprecedented opportunity to study not only how neurons interact with one another at a given time, but also how their interactions evolve over extended periods. Such an opportunity is particularly valuable for studying neurodegenerative diseases, such as Alzheimer's disease and related dementias, whose pathological changes accumulate over long time courses and involve multiple connected brain regions \citep{braak1991neuropathological,palop2010amyloid,busche2019tau}. Whereas a lack of longitudinal data has long complicated the study of disease trajectories \citep{jack2013tracking}, longitudinal recordings at the single-neuron level now permit us to investigate how the organization of neural networks changes as the disease progresses. This development, in turn, calls for new statistical methods that can characterize the evolution of neuronal connectivity from repeated recordings of spike trains.

Our study is motivated by a longitudinal experiment of \citet{zwang2025tau}, who used flexible mesh electronics to record neuronal activity in the hippocampus and entorhinal cortex of three tauopathy mice and three wild-type controls. The mice were recorded weekly from 17 to 38 weeks of age while performing a virtual reality task, with concurrent measurements of their position and velocity. Spike sorting of the electrophysiological recordings yields, for each neuron, a sequence of action potential times, or a spike train \citep{buzsaki2004large,buzsaki2012origin,harris2016improving}. Of particular scientific interest is how functional connectivity among the neurons within and across the two brain regions changes with age, whether the connectivity differs between running and resting at the same age, and whether the patterns of change differ between tauopathy and wild-type mice. In contrast to cross-sectional comparisons of different ages or disease stages, these recordings allow us to examine the evolution of connectivity within individual animals.

Statistically, the data take the form of replicated multivariate point processes accompanied by covariates. In our motivating example, each short recording window provides a replicate of the joint spike trains of the recorded neurons, together with the age and behavioral state of the mouse. Similar data also arise in electronic health records, where time-stamped clinical events are accompanied by patient characteristics \citep{afshar2020taste,ageno2023acquisition,choi2016doctor}, as well as in seismology, finance, and social interaction networks \citep{adelfio2021including,hawkes2018hawkes,cho2013latent}. Our objective is to characterize the conditional dependence among the latent intensity functions of the component processes and how this dependence varies with the covariates. There are two challenges: the intensity functions, which constitute the nodes of the graph, are not directly observed, and the graph itself is no longer a single population-level object but a family of graphs indexed by the covariates.

Several lines of statistical work are relevant to this problem. First, intensity-based models of multivariate point processes, including generalized linear models for spiking activity \citep{truccolo2005point,pillow2008spatio}, latent dynamical models \citep{pandarinath2018inferring}, and multivariate Hawkes-type processes \citep{xu2016learning,chen2017multivariate,mei2017neural,zuo2020transformer}, characterize event dynamics through past events or shared latent states. Although these models can accommodate covariate effects, their dependence structures do not in general characterize the covariate-specific conditional independence among random intensity trajectories across replicates that we seek. Second, time-varying and covariate-dependent graphical models allow the conditional dependence among observed variables to change with an external index, for instance by applying the graphical lasso to a kernel-weighted covariance matrix \citep{zhou2010time}, by kernel-reweighted $\ell_1$-penalized logistic regression for binary networks \citep{kolar2010estimating}, or by letting the precision matrix depend on the covariates \citep{liu2010graph,ni2019bayesian}. Covariate-adjusted Gaussian graphical models instead place the covariates in the mean and keep a single graph \citep{yin2011sparse}. These methods are formulated for observed random vectors rather than latent random functions. Third, functional graphical models characterize conditional dependence among random functions \citep{qiao2019functional,solea2022copula,lee2023nonparametric,lee2024functional}, and \citet{lee2023conditional} further allow the functional graph to depend on covariates. These methods, however, do not address the additional layer of randomness through which the latent functions generate observed event times. Finally, closest to our work, \citet{sun2025graphical} developed a functional graphical model for replicated multivariate Cox processes, but their method estimates a single graph without accommodating covariates. None of these approaches directly addresses both challenges in our setting.

In this article, we propose a conditional graphical model for replicated multivariate Cox processes. Let $\mathbf{N}(t)=(N_1(t),\ldots,N_p(t))^\top$, $t\in[0,T]$, denote the observed counting processes with latent intensity functions $\Lambda_1(t),\ldots,\Lambda_p(t)$, and let $\mathbf{Y}=(\mathbf{Y}_c,\mathbf{Y}_d)$ denote the associated continuous and discrete covariates. In our motivating example, $N_i(t)$ counts the spikes of neuron $i$ within a recording window, $\mathbf{Y}_c$ is the age of the mouse in weeks, and $\mathbf{Y}_d$ indicates whether the mouse is running or resting. The time index $t$ thus describes the spiking activity within a window, whereas age indexes the evolution of the connectivity graph over a much longer timescale. We estimate a family of graphs separately for each mouse and compare their characteristics across genotypes. More generally, we model the log-intensity functions as jointly Gaussian conditional on $\mathbf{Y}=\mathbf{y}$ and characterize their conditional dependencies through a functional precision operator, defined as the inverse of the conditional correlation operator. Our main contributions are threefold.

First, we develop a nonparametric framework that accommodates both latent functional nodes and covariate-dependent graphs. A key obstacle is that the intensity of an individual replicate cannot in general be consistently recovered from its event times \citep{gajardo2022regression}. Building on the moment-based approach of \citet{sun2025graphical}, we use conditional Campbell-type identities to express the first- and second-order conditional intensity moments in terms of observable event-time statistics. Under the conditional log-Gaussian model, these moments identify the conditional covariance kernels of the log-intensities without requiring estimation of individual intensity trajectories or their conditional means.

Second, we develop an estimation procedure that incorporates the covariates at every stage. We estimate the conditional intensity moments by kernel smoothing over event times and continuous covariates, with stratification by discrete covariates. We then represent the estimated covariance operator in truncated Karhunen-Lo\`eve coordinates, standardize it to obtain a correlation operator, and estimate the conditional precision operator and graph through blockwise thresholding and Moore-Penrose inversion. We also develop a locally weighted generalized information criterion that selects the two thresholds at each covariate value and accounts for the effective local sample size.

Third, we establish the asymptotic properties of the estimators. We derive convergence rates for the conditional moment and covariance estimators that are uniform over the event-time domain and account for both time and covariate smoothing. At a fixed truncation level, we establish consistency of the correlation and precision operator estimators and selection consistency for the truncated graph. Moreover, under conditional partial separability, we characterize when the retained functional modes capture all the edges of the full graph, thereby establishing selection consistency for the full graph.

The rest of the article is organized as follows. Section~\ref{sec:framework} introduces the conditional log-Gaussian Cox process and the covariate-indexed graph. Section~\ref{sec:method} develops the estimation procedure, and Section~\ref{sec:theory} establishes the asymptotic properties. Sections~\ref{sec:studies} and~\ref{sec:realdata} present the simulations and the analysis of the longitudinal spike trains. Section~\ref{sec:main-discussion} discusses future work. The Supplementary Appendix collects the proofs and additional results.

%%%%%%%%%%%%%%%%%%%%%%%%%%%%%%%%%%%%%%%%%%%%%%%%%%%%%%%%%%%%%%%%%%%%%%%%%%%%%%
\vspace{-0.1in}
\section{Conditional Cox Process and Graphical Model}
\label{sec:framework}

In this section, we formulate a conditional log-Gaussian Cox process with mixed covariates and characterize the conditional dependence among the latent intensity functions at each covariate value through a functional precision operator.

%%%%%%%%%%%%%%%%%%%%%%%%%%%%%%%%%%%%%%%%%%%%%%%%%%%%%%%%%%%%%%%%%%%%%%%%%%%%%%
\vspace{-0.1in}
\subsection{Conditional log-Gaussian Cox process}
\label{subsec:clgcp}

For each replicate, we observe a $p$-dimensional counting process $\mathbf{N}(t)=(N_1(t),\ldots,N_p(t))^\top$, $t\in[0,T]$, where $N_i(t)$ counts the type-$i$ events up to time $t$. Each $N_i$ is right-continuous with left limits, starts at zero, and has almost surely finitely many jumps. A multivariate Cox process is obtained by letting the intensities be random: for a $p$-dimensional nonnegative stochastic process $\boldsymbol{\Lambda}(t)=(\Lambda_1(t),\ldots,\Lambda_p(t))^\top$, we call $\mathbf{N}$ a \emph{multivariate Cox process} with random intensity $\boldsymbol{\Lambda}$ if, conditional on the entire path $\boldsymbol{\Lambda}=\boldsymbol{\lambda}$, the components $N_1,\ldots,N_p$ are independent inhomogeneous Poisson processes on $[0,T]$ with intensity functions $\lambda_1,\ldots,\lambda_p$. In particular, $\E[N_i(b)-N_i(a)\mid\boldsymbol{\Lambda}]=\int_a^b \Lambda_i(t)\,dt$ almost surely, for every $0\le a<b\le T$ and $i=1,\ldots,p$. The Cox construction separates the randomness of event times, which is Poisson conditional on $\boldsymbol{\Lambda}$, from the heterogeneity across replicates encoded in the distribution of $\boldsymbol{\Lambda}$. The counting process $\mathbf{N}$ is observed, and the intensity $\boldsymbol{\Lambda}$ is latent. Along with $\mathbf{N}$, we observe a vector of covariates $\mathbf{Y}=(\mathbf{Y}_c,\mathbf{Y}_d)$, where $\mathbf{Y}_c\in\mathcal{Y}_c\subseteq\mathbb{R}^{q_c}$ collects continuous covariates and $\mathbf{Y}_d\in\mathcal{Y}_d$ collects discrete ones, each discrete component taking finitely many levels. Given independent replicates of $(\mathbf{N},\mathbf{Y})$, our goal is to characterize the conditional dependence among the $p$ components of $\boldsymbol{\Lambda}$ given $\mathbf{Y}=\mathbf{y}$, where $\mathbf{y}=(\mathbf{y}_c,\mathbf{y}_d)$.

To model this dependence, we assume strictly positive intensities and work with their logarithms, $X_i(t)=\log\{\Lambda_i(t)\}$, and write $\mathbf{X}=(X_1,\ldots,X_p)$. Each $X_i$ is viewed as a random element of a separable Hilbert space $\mathcal{H}_{X_i}$ of functions on $[0,T]$, typically $\mathcal{H}_{X_i}=L^2[0,T]$, and $\mathbf{X}$ takes values in the product space $\mathcal{H}_{\mathbf{X}}=\mathcal{H}_{X_1}\times\cdots\times\mathcal{H}_{X_p}$, endowed with the product inner product $\langle\mathbf{f},\mathbf{g}\rangle_{\mathcal{H}_{\mathbf{X}}}=\sum_{i=1}^p\langle f_i,g_i\rangle_{\mathcal{H}_{X_i}}$ for $\mathbf{f}=(f_1,\ldots,f_p)$ and $\mathbf{g}=(g_1,\ldots,g_p)$. We call $\mathbf{N}$ a \emph{conditional log-Gaussian Cox process} if, for every covariate value $\mathbf{y}$ in the support of $\mathbf{Y}$, the conditional distribution of $\mathbf{X}$ given $\mathbf{Y}=\mathbf{y}$ is a Gaussian measure on $\mathcal{H}_{\mathbf{X}}$, with mean element $\bm{\mu}^{(\mathbf{y})}\in\mathcal{H}_{\mathbf{X}}$ (with components $\mu_{X_i}^{(\mathbf{y})}\in\mathcal{H}_{X_i}$) and a self-adjoint, positive semidefinite, trace-class covariance operator $\Sigma_X^{(\mathbf{y})}:\mathcal{H}_{\mathbf{X}}\to\mathcal{H}_{\mathbf{X}}$. Our focus is on the conditional covariance operator and the associated precision operator, which characterize the conditional independence among the log-intensity functions.

%%%%%%%%%%%%%%%%%%%%%%%%%%%%%%%%%%%%%%%%%%%%%%%%%%%%%%%%%%%%%%%%%%%%%%%%%%%%%%
\vspace{-0.1in}
\subsection{Conditional functional graphical model}

Let $V=\{1,\ldots,p\}$ index the components of $\mathbf{N}$ and $\mathbf{X}$. For each covariate value $\mathbf{y}$ we associate an undirected graph $\mathcal{G}^{(\mathbf{y})}=(V,E^{(\mathbf{y})})$ whose edge set $E^{(\mathbf{y})}\subseteq V\times V$ is allowed to vary with $\mathbf{y}$. Writing $X_{-(i,j)} = \{X_k : k\in V\setminus\{i,j\}\}$, we follow the conditional functional graphical model of \citet{lee2023conditional} and let the edges encode conditional dependence among the log-intensities.

\vspace{-0.1in}
\begin{definition}[Conditional functional graphical model]
\label{def:cfgm}
The conditional log-Gaussian Cox process $\mathbf{N}$ follows a \emph{conditional functional graphical model} with respect to the family $\{\mathcal{G}^{(\mathbf{y})}:\mathbf{y}\in\mathcal{Y}_c\times\mathcal{Y}_d\}$, if for every covariate value $\mathbf{y}$ and every pair of distinct vertices $i,j\in V$,
\begin{equation}
\label{eq:graph-ci}
(i,j)\notin E^{(\mathbf{y})} \quad \Leftrightarrow \quad X_i \perp X_j \,\big|\, \bigl(X_{-(i,j)},\mathbf{Y}=\mathbf{y}\bigr),
\end{equation}
where $\perp$ denotes conditional independence.
\end{definition}

Under the conditional Gaussian assumption of Section~\ref{subsec:clgcp}, the relation \eqref{eq:graph-ci} can be characterized through the conditional covariance operator $\Sigma_X^{(\mathbf{y})}$ and an associated precision operator $\Theta^{(\mathbf{y})}$. Because $\Sigma_X^{(\mathbf{y})}$ is trace-class, it is compact and, in an infinite-dimensional space, cannot be boundedly invertible, so $\Theta^{(\mathbf{y})}$ cannot be defined as $(\Sigma_X^{(\mathbf{y})})^{-1}$ \citep{zapata2022partial}. Instead we define it through the conditional \emph{correlation} operator, $\Theta^{(\mathbf{y})}=(C_{XX}^{(\mathbf{y})})^{-1}$, which is bounded whenever $C_{XX}^{(\mathbf{y})}$ is boundedly invertible, a condition we formalize in Section~\ref{sec:theory}. Lemma~\ref{lem:baker} of the Supplementary Appendix gives the construction, which is based on Baker's factorization \citep{baker1973joint}. With this understanding, $\Theta^{(\mathbf{y})}$ admits a $p\times p$ block decomposition $\Theta^{(\mathbf{y})}=(\Theta_{ij}^{(\mathbf{y})})_{i,j=1}^p$ with $\Theta_{ij}^{(\mathbf{y})}:\mathcal{H}_{X_j}\to\mathcal{H}_{X_i}$, and, as in finite-dimensional Gaussian graphical models, $(i,j)\notin E^{(\mathbf{y})}$ if and only if $\Theta_{ij}^{(\mathbf{y})}=0$ as an operator. Thus $\mathcal{G}^{(\mathbf{y})}$ is completely encoded by the sparsity pattern of the off-diagonal blocks of $\Theta^{(\mathbf{y})}$, and our task is to estimate the pattern, for each $\mathbf{y}$, from replicated point process observations.

To characterize when a finite-dimensional representation preserves the full functional graph, we introduce a conditional version of the partial separability of \citet{zapata2022partial}.\label{subsec:separability} The process $\mathbf{X}\mid\{\mathbf{Y}=\mathbf{y}\}$ is \emph{partially separable} if there is an orthonormal basis $\{\phi_m^{(\mathbf{y})}\}_{m\ge1}$ of $L^2[0,T]$, common to all components $i\in V$, such that the coordinate variables $a_{i,m}^{(\mathbf{y})}=\langle X_i-\mu_{X_i}^{(\mathbf{y})},\phi_m^{(\mathbf{y})}\rangle$ satisfy $\mathrm{Cov}(a_{i,m}^{(\mathbf{y})},a_{j,m'}^{(\mathbf{y})}\mid\mathbf{Y}=\mathbf{y})=0$ for all $i,j\in V$ and all $m\neq m'$. Write $Q_m^{(\mathbf{y})}=\bigl(\mathrm{Cov}(a_{i,m}^{(\mathbf{y})},a_{j,m}^{(\mathbf{y})}\mid\mathbf{Y}=\mathbf{y})\bigr)_{i,j\in V}\in\mathbb{R}^{p\times p}$ for the cross-component covariance of the $m$th coordinates. Partial separability means that dependence acts mode by mode, and the $\phi_m^{(\mathbf{y})}$ are then common marginal eigenfunctions of every $\Sigma_{X_iX_i}^{(\mathbf{y})}$, with eigenvalues $[Q_m^{(\mathbf{y})}]_{ii}$. We return to this property in Section~\ref{subsec:precision-graph}.

%%%%%%%%%%%%%%%%%%%%%%%%%%%%%%%%%%%%%%%%%%%%%%%%%%%%%%%%%%%%%%%%%%%%%%%%%%%%%%
\vspace{-0.1in}
\section{Estimation Procedure}
\label{sec:method}

In this section, we develop the estimation procedure for the conditional graph. We first identify the conditional covariance operator from the observed event times and construct kernel estimators of the conditional intensity moments. We then estimate the graph through a finite-dimensional representation and blockwise regularization of the functional operators, and characterize when the truncated graph coincides with the full functional graph.

%%%%%%%%%%%%%%%%%%%%%%%%%%%%%%%%%%%%%%%%%%%%%%%%%%%%%%%%%%%%%%%%%%%%%%%%%%%%%%
\vspace{-0.1in}
\subsection{Population-level identification and estimation}
\label{subsec:campbell-moments}
\label{subsec:cov-corr}

We first relate the moments of the latent intensity functions to the distribution of the observed event times through Campbell-type identities. These identities go back to Campbell's theorem \citep[][\S3.2]{kingman1993poisson}, whose second-order analogue for Cox processes is classical \citep{daley2003introduction,moller2004statistical}. Fix a replicate $k$, let $\Lambda_i^k$ denote the random intensity of $N_i^k$ on $[0,T]$, and write $\Xi_i^k=\int_0^T \Lambda_i^k(s)\,ds$ for the latent integrated intensity and $\xi_i^k=N_i^k(T)$ for the observed event count. Since, conditional on $\boldsymbol{\Lambda}^k$, the process $N_i^k$ is Poisson with intensity $\Lambda_i^k$, we have $\xi_i^k \mid \boldsymbol{\Lambda}^k \sim \mathrm{Poisson}(\Xi_i^k)$. Assuming $\Xi_i^k>0$ almost surely, define the normalized intensity $\Gamma_i^k(t)=\Lambda_i^k(t)/\Xi_i^k$, $t\in[0,T]$, which integrates to one. Conditional on $\boldsymbol{\Lambda}^k$, it is precisely the common density of the type-$i$ event times: given $\boldsymbol{\Lambda}^k$ and $\xi_i^k$, the unordered event times $T_i^{k,1},\ldots,T_i^{k,\xi_i^k}$ are i.i.d.\ with density $\Gamma_i^k$ on $[0,T]$. Consequently, for a pair $(i,j)$ with $i$ and $j$ not necessarily distinct, event times taken from processes $i$ and $j$ at distinct indices are conditionally independent, so their joint density is the product $\Gamma_{i,j}^k(s,t)=\Gamma_i^k(s)\Gamma_j^k(t) =\Lambda_i^k(s)\Lambda_j^k(t)/(\Xi_i^k\Xi_j^k)$, $(s,t)\in[0,T]^2$.

\vspace{-0.1in}
\begin{proposition}[Campbell-type relations]
\label{prop:campbell}
For each replicate $k$, each $i, j\in\{1,\ldots,p\}$ with $i \neq j$, and all $s,t\in[0,T]$,
\vspace{-0.1in}
\begin{align}
\E\bigl[\xi_i^k\,\Gamma_i^k(t)\bigr] &= \E\bigl[\Lambda_i^k(t)\bigr] =: \rho_i(t), \label{eq:campbell-1}\\[0.25em]
\E\bigl[\xi_i^k(\xi_i^k-1)\,\Gamma_{i,i}^k(s,t)\bigr] &= \E\bigl[\Lambda_i^k(s)\Lambda_i^k(t)\bigr] =: \rho_{i,i}(s,t), \label{eq:campbell-2}\\[0.25em]
\E\bigl[\xi_i^k\xi_j^k\,\Gamma_{i,j}^k(s,t)\bigr] &= \E\bigl[\Lambda_i^k(s)\Lambda_j^k(t)\bigr] =: \rho_{i,j}(s,t). \label{eq:campbell-3}
\end{align}
The functions $\rho_i$ and $\rho_{i,j}$ do not depend on $k$ when the replicates are i.i.d.
\end{proposition}

\noindent
Proposition~\ref{prop:campbell} identifies the first- and second-order intensity moments as the densities of the corresponding factorial moment measures of the observed point processes. The same identities hold conditionally on $\mathbf{Y}=\mathbf{y}$, with conditional moments $\rho_i^{(\mathbf{y})}(t)=\E[\Lambda_i(t)\mid\mathbf{Y}=\mathbf{y}]$ and $\rho_{i,j}^{(\mathbf{y})}(s,t)=\E[\Lambda_i(s)\Lambda_j(t)\mid\mathbf{Y}=\mathbf{y}]$.

It remains to pass from intensity moments to the covariance structure of the log-intensities. The second-order structure of $\mathbf{X}\mid\{\mathbf{Y}=\mathbf{y}\}$ is captured by the covariance kernels $G_{i,j}^{(\mathbf{y})}(s,t)=\mathrm{Cov}(X_i(s),X_j(t)\mid\mathbf{Y}=\mathbf{y})$, $s,t\in[0,T]$. For fixed $i$ and $j$, the mapping $(s,t)\mapsto G_{i,j}^{(\mathbf{y})}(s,t)$ is a deterministic, square-integrable function on $[0,T]^2$ (square integrability follows from Assumption~\ref{ass:X-second-moment} of the Supplementary Appendix), and it induces a Hilbert-Schmidt operator $\Sigma_{X_iX_j}^{(\mathbf{y})}:\mathcal{H}_{X_j}\to\mathcal{H}_{X_i}$, given, for $f\in\mathcal{H}_{X_j}$, by the kernel representation \citep{hsing2015theoretical}
\vspace{-0.01in}
\begin{equation} \label{eq:sigma-operator}
\bigl(\Sigma_{X_i X_j}^{(\mathbf{y})}f\bigr)(t) = \int_0^T G_{i,j}^{(\mathbf{y})}(t,s)\,f(s)\,ds, \qquad t\in[0,T].
\end{equation}

For conditional log-Gaussian Cox processes, applying $\E[\exp\{Z\}]=\exp\{\E[Z]+\tfrac12\mathrm{Var}(Z)\}$ conditionally on $\mathbf{Y}=\mathbf{y}$ to $Z=X_i(t)$ and to $Z=X_i(s)+X_j(t)$ gives $\rho_{i,j}^{(\mathbf{y})}(s,t)=\rho_i^{(\mathbf{y})}(s)\,\rho_j^{(\mathbf{y})}(t)\, \exp\{G_{i,j}^{(\mathbf{y})}(s,t)\}$, so that
\begin{equation}
\label{eq:G-identity}
G_{i,j}^{(\mathbf{y})}(s,t)
=
\log\frac{\rho_{i,j}^{(\mathbf{y})}(s,t)}
{\rho_i^{(\mathbf{y})}(s)\,\rho_j^{(\mathbf{y})}(t)},
\qquad s,t\in[0,T],
\end{equation}
for every pair $(i,j)$, including $i=j$. The identity~\eqref{eq:G-identity} is the multivariate form of Theorem~1 of \citet{moller1998log}. It is exact, and the conditional mean functions $\bm{\mu}^{(\mathbf{y})}$ cancel from the ratio, so they need not be modeled. We therefore estimate $G_{i,j}^{(\mathbf{y})}$ by $\hat{G}_{i,j}^{(\mathbf{y})}(s,t)=\log[\hat{\rho}_{i,j}^{(\mathbf{y})}(s,t)/\{\hat{\rho}_i^{(\mathbf{y})}(s)\,\hat{\rho}_j^{(\mathbf{y})}(t)\}]$, with the moments replaced by the estimators below. The kernels $\hat{G}_{i,j}^{(\mathbf{y})}$ induce an estimated covariance operator $\hat{\Sigma}_X^{(\mathbf{y})}=(\hat{\Sigma}_{X_iX_j}^{(\mathbf{y})})_{i,j=1}^p$, blockwise via \eqref{eq:sigma-operator} with $\hat{G}_{i,j}^{(\mathbf{y})}$ in place of $G_{i,j}^{(\mathbf{y})}$. Together with the characterization in Section~\ref{sec:framework}, \eqref{eq:G-identity} reduces graph estimation to estimation of the conditional intensity moments $\rho_i^{(\mathbf{y})}$ and $\rho_{i,j}^{(\mathbf{y})}$ from the observed event times.

We now construct sample analogues of the conditional moments. Fix a covariate value $\mathbf{y}=(\mathbf{y}_c,\mathbf{y}_d)$. The discrete component defines a stratum $\mathcal{S}_{\mathbf{y}_d}=\{k\in\{1,\ldots,n\}:\mathbf{Y}_d^k=\mathbf{y}_d\}$ of size $n_{\mathbf{y}_d}=|\mathcal{S}_{\mathbf{y}_d}|$, and within the stratum, we smooth over the continuous covariate with the kernel weight
\begin{equation} \label{eq:kappa-c}
\kappa_c(\mathbf{y}_c,\mathbf{Y}_c^k) = K_c\!\left(\frac{\|\mathbf{y}_c-\mathbf{Y}_c^k\|}{h_Y}\right),
\qquad k\in\mathcal{S}_{\mathbf{y}_d}, \mathbf{Y}_c^k, \mathbf{y}_c \in \mathcal{Y}_c,
\end{equation}
where $K_c(\cdot)$ is a kernel function, $h_Y>0$ is its bandwidth, $\mathbf{y}_c$ denotes the query value, and $\mathbf{Y}_c^k$ the realized covariate of replicate $k$. In our implementation, we use a squared-exponential kernel $K_c(u)=\exp(-u^2/2)$ and, as a default, set $h_Y=m/\sqrt{2}$, where $m$ is the median of the pairwise distances $\{\|\mathbf{Y}_c^k-\mathbf{Y}_c^{k'}\|\}_{k\neq k'}$ among the replicates of the discrete stratum, so that $\kappa_c(\mathbf{y}_c,\mathbf{Y}_c^k)=\exp(-\|\mathbf{y}_c-\mathbf{Y}_c^k\|^2/m^2)$. In practice, $h_Y$ may also be set by hand, as in Section~\ref{sec:realdata}, where a common value is used for all mice. Together with the indicator kernel $\kappa_d(\mathbf{y}_d,\mathbf{y}_d')=\mathbf{1}\{\mathbf{y}_d=\mathbf{y}_d'\}$, this yields the product kernel $\kappa_{\mathbf{Y}}((\mathbf{y}_c,\mathbf{y}_d),(\mathbf{y}_c',\mathbf{y}_d'))=\kappa_c(\mathbf{y}_c,\mathbf{y}_c')\,\kappa_d(\mathbf{y}_d,\mathbf{y}_d')$.

For the event times we use a rescaled kernel. Let $K:\mathbb{R}\to\mathbb{R}$ be a bounded kernel integrating to one, let $h>0$ be a bandwidth selected by the Sheather-Jones plug-in \citep{sheather1991reliable}, and define $\kappa_h(s,t)=h^{-1}K\{(s-t)/h\}$ for $s,t\in[0,T]$. To mitigate boundary bias near $0$ and $T$, we use the normalization $w_h(t)=\{\int_0^T \kappa_h(s,t)\,ds\}^{-1}$, which restores unit mass to $\kappa_h(\cdot,t)$ where part of the kernel falls outside $[0,T]$. For replicate $k$, we estimate the densities $\Gamma_i^k$ and $\Gamma_{i,j}^k$ by
\begin{align}
\hat{\Gamma}_i^k(t) &= \frac{w_h(t)}{\xi_i^k} \sum_{\ell=1}^{\xi_i^k} \kappa_h\bigl(t,T_i^{k,\ell}\bigr), \label{eq:gamma-hat}\\
\hat{\Gamma}_{i,j}^k(s,t) &= \frac{w_h(s)w_h(t)}{\xi_i^k(\xi_j^k-\mathbf{1}\{i=j\})} \sum_{(\ell,\ell')} \kappa_h\bigl(s,T_i^{k,\ell}\bigr) \kappa_h\bigl(t,T_j^{k,\ell'}\bigr), \label{eq:gamma-hat-biv}
\end{align}
where the second sum runs over all $\ell\le\xi_i^k$ and $\ell'\le\xi_j^k$, with $\ell\neq\ell'$ when $i=j$, and each estimator is defined whenever its denominator is positive. Only the products $\xi_i^k\hat{\Gamma}_i^k$ and $\xi_i^k(\xi_j^k-\mathbf{1}\{i=j\})\hat{\Gamma}_{i,j}^k$ enter the estimators below. Their normalizations mirror those in Proposition~\ref{prop:campbell}, so the latent normalizations $\Xi_i^k$ cancel, and the products are computable from the event times alone:
\begin{align*}
\xi_i^k\,\hat{\Gamma}_i^k(t)
&=
w_h(t)\int_0^T \kappa_h(t,u)\,dN_i^k(u),
\\
\xi_i^k(\xi_j^k-\mathbf{1}\{i=j\})\,\hat{\Gamma}_{i,j}^k(s,t)
&=
w_h(s)w_h(t)\iint_{D_{ij}} \kappa_h(s,u)\,\kappa_h(t,v)\,dN_i^k(u)\,dN_j^k(v),
\end{align*}
where $D_{ij}=[0,T]^2$ if $i\neq j$ and $D_{ii}=\{(u,v)\in[0,T]^2:u\neq v\}$, and an empty sum is zero. Excluding the diagonal $u=v$ when $i=j$ makes the second-order estimator target the factorial moment measure of $N_i^k$, whose density is $\rho_{i,i}$, rather than the ordinary second moment measure, which carries an additional atom $\rho_i(u)\,\delta_u(dv)\,du$ along the diagonal. By Proposition~\ref{prop:campbell}, the expectation of each product equals the corresponding intensity moment up to the kernel smoothing bias.

As in the time-varying graphs of \citet{zhou2010time}, we weight each replicate by the distance of its covariate from the query value, and define the normalized kernel weights
\begin{equation} \label{eq:weights}
w_k(\mathbf{y}) = \frac{\kappa_c(\mathbf{y}_c,\mathbf{Y}_c^k)} {\sum_{\ell\in\mathcal{S}_{\mathbf{y}_d}}\kappa_c(\mathbf{y}_c,\mathbf{Y}_c^{\ell})},
\qquad k\in\mathcal{S}_{\mathbf{y}_d},
\qquad\text{so that }\ \sum_{k\in\mathcal{S}_{\mathbf{y}_d}} w_k(\mathbf{y})=1 ,
\end{equation}
and set, for $i,j\in V$ and $s,t\in[0,T]$,
\vspace{-0.01in}
\begin{align}
\hat{\rho}_i^{(\mathbf{y})}(t) &= \sum_{k\in\mathcal{S}_{\mathbf{y}_d}} w_k(\mathbf{y}) \, \xi_i^k\,\hat{\Gamma}_i^k(t), \label{eq:rho-hat-1} \\
\hat{\rho}_{i,j}^{(\mathbf{y})}(s,t) &= \sum_{k\in\mathcal{S}_{\mathbf{y}_d}} w_k(\mathbf{y}) \, \xi_i^k(\xi_j^k-\mathbf{1}\{i=j\})\,\hat{\Gamma}_{i,j}^k(s,t). \label{eq:rho-hat-2}
\end{align}
By Proposition~\ref{prop:campbell}, \eqref{eq:rho-hat-1} and~\eqref{eq:rho-hat-2} provide kernel estimators of the first- and second-order conditional intensity moments.

%%%%%%%%%%%%%%%%%%%%%%%%%%%%%%%%%%%%%%%%%%%%%%%%%%%%%%%%%%%%%%%%%%%%%%%%%%%%%%
\vspace{-0.1in}
\subsection{Coordinate representation and graph estimation}
\label{subsec:precision-graph}

Given the estimated conditional covariance kernels from Section~\ref{subsec:campbell-moments}, we next estimate the conditional correlation and precision operators. To facilitate estimation and regularization, we work with a finite-dimensional representation obtained by truncating the Karhunen-Lo\`eve (KL) expansion \citep[][Section~7.3]{hsing2015theoretical} of each $X_i\mid\{\mathbf{Y}=\mathbf{y}\}$. By standard spectral theory for compact self-adjoint operators, each $\hat{\Sigma}_{X_i X_i}^{(\mathbf{y})}$ admits an eigendecomposition $\hat{\Sigma}_{X_iX_i}^{(\mathbf{y})}\hat{\eta}_i^{(\mathbf{y}),m}=\hat{\mu}_i^{(\mathbf{y}),m}\hat{\eta}_i^{(\mathbf{y}),m}$, $m=1,2,\ldots$, with eigenvalues $\hat{\mu}_i^{(\mathbf{y}),1}\ge\hat{\mu}_i^{(\mathbf{y}),2}\ge\cdots$, and the eigenfunctions $\hat{\eta}_i^{(\mathbf{y}),m}\in\mathcal{H}_{X_i}$ form an orthonormal basis of the closure of the range of $\hat{\Sigma}_{X_i X_i}^{(\mathbf{y})}$. Because $\hat{G}_{i,i}^{(\mathbf{y})}$ is a log-ratio of kernel estimates, it is symmetric but need not be positive semidefinite, so some $\hat{\mu}_i^{(\mathbf{y}),m}$ may be negative. We set the negative eigenvalues to zero, which projects $\hat{\Sigma}_{X_iX_i}^{(\mathbf{y})}$ onto the positive semidefinite operators, before applying the truncation rule below. Because the eigenvalues are ordered and the rule uses a threshold $\nu>0$, every eigenvalue it retains is then strictly positive.

We fix a proportion of variance explained $\nu \in (0,1]$, set to $\nu = 0.95$ throughout our implementation. We then truncate the KL expansion of $X_i$ by retaining the first $\hat{d}_i$ eigenfunctions (suppressing the dependence of $\hat{d}_i$ on $\mathbf{y}$ in the notation), where $\hat{d}_i$ is the smallest integer such that the retained estimated eigenvalues $\hat{\mu}_i^{(\mathbf{y}),1},\ldots,\hat{\mu}_i^{(\mathbf{y}),\hat{d}_i}$ explain at least a fraction $\nu$ of the total variance. The hat indicates that $\hat{d}_i$ is selected from data, and its population counterpart $d_i$ is defined below. Hence $X_i(t)\approx\mu_{X_i}^{(\mathbf{y})}(t)+\sum_{m=1}^{\hat{d}_i}\alpha_i^{(\mathbf{y}),m}\hat{\eta}_i^{(\mathbf{y}),m}(t)$ with KL coefficients (the \emph{scores}) $\alpha_i^{(\mathbf{y}),m}=\langle X_i-\mu_{X_i}^{(\mathbf{y})},\hat{\eta}_i^{(\mathbf{y}),m}\rangle_{\mathcal{H}_{X_i}}$, $m=1,\ldots,\hat{d}_i$. Under the conditional Gaussian model, the KL coefficients in a fixed basis are jointly Gaussian across $i$ and $m$, and only their conditional covariance structure is needed for graph estimation. We collect the first $\hat{d}_i$ coefficients for each component $i$ in the vector $\bm{\alpha}_i^{(\mathbf{y})}=(\alpha_i^{(\mathbf{y}),1},\ldots,\alpha_i^{(\mathbf{y}),\hat{d}_i})^\top\in\mathbb{R}^{\hat{d}_i}$, and stack them to form $\bm{\alpha}^{(\mathbf{y})}=(\bm{\alpha}_1^{(\mathbf{y})\top},\ldots,\bm{\alpha}_p^{(\mathbf{y})\top})^\top\in\mathbb{R}^{D_p}$, where $D_p=\sum_{i=1}^p \hat{d}_i$. The covariance matrix of $\bm{\alpha}^{(\mathbf{y})}$ provides a finite-dimensional representation of the conditional covariance operator $\Sigma_X^{(\mathbf{y})}$ restricted to the truncated subspace $\mathcal{H}_{\mathbf{X}}^{(\mathbf{y}),D_p} =\mathrm{span}\{\hat{\eta}_i^{(\mathbf{y}),m}: i\in V,\ m\le \hat{d}_i\}\subset\mathcal{H}_{\mathbf{X}}$.

Although the individual KL coefficients are latent, we estimate their covariance matrix $\hat{\Sigma}_{\bm{\alpha}\bm{\alpha}}^{(\mathbf{y})}\in\mathbb{R}^{D_p\times D_p}$, whose $(i,j)$ block collects the covariances $\widehat{\mathrm{Cov}}(\alpha_i^{(\mathbf{y}),m},\alpha_j^{(\mathbf{y}),m'})$, computed directly from $\hat{G}_{i,j}^{(\mathbf{y})}$ and the estimated eigenpairs. Standardizing blockwise by the marginal standard deviations $\{\hat{\mu}_i^{(\mathbf{y}),m}\}^{1/2}$ yields the empirical truncated correlation operator $\hat{C}_{XX}^{(\mathbf{y}),\nu}$, equal to the identity on the diagonal blocks. In the orthonormal basis $\{\hat{\eta}_i^{(\mathbf{y}),m}\}$, operators on the truncated subspace are identified with $D_p\times D_p$ matrices, and we write $[A]$ for the coordinate matrix of an operator $A$ and $[A]_{ij}$ for its $(i,j)$ block. Under the identification, the Hilbert-Schmidt norm coincides with the Frobenius norm. The coordinate-level formulas are collected in Section~\ref{subsec:coord-formulas} of the Supplementary Appendix.

Next, we regularize the empirical correlation operator toward sparsity in its off-diagonal blocks by blockwise hard thresholding. For a tuning parameter $\tau_c>0$, we define the thresholded correlation operator by
\begin{equation*}
\hat{C}_{X_i X_j}^{(\mathbf{y}),\nu,\tau_c} =
\begin{cases}
\hat{C}_{X_i X_j}^{(\mathbf{y}),\nu},
& \|\hat{C}_{X_i X_j}^{(\mathbf{y}),\nu}\|_{\mathrm{HS}} \ge \tau_c,\ i\neq j,\\[0.25em]
0,
& \|\hat{C}_{X_i X_j}^{(\mathbf{y}),\nu}\|_{\mathrm{HS}} < \tau_c,\ i\neq j,\\[0.25em]
I,
& i=j,
\end{cases}
\end{equation*}
where $\|\cdot\|_{\mathrm{HS}}$ denotes the Hilbert-Schmidt norm, and $I$ is the identity on the corresponding truncated subspace. Let $\hat{C}_{XX}^{(\mathbf{y}),\nu,\tau_c}=(\hat{C}_{X_iX_j}^{(\mathbf{y}),\nu,\tau_c})_{i,j=1}^p$ denote the resulting block operator. On its range, we define the estimated precision operator as the Moore-Penrose pseudoinverse $\hat{\Theta}^{(\mathbf{y}),\nu,\tau_c}=(\hat{C}_{XX}^{(\mathbf{y}),\nu,\tau_c})^\dagger$, and write $\hat{\Theta}_{ij}^{(\mathbf{y}),\nu,\tau_c}$ for its $(i,j)$ block.

Finally, to obtain a sparse graph estimate, we threshold the off-diagonal blocks of the precision operator. For a second tuning parameter $\tau_p>0$, we define the estimated edge set at covariate value $\mathbf{y}$ by
\begin{equation}
\label{eq:graph-est-final}
\hat{E}^{(\mathbf{y}),\nu,\tau_c,\tau_p} = \left\{(i,j)\in V\times V: i\neq j,\ \bigl\|\hat{\Theta}_{ij}^{(\mathbf{y}),\nu,\tau_c}\bigr\|_{\mathrm{HS}} \ge \tau_p \right\}.
\end{equation}
The edge set in~\eqref{eq:graph-est-final} estimates the conditional graph associated with the retained KL coordinates at covariate value $\mathbf{y}$. We characterize below the relationship between this truncated graph and the full functional graph $\mathcal{G}^{(\mathbf{y})}$.

It remains to choose $(\tau_c,\tau_p)$, which control the sparsity of the correlation operator and of the final graph. At each $\mathbf{y}$, we select them by minimizing a locally weighted generalized information criterion (lwGIC) over a grid, and write $(\hat{\tau}_c,\hat{\tau}_p)$ for the minimizer. The criterion penalizes a Gaussian working log-likelihood of the standardized coefficients, in which each replicate is weighted by $w_k(\mathbf{y})$, by a term counting selected edges, whose weight grows faster than the logarithmic factor of BIC. Both terms depend on the local kernel mass $W(\mathbf{y})=\sum_{k\in\mathcal{S}_{\mathbf{y}_d}}\kappa_c(\mathbf{y}_c,\mathbf{Y}_c^k)$, which plays the role of the local sample size. It is a conservative version of the effective local sample size $n_{\mathrm{eff}}(\mathbf{y})=\left\{\sum_{k\in\mathcal{S}_{\mathbf{y}_d}}w_k(\mathbf{y})^2 \right\}^{-1}$, because $\kappa_c\le1$ for the squared-exponential kernel implies $W(\mathbf{y})\le n_{\mathrm{eff}}(\mathbf{y})\le n_{\mathbf{y}_d}$, with equality throughout when every replicate of the stratum has $\kappa_c=1$. The criterion thereby adapts to the local density of observations in covariate space and to the local strength of dependence. Section~\ref{subsec:lwgic} of the Supplementary Appendix gives its exact form and penalty scaling, and Lemma~\ref{lem:psd} of the Supplementary Appendix shows that, under the conditions of Theorem~\ref{thm:precision-graph}, the thresholded precision matrix entering the criterion is positive definite with probability tending to one.

Algorithm~\ref{alg:clgcp} summarizes the complete procedure.

\begin{algorithm}[t!]
\caption{Estimation of the conditional graph at a covariate value $\mathbf{y}$.}
\label{alg:clgcp}
\begin{algorithmic}
\State \textbf{Input}: Event times $\{T_i^{k,\ell}\}$ and covariates $\{\mathbf{Y}^k\}$ of replicates $k=1,\ldots,n$, the value $\mathbf{y}$, bandwidths $h$ and $h_Y$, proportion of variance explained $\nu$, and a grid of thresholds $(\tau_c,\tau_p)$.
\State \textbf{Moments}: Compute the weights $w_k(\mathbf{y})$ via \eqref{eq:weights}, and the moment estimators $\hat{\rho}_i^{(\mathbf{y})}$ and $\hat{\rho}_{i,j}^{(\mathbf{y})}$, $i,j\in V$, via \eqref{eq:rho-hat-1} and \eqref{eq:rho-hat-2}.
\State \textbf{Covariance kernels}: Compute $\hat{G}_{i,j}^{(\mathbf{y})}=\log[\hat{\rho}_{i,j}^{(\mathbf{y})}/\{\hat{\rho}_i^{(\mathbf{y})}\hat{\rho}_j^{(\mathbf{y})}\}]$, $i,j\in V$, as in \eqref{eq:G-identity}.
\State \textbf{Coordinates}: For each $i\in V$, compute the eigenpairs of $\hat{\Sigma}_{X_iX_i}^{(\mathbf{y})}$, retain the first $\hat{d}_i$ as determined by $\nu$, and form the correlation matrix $[\hat{C}_{XX}^{(\mathbf{y}),\nu}]$ via \eqref{eq:var-alpha} and \eqref{eq:cov-alpha} of the Supplementary Appendix.
\State \textbf{Thresholds}: For each $(\tau_c,\tau_p)$ on the grid, threshold the off-diagonal blocks of $[\hat{C}_{XX}^{(\mathbf{y}),\nu}]$ at $\tau_c$, invert by the Moore-Penrose pseudoinverse, form $\hat{E}^{(\mathbf{y}),\nu,\tau_c,\tau_p}$ via \eqref{eq:graph-est-final}, and evaluate the lwGIC via \eqref{eq:lw-gic} of the Supplementary Appendix. Select the minimizer $(\hat{\tau}_c,\hat{\tau}_p)$.
\State \textbf{Output}: Estimated edge set $\hat{E}^{(\mathbf{y}),\nu,\hat{\tau}_c,\hat{\tau}_p}$ and precision operator $\hat{\Theta}^{(\mathbf{y}),\nu,\hat{\tau}_c}$.
\end{algorithmic}
\end{algorithm}

Because the truncation level is held fixed, we next describe the population target of the construction. Let $\{\mu_i^{(\mathbf{y}),m},\eta_i^{(\mathbf{y}),m}\}_{m\ge1}$ denote the population eigenpairs of $\Sigma_{X_iX_i}^{(\mathbf{y})}$, with population KL coefficients $\alpha_i^{(\mathbf{y}),m}=\langle X_i-\mu_{X_i}^{(\mathbf{y})},\eta_i^{(\mathbf{y}),m}\rangle$. Let $d_i$ be the population counterpart of $\hat{d}_i$, the smallest integer such that $\mu_i^{(\mathbf{y}),1},\ldots,\mu_i^{(\mathbf{y}),d_i}$ explain at least a fraction $\nu$ of $\sum_{m\ge1}\mu_i^{(\mathbf{y}),m}$. For $\bm{d}=(d_1,\ldots,d_p)$, carrying out the same steps with the population quantities yields the compression $C_{XX}^{(\mathbf{y}),\bm{d}}$ of the correlation operator to the span of the first $d_i$ population eigenfunctions of each component, i.e., $P\,C_{XX}^{(\mathbf{y})}P$ viewed as an operator on the span, with $P$ the orthogonal projection onto it. The construction also yields the truncated precision operator $\Theta^{(\mathbf{y}),\bm{d}}=(C_{XX}^{(\mathbf{y}),\bm{d}})^{-1}$ and the truncated edge set $E^{(\mathbf{y}),\bm{d}}=\{(i,j)\in V\times V: i\neq j,\ [\Theta^{(\mathbf{y}),\bm{d}}]_{ij}\neq0\}$. We write $E^{(\mathbf{y})}$ for the full functional edge set, obtained from the off-diagonal blocks of $\Theta^{(\mathbf{y})}=(C_{XX}^{(\mathbf{y})})^{-1}$. The estimator \eqref{eq:graph-est-final} targets $E^{(\mathbf{y}),\bm{d}}$, and Proposition~\ref{prop:separability} below gives a condition under which $E^{(\mathbf{y}),\bm{d}}$ and $E^{(\mathbf{y})}$ coincide. Under the partial separability of Section~\ref{subsec:separability}, the functions $\phi_m^{(\mathbf{y})}$ are the common marginal eigenfunctions, so that $\eta_i^{(\mathbf{y}),m}=\phi_m^{(\mathbf{y})}$ and $\mu_i^{(\mathbf{y}),m}=[Q_m^{(\mathbf{y})}]_{ii}$. We assume that the ordering $m\mapsto[Q_m^{(\mathbf{y})}]_{ii}$ is the same for every $i$, so that truncating each $X_i$ at a common level $d$ retains the same functions $\phi_1^{(\mathbf{y})},\ldots,\phi_d^{(\mathbf{y})}$, and we write $\bm{d}=(d,\ldots,d)$. For a $p\times p$ matrix $A$, let $\mathcal{E}(A)=\{(i,j):i\neq j,\ A_{ij}\neq0\}$.

\vspace{-0.1in}
\begin{proposition}[Graph recovery under partial separability]
\label{prop:separability}
Suppose $\mathbf{X}\mid\{\mathbf{Y}=\mathbf{y}\}$ is partially separable, each $Q_m^{(\mathbf{y})}$ is invertible, and $\inf_m\lambda_{\min}(R_m^{(\mathbf{y})})\ge c>0$, where $R_m^{(\mathbf{y})}$ is the correlation matrix associated with $Q_m^{(\mathbf{y})}$. Then, for a common truncation level $d$ and every $(i,j)$ with $i\neq j$, the $d\times d$ block $[\Theta^{(\mathbf{y}),\bm{d}}]_{ij}$ is the diagonal matrix $\mathrm{diag}([(R_1^{(\mathbf{y})})^{-1}]_{ij},\ldots,[(R_d^{(\mathbf{y})})^{-1}]_{ij})$, and
\[
E^{(\mathbf{y}),\bm{d}}=\bigcup_{m=1}^d\mathcal{E}\bigl((R_m^{(\mathbf{y})})^{-1}\bigr)=\bigcup_{m=1}^d\mathcal{E}\bigl((Q_m^{(\mathbf{y})})^{-1}\bigr),
\quad
E^{(\mathbf{y})}=\bigcup_{m\ge1}\mathcal{E}\bigl((R_m^{(\mathbf{y})})^{-1}\bigr)=\bigcup_{m\ge1}\mathcal{E}\bigl((Q_m^{(\mathbf{y})})^{-1}\bigr).
\]
In particular, if $\bigcup_{m=1}^d\mathcal{E}((R_m^{(\mathbf{y})})^{-1})=\bigcup_{m\ge1}\mathcal{E}((R_m^{(\mathbf{y})})^{-1})$, for instance if all $(Q_m^{(\mathbf{y})})^{-1}$ share the same off-diagonal support, then $E^{(\mathbf{y}),\bm{d}}=E^{(\mathbf{y})}$.
\end{proposition}

\noindent
Proposition~\ref{prop:separability} provides sufficient conditions under which the truncated graph coincides with the full functional graph. Under partial separability, it suffices that the mode-specific precision matrices share the same edge support, as in the simulation designs of Section~\ref{sec:studies}. Without partial separability, $E^{(\mathbf{y}),\bm{d}}$ remains meaningful as the conditional graph of the retained KL coordinates, and under Assumption~\ref{ass:correlation-precision} of Section~\ref{sec:theory}, the off-diagonal blocks of the truncated correlation operator converge to those of the full operator in Hilbert-Schmidt norm as the truncation levels increase; see Section~\ref{subsec:proof-baker} of the Supplementary Appendix.

%%%%%%%%%%%%%%%%%%%%%%%%%%%%%%%%%%%%%%%%%%%%%%%%%%%%%%%%%%%%%%%%%%%%%%%%%%%%%%
\vspace{-0.1in}
\section{Asymptotic Theory}
\label{sec:theory}

In this section, we establish the asymptotic properties of our estimators. We first state the regularity conditions, then derive convergence rates for the conditional moment and covariance operator estimators, and finally establish consistency of the truncated correlation and precision operator estimators and selection consistency of the estimated graph.

Throughout, we fix a covariate value $\mathbf{y}=(\mathbf{y}_c,\mathbf{y}_d)$ in the interior of the support of $\mathbf{Y}$ and study the local estimators as $n\to\infty$, so that all convergence statements are pointwise in $\mathbf{y}$, and the number of processes $p$ is fixed. We write $\|\cdot\|_\infty$ for the supremum norm on $[0,T]$ or $[0,T]^2$, as appropriate. Although the truncation indices are selected from data, $\hat{d}_i$ equals its population counterpart with probability tending to one under Assumption~\ref{ass:eig-separation} and provided that the variance-explained threshold lies strictly between the population cumulative proportions at $d_i-1$ and $d_i$, and we therefore treat $\bm{d}=(d_1,\ldots,d_p)$ as fixed.

%%%%%%%%%%%%%%%%%%%%%%%%%%%%%%%%%%%%%%%%%%%%%%%%%%%%%%%%%%%%%%%%%%%%%%%%%%%%%%
\vspace{-0.1in}
\subsection{Regularity conditions}
\label{subsec:assumptions}

\begin{assumption}[Smoothness of the conditional intensity moments in $\mathbf{y}_c$]
\label{ass:rho-smooth-y}
For each $i,j\in V$ and each discrete level $\mathbf{y}_d$, the maps $\mathbf{y}_c \mapsto \rho_i^{(\mathbf{y}_c,\mathbf{y}_d)}(t)$ and $\mathbf{y}_c \mapsto \rho_{i,j}^{(\mathbf{y}_c,\mathbf{y}_d)}(s,t)$ are twice continuously differentiable on a neighborhood of the query point, with second derivatives bounded uniformly in $(s,t)\in[0,T]^2$.
\end{assumption}

\begin{assumption}[Eigenvalue separation]
\label{ass:eig-separation}
For each $i\in V$, the leading eigenvalues of the conditional covariance operator $\Sigma_{X_iX_i}^{(\mathbf{y})}$ are simple and strictly decreasing up to the truncation level, $\mu_i^{(\mathbf{y}),1} > \mu_i^{(\mathbf{y}),2} > \cdots > \mu_i^{(\mathbf{y}),d_i+1} \ge 0$. Consequently, the smallest retained eigengap $\nu_{\bm{d}}^{(\mathbf{y})}=\min_{i\in V}\min_{1\le m\le d_i}\{\mu_i^{(\mathbf{y}),m}-\mu_i^{(\mathbf{y}),m+1}\}$ and the smallest retained eigenvalue $\mu_{\bm{d}}^{(\mathbf{y})}=\min_{i\in V}\mu_i^{(\mathbf{y}),d_i}$ are positive.
\end{assumption}

\begin{assumption}[Correlation and precision operators]
\label{ass:correlation-precision}
The conditional correlation operators satisfy that (i) the cross-correlation operators $C_{X_iX_j}^{(\mathbf{y})}$ are Hilbert-Schmidt for all $i\neq j$; (ii) the joint correlation operator $C_{XX}^{(\mathbf{y})}$ has trivial kernel, $\ker(C_{XX}^{(\mathbf{y})})=\{0\}$; and (iii) $C_{XX}^{(\mathbf{y})}$ is boundedly invertible, that is, there exist constants $0<c\le c'<\infty$ such that $c\,\|f\|_{\mathcal{H}_{\mathbf{X}}}\le\|C_{XX}^{(\mathbf{y})}f\|_{\mathcal{H}_{\mathbf{X}}}\le c'\,\|f\|_{\mathcal{H}_{\mathbf{X}}}$ for all $f\in\mathcal{H}_{\mathbf{X}}$, or equivalently, $\sigma(C_{XX}^{(\mathbf{y})})\subset[c,c']$.
\end{assumption}

\noindent
Assumption~\ref{ass:rho-smooth-y} ensures the validity of local smoothing over the continuous covariates and is analogous to the second-order smoothness condition on regression functions in Nadaraya-Watson estimation. Under Assumption~\ref{ass:rho-smooth-y}, the covariate smoothing bias in Theorem~\ref{thm:intensity-covariance} is $O(h_Y^2)$. The assumption is local, so the jump design of Section~\ref{sec:studies} satisfies it at every query point away from the discontinuity, although it violates smoothness over the whole covariate range. Assumption~\ref{ass:eig-separation} is the standard eigengap condition of functional principal component analysis \citep{hsing2015theoretical}. It excludes ties among the leading eigenvalues, so that each retained mode is well defined and its estimate is stable, and the eigengap enters the rates through $\nu_{\bm{d}}^{(\mathbf{y})}$. Assumption~\ref{ass:correlation-precision} ensures that the precision operator of Section~\ref{sec:framework}, and hence the conditional graph, is well defined. Assumption~\ref{ass:correlation-precision}(i) requires the correlation between any two components to be square integrable, a mild condition whose unconditional version is standard \citep{sun2025graphical}. Assumption~\ref{ass:correlation-precision}(ii) prevents any component from being perfectly predictable from the others. Assumption~\ref{ass:correlation-precision}(iii) bounds the spectrum of $C_{XX}^{(\mathbf{y})}$ away from zero, and it follows from (i) and (ii) by a Fredholm argument, as shown in Lemma~\ref{lem:fredholm} of the Supplementary Appendix. We state it explicitly because the constants $c$ and $c'$ enter the proof of Theorem~\ref{thm:precision-graph}. Finite-rank models, including the simulation designs of Section~\ref{sec:studies}, satisfy Assumption~\ref{ass:eig-separation} and Assumption~\ref{ass:correlation-precision}(ii) and (iii) on the retained subspace, which is all that the analysis at a fixed truncation level uses. In addition, our results rely on a boundedness and smoothness condition on the conditional mean and covariance functions of the log-intensities and on a design condition for the continuous covariates, of the kind commonly imposed in kernel density estimation and Nadaraya-Watson regression. We state and discuss them as Assumptions~\ref{ass:X-second-moment} and~\ref{ass:design} in Section~\ref{app:prelim} of the Supplementary Appendix, together with the conditions on the kernels.

%%%%%%%%%%%%%%%%%%%%%%%%%%%%%%%%%%%%%%%%%%%%%%%%%%%%%%%%%%%%%%%%%%%%%%%%%%%%%%
\vspace{-0.1in}
\subsection{Moment and covariance operator bounds}
\label{subsec:moment-bounds}

We first derive uniform convergence rates over the event-time domain for the moment estimators of Section~\ref{subsec:campbell-moments} and for the covariance operators computed from them.

\vspace{-0.1in}
\begin{theorem}[Local conditional intensity moments and covariance operators]
\label{thm:intensity-covariance}
Suppose Assumption~\ref{ass:rho-smooth-y}, Assumptions~\ref{ass:X-second-moment} and~\ref{ass:design} of the Supplementary Appendix, and the kernel conditions of Section~\ref{app:assumptions} of the Supplementary Appendix hold, and that $h=h_n\to0$, $h_Y=h_Y(n)\to0$, and $n h_Y^{q_c} h^4\to\infty$, as $n\to\infty$. Then, for each $i,j\in V$,
\vspace{-0.1in}
\begin{enumerate}[label=(\roman*),leftmargin=*,itemsep=1pt,parsep=0pt]
\item $\|\hat{\rho}_i^{(\mathbf{y})}-\rho_i^{(\mathbf{y})}\|_\infty=O_P\{(n h_Y^{q_c})^{-1/2} h^{-1}+h+h_Y^2\}$;
\item $\|\hat{\rho}_{i,j}^{(\mathbf{y})}-\rho_{i,j}^{(\mathbf{y})}\|_\infty$, $\|\hat{G}_{i,j}^{(\mathbf{y})}-G_{i,j}^{(\mathbf{y})}\|_\infty$, $\|\hat{\Sigma}_{X_iX_j}^{(\mathbf{y})}-\Sigma_{X_iX_j}^{(\mathbf{y})}\|_{\HS}$ are $O_P\{(n h_Y^{q_c})^{-1/2} h^{-2}+h+h_Y^2\}$.
\end{enumerate}
\end{theorem}

\noindent
Theorem~\ref{thm:intensity-covariance} establishes uniform consistency of the moment and covariance kernel estimators over the event-time domain, as well as Hilbert-Schmidt consistency of the covariance operator estimators, at a fixed covariate value $\mathbf{y}$. The rates have three components. The factor $(n h_Y^{q_c})^{-1/2}$ reflects the effective local sample size, because replicates with continuous covariates near $\mathbf{y}_c$ receive greater weight within the discrete stratum $\mathbf{y}_d$. The factors $h^{-1}$ and $h^{-2}$ and the bias $h$ come from kernel smoothing in time, and the bias $h_Y^2$ comes from smoothing in the covariates under Assumption~\ref{ass:rho-smooth-y}. Following the unconditional analysis of \citet{sun2025graphical}, the proof writes each moment estimator as a weighted average of independent replicate-level terms. It bounds the variance of the average through the effective local sample size, and its bias through Taylor expansions in time and in the covariates.

%%%%%%%%%%%%%%%%%%%%%%%%%%%%%%%%%%%%%%%%%%%%%%%%%%%%%%%%%%%%%%%%%%%%%%%%%%%%%%
\vspace{-0.1in}
\subsection{Consistency of the operator and graph estimators}
\label{subsec:main-results}

Building on the rates in Theorem~\ref{thm:intensity-covariance}, we establish consistency of the truncated correlation and precision operator estimators and selection consistency of the estimated graph.

\vspace{-0.1in}
\begin{theorem}[Local correlation operator and its thresholded version]
\label{thm:correlation}
Suppose the conditions of Theorem~\ref{thm:intensity-covariance} and Assumptions~\ref{ass:eig-separation} and~\ref{ass:correlation-precision} hold. Let $r_n=(n h_Y^{q_c})^{-1/2}h^{-2}+h+h_Y^2$ be the rate in Theorem~\ref{thm:intensity-covariance}(ii), let $d_{\max}=\max_{i\in V}d_i$, and let $\tau_c=\tau_{c,n}\to0$, and $\tau_c^{-1}r_n\to0$. Then
\vspace{-0.1in}
\begin{enumerate}[label=(\roman*),leftmargin=*,itemsep=1pt,parsep=0pt]
\item $\|\hat{C}_{XX}^{(\mathbf{y}),\nu}-C_{XX}^{(\mathbf{y}),\bm{d}}\|_{\HS}=O_P\{p\,d_{\max}(\nu_{\bm{d}}^{(\mathbf{y})}\mu_{\bm{d}}^{(\mathbf{y})})^{-1} r_n\}=O_P(r_n)$;
\item $\|\hat{C}_{XX}^{(\mathbf{y}),\nu,\tau_c}-C_{XX}^{(\mathbf{y}),\bm{d}}\|_{\HS}=O_P(\tau_c)$.
\end{enumerate}
\end{theorem}

\noindent
Relative to the rate $r_n$ in Theorem~\ref{thm:intensity-covariance}, the bound in Theorem~\ref{thm:correlation} reflects the additional errors due to estimation of the marginal eigenfunctions, governed by the eigengap $\nu_{\bm{d}}^{(\mathbf{y})}$, and standardization by the estimated marginal eigenvalues, whose smallest retained value is $\mu_{\bm{d}}^{(\mathbf{y})}$. Because the target is the truncated correlation operator rather than the full operator, the bound contains no truncation bias. Theorem~\ref{thm:correlation}(ii) further shows that blockwise hard thresholding preserves consistency when $\tau_c$ dominates the estimation error. The main step of the proof is to control the estimated KL covariances, which depend nonlinearly on the estimated eigenfunctions, as shown in Lemma~\ref{thm:KL-covariance} of the Supplementary Appendix.

\vspace{-0.1in}
\begin{theorem}[Local precision operator and truncated-graph consistency]
\label{thm:precision-graph}
Suppose the conditions of Theorem~\ref{thm:correlation} hold, and let $\tau_p=\tau_{p,n}\to0$ and $\tau_c/\tau_p\to0$ as $n\to\infty$. Then
\vspace{-0.1in}
\begin{enumerate}[label=(\roman*),leftmargin=*,itemsep=1pt,parsep=0pt]
\item $\|\hat{\Theta}^{(\mathbf{y}),\nu,\tau_c}-\Theta^{(\mathbf{y}),\bm{d}}\|_{\HS}=O_P(\tau_c)$;
\item $\mathbb{P}(\hat{E}^{(\mathbf{y}),\nu,\tau_c,\tau_p}=E^{(\mathbf{y}),\bm{d}})\to1$.
\end{enumerate}
If, in addition, the conditions of Proposition~\ref{prop:separability} hold and $\bm{d}$ captures all edges in the sense of that proposition, then $E^{(\mathbf{y}),\bm{d}}=E^{(\mathbf{y})}$ and $\mathbb{P}(\hat{E}^{(\mathbf{y}),\nu,\tau_c,\tau_p}=E^{(\mathbf{y})})\to1$.
\end{theorem}

\noindent
Theorem~\ref{thm:precision-graph} shows that the error in the estimated precision operator remains of order $\tau_c$. Consequently, the condition $\tau_c/\tau_p\to0$ ensures that the estimated precision blocks corresponding to non-edges of the truncated graph fall below the threshold $\tau_p$ with probability tending to one, while those corresponding to true edges remain above it. Under the additional conditions of Proposition~\ref{prop:separability}, selection consistency extends from the truncated graph to the full functional graph. The conditions on $(h,h_Y,\tau_c,\tau_p)$ can be met simultaneously, as shown in Section~\ref{app:prelim} of the Supplementary Appendix.

%%%%%%%%%%%%%%%%%%%%%%%%%%%%%%%%%%%%%%%%%%%%%%%%%%%%%%%%%%%%%%%%%%%%%%%%%%%%%%
\vspace{-0.1in}
\section{Simulation Studies}
\label{sec:studies}

In this section, we examine the finite-sample performance of the proposed method in recovering covariate-dependent graphs under different network topologies and sample sizes. We consider both smoothly varying and discontinuous dependence structures to assess the effect of signal strength, and the sensitivity of the method to violations of the covariate smoothness assumption.

%%%%%%%%%%%%%%%%%%%%%%%%%%%%%%%%%%%%%%%%%%%%%%%%%%%%%%%%%%%%%%%%%%%%%%%%%%%%%%
\vspace{-0.1in}
\subsection{Simulation setup}

Without loss of generality, all replicates belong to a single discrete stratum, so we drop the discrete part of the covariate and write $Y^k=Y_c^k$ for the continuous covariate of replicate $k$, which represents longitudinal time. Because it is a scalar, we write it and its query value $y$ in plain type. For each replicate $k \in \{1,\ldots,n\}$ and process $i \in V$, the log-intensity is
\begin{equation*} \label{eq:sim-intensity}
X_i^k(t) = \log \Lambda_i^k(t) = \mu_0 + b_{i1}^k \phi_1(t) + b_{i2}^k \phi_2(t), \quad t \in [0,1],
\end{equation*}
with $\mu_0$ constant and the orthogonal functions $\phi_1(t)=1/\sqrt{2}$ and $\phi_2(t)=\sqrt{2}\sin(2\pi t)$ on $L^2[0,1]$ (normalizing $\phi_1$ would only rescale the mode-1 coefficients). The stacked coefficients $\mathbf{b}^k\in\mathbb{R}^{2p}$ are drawn independently across replicates with $\mathbf{b}^{k}\mid Y^{k}=y\sim\mathcal{N}(\mathbf{0},\boldsymbol{\Sigma}^{(y)})$ and $\boldsymbol{\Sigma}^{(y)}=(\Theta^{(y)})^{-1}$, and, conditional on $\mathbf{b}^k$, event times are drawn from an inhomogeneous Poisson process with intensity $\exp\{X_i^k(t)\}$. The covariate $Y^k$ takes $n$ evenly spaced values on $[0,1]$. We use the default covariate bandwidth of Section~\ref{subsec:campbell-moments}, $h_Y$ equal to the median pairwise distance divided by $\sqrt{2}$. For evenly spaced values on $[0,1]$ the median pairwise distance is about $1-1/\sqrt{2}\approx0.29$, so $h_Y\approx0.21$ for every $n$, and at $y=0.4$, for example, a replicate with $Y^k=0.5$ receives kernel weight $\kappa_c\approx0.89$. Both modes have the same edge support in their precision matrices, and the graph-preservation condition in Proposition~\ref{prop:separability} holds when both modes are retained. We set $\mu_0=4.7$, which yields between $10$ and $2000$ events per replicate and process.

The $p=uv=16$ processes form $u=4$ identical, mutually disconnected groups of $v=4$ members, so that $\Theta^{(y)}=I_u\otimes\Theta_0^{(y)}$, where the within-group matrix $\Theta_0^{(y)}\in\mathbb{R}^{2v\times2v}$ is a $v\times v$ array of $2\times2$ blocks, block $(i,j)$ encoding the connection between local processes $i$ and $j$. We consider three topologies for $\Theta_0^{(y)}$. In the banded topology, process $i$ connects to $i\pm1$. In the hub topology, the first process connects to the other $v-1$ processes, and in the complete topology, all $v$ processes are connected. The diagonal blocks equal $\mathrm{diag}\{c_1(y),c_2(y)\}$ with $c_1(y)=4$ and $c_2(y)=3$, each present off-diagonal block equals $\mathrm{diag}\{c_3(y),c_4(y)\}$, and all remaining blocks are zero. The true graph therefore has $12$ edges in the banded and hub designs and $24$ edges in the complete design when $c_3(y)$ and $c_4(y)$ are nonzero, and no edges otherwise. The off-diagonal entries follow either the linear trend $c_3(y)=1.2y$ and $c_4(y)=0.9y$, or the jump trend $c_3(y)=1.2\,\mathbf{1}\{y\ge0.5\}$ and $c_4(y)=0.9\,\mathbf{1}\{y\ge0.5\}$, which is smooth except at the discontinuity at $y=0.5$. Section~\ref{app:sim-details} of the Supplementary Appendix gives the full matrices, and Supplementary Figure~\ref{fig:simu-setup} shows the designs.

For each of the six designs, we estimate the graphs at the query points $y\in\{0,0.2,0.4,0.6,0.8,1\}$ with $n\in\{500,1000,2000,4000\}$, and we replicate each design $50$ times. We evaluate each estimated edge set $\hat{E}^{(y)}$ by its classification accuracy, the proportion of the $p(p-1)/2=120$ pairs of processes that it classifies correctly relative to the true edge set $E^{(y)}$. Because most pairs are non-edges, the empty graph has accuracy $0.9$ in the banded and hub designs and $0.8$ in the complete design wherever the true graph has edges, and we use these values as references.

%%%%%%%%%%%%%%%%%%%%%%%%%%%%%%%%%%%%%%%%%%%%%%%%%%%%%%%%%%%%%%%%%%%%%%%%%%%%%%
\vspace{-0.1in}
\subsection{Simulation results}

\begin{figure}[t!]
\centering
\includegraphics[width=0.75\textwidth]{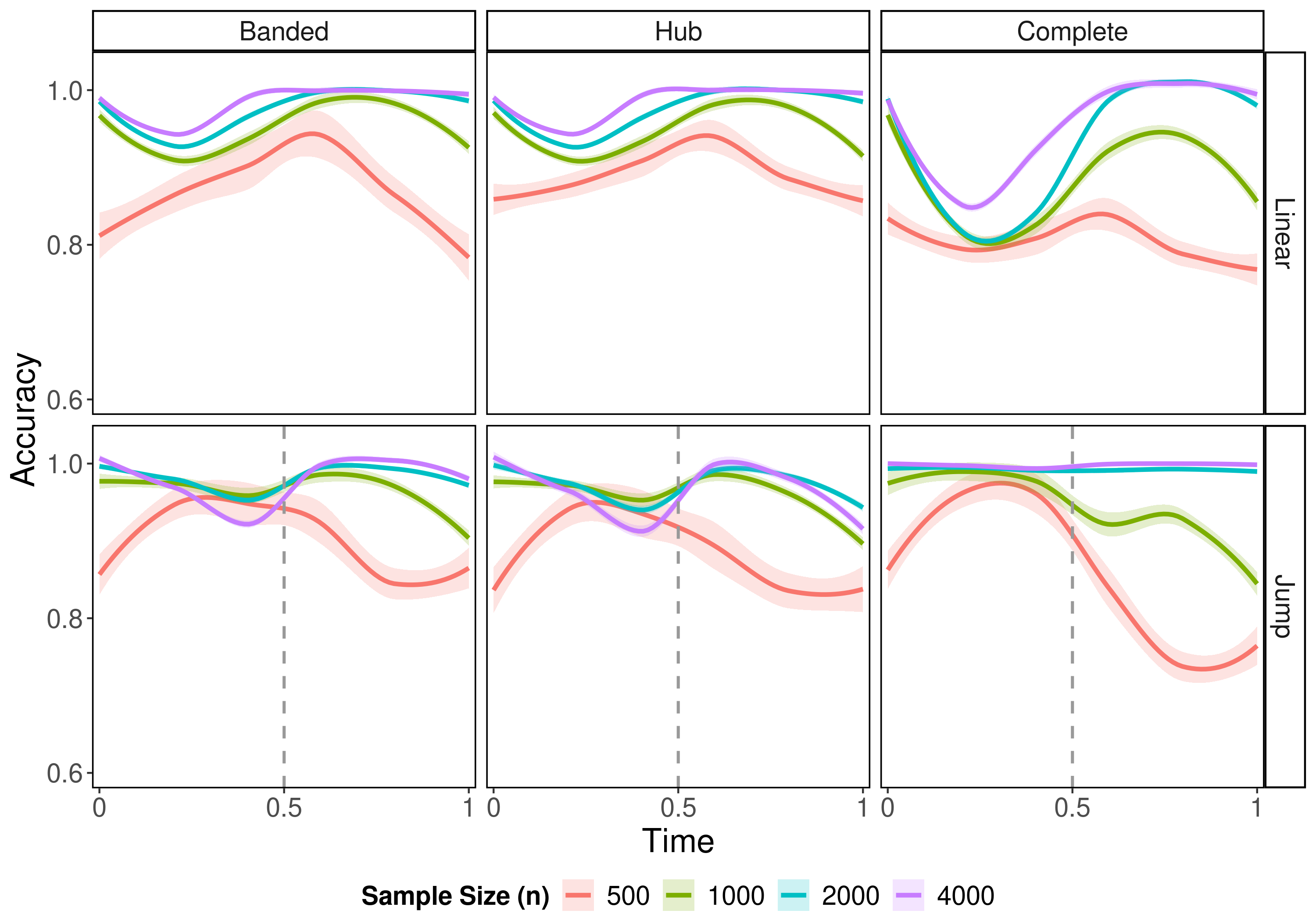}
\caption{Classification accuracy of the estimated graphs across three network topologies (columns), two covariate trends (rows), and four sample sizes. Curves are LOESS-smoothed accuracies over 50 replications, with 95\% confidence bands. Vertical lines mark the discontinuity in the jump designs.}
\label{fig:simu-accuracy}
\end{figure}

Figure~\ref{fig:simu-accuracy} reports the accuracy for all six designs. Under the linear trend, accuracy increases with $n$ at almost every query point. For $n\ge2000$, it is at least $0.98$ at $y=0$, where the true graph is empty, and at $y\ge0.6$, where the dependence is strong. For $n\ge1000$, accuracy is lowest at $y=0.2$, where $c_3(0.2)=0.24$ and $c_4(0.2)=0.18$ are small relative to the diagonal entries $4$ and $3$. At $y=0.2$, the estimates miss many true edges, as shown in Supplementary Figure~\ref{fig:simu-heatmap}, and their accuracy stays near the reference values, between $0.91$ and $0.94$ in the banded and hub designs and between $0.81$ and $0.85$ in the complete design. With $n=500$, accuracy ranges from about $0.77$ to $0.94$, and errors occur even at $y=0$, where every error is a false positive.

Under the jump trend, the true graph has no edges for $y<0.5$, so every error at $y\in\{0,0.2,0.4\}$ is a false positive. At $y=0.4$, the covariate kernel gives weight to replicates beyond the discontinuity, and in the banded and hub designs the resulting false positives lower the accuracy, slightly more for $n=4000$ than for smaller samples. At $y=0.6$, accuracy is at least $0.99$ for $n\ge2000$ in all three designs. Section~\ref{app:sim-details} of the Supplementary Appendix discusses these results in more detail.

Taken together, the simulations show that the proposed method recovers covariate-dependent graphs accurately when the dependence structure varies smoothly and the dependence is sufficiently strong or absent. Weak dependence leads to missed edges, whereas smoothing across a discontinuity can introduce false positives. The latter bias may persist with increasing sample size if the covariate bandwidth does not tend to zero.

%%%%%%%%%%%%%%%%%%%%%%%%%%%%%%%%%%%%%%%%%%%%%%%%%%%%%%%%%%%%%%%%%%%%%%%%%%%%%%
\vspace{-0.1in}
\section{Longitudinal Spike Train Analysis}
\label{sec:realdata}

In this section, we return to the motivating longitudinal spike train data of \citet{zwang2025tau}. We estimate the functional connectivity graph of each mouse as a function of age and behavioral state, and descriptively compare the resulting patterns of connectivity between ThyTau22 and wild-type (WT) mice.

%%%%%%%%%%%%%%%%%%%%%%%%%%%%%%%%%%%%%%%%%%%%%%%%%%%%%%%%%%%%%%%%%%%%%%%%%%%%%%
\vspace{-0.1in}
\subsection{Data and analysis setup}

As described in Section~\ref{sec:introduction}, the study involves three ThyTau22 mice, labeled Tau1--Tau3, which express mutant human tau with the MAPT mutations G272V and P301S and model the tauopathy associated with frontotemporal dementia and Alzheimer's disease, and three WT controls, labeled WT1--WT3. The mice were recorded in $15$-minute sessions, weekly from $17$ to $29$ weeks of age and then at weeks $31$, $33$, $35$ and $38$, each mouse over a span within this range, from $18$--$28$ weeks for WT2 to $17$--$38$ weeks for Tau1 and Tau2. Spike sorting resolved between $100$ and $250$ neurons per mouse in the hippocampus (HIP) and entorhinal cortex (EHC). During each session, the mice performed a goal-oriented learning task in a virtual environment, running atop a suspended ball along a virtual linear track and licking to find a reward location. Position and velocity were recorded throughout. Supplementary Figure~\ref{fig:spiketrain-example} shows a representative session. \citet{zwang2025tau} give further details on data collection and processing.

For each mouse, we take age in weeks as the continuous covariate $Y_c$, and behavioral state, running or resting, as the discrete covariate $Y_d$. Both are scalars, so we write them and their query values $y_c$ and $y_d$ in plain type. We partition each recording session into non-overlapping $10$-second windows, each serving as a replicate of the multivariate point process, and discard windows in which the behavioral state changes. Windows from the same session share spatial and behavioral context and therefore violate the assumption of independent replicates, but we adopt the partition as a necessary compromise to obtain enough replicates for estimation. For each neuron, replicates with fewer than $5$ spikes are excluded from its first- and second-moment calculations, a practical modification of the moment estimators in Section~\ref{sec:method} that may alter their population targets. We select $50$ neurons per brain region, which yields $p=100$ neurons per mouse, among the most active neurons whose pairwise second-order moments can be estimated in both behavioral states, as detailed in Section~\ref{subsec:supp-preprocessing} of the Supplementary Appendix.

In each stratum, we estimate the graphs at every week between the first and last week with replicates of that stratum, including weeks without a session, at which the estimates rest on the replicates of other weeks through the covariate kernel. Supplementary Table~\ref{tab:replicates} gives the number of replicates per mouse, week and stratum, which varies widely, from none to $95$. With age measured in weeks, we use a common covariate bandwidth $h_Y=1/\sqrt{0.002}\approx22.4$ weeks for all mice in \eqref{eq:kappa-c}, so that $\kappa_c(y_c,Y_c^k)=\exp\{-0.001\,(y_c-Y_c^k)^2\}$ and each estimated graph borrows strength from the whole recording period. Section~\ref{subsec:supp-preprocessing} of the Supplementary Appendix explains this choice. When minimizing the lwGIC \eqref{eq:lw-gic} over the $(\tau_c,\tau_p)$ grid, we restrict attention to candidates whose estimated graphs contain at least $5\%$ of all possible edges, which excludes near-empty graphs.

%%%%%%%%%%%%%%%%%%%%%%%%%%%%%%%%%%%%%%%%%%%%%%%%%%%%%%%%%%%%%%%%%%%%%%%%%%%%%%
\vspace{-0.1in}
\subsection{Estimated connectivity graphs}

We hypothesize that WT mice exhibit relatively stable functional connectivity over the recording period, whereas ThyTau22 mice exhibit increasingly unstable connectivity as tau pathology progresses with age. Given the limited number of mice per genotype, we examine this hypothesis descriptively, without formal inference on genotype differences. We first examine the estimated graphs of a representative mouse and then compare connectivity across all six mice using normalized node degrees. Supplementary Figure~\ref{fig:supp-A2} presents the estimated graphs for all mice over all available weeks and both behavioral states.

\begin{figure}[t!]
\centering
\includegraphics[width=0.9\textwidth]{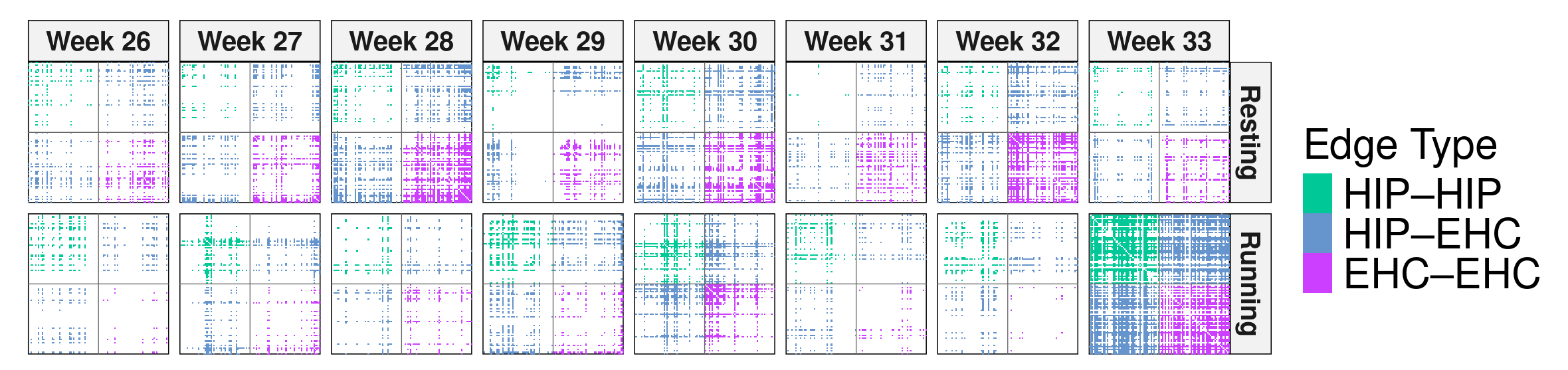}
\caption{Estimated adjacency matrices for mouse Tau2 across weeks 26--33 (columns) and behavioral states (rows). Colors distinguish HIP-HIP edges within the hippocampus (teal), EHC-EHC edges within the entorhinal cortex (purple), and cross-regional HIP-EHC edges (periwinkle), and lines separate the two brain regions.}
\label{fig:tau2-strata}
\end{figure}

Figure~\ref{fig:tau2-strata} displays the estimated connectivity graphs for mouse Tau2 over weeks $26$--$33$, illustrating patterns that hold qualitatively across mice. First, the estimated graph topology changes with age. Edge sets in adjacent weeks overlap modestly, as shown in Supplementary Figure~\ref{fig:jaccard}, and the rate of change varies across the observation window, with comparatively abrupt shifts between certain weeks (e.g., resting, weeks $30$--$31$, and running, weeks $32$--$33$). Because edges are obtained by thresholding the estimated conditional dependence, modest changes in the underlying estimates can produce larger changes in the edge set for pairs near the threshold. Second, conditioning on behavioral state yields distinct graphs at the same age. For Tau2, the resting stratum exhibits denser connectivity within the entorhinal cortex and sparser connectivity within the hippocampus than the running stratum, as seen in Figure~\ref{fig:tau2-strata}. Across mice, the shares of within-region edges differ between strata in ways that vary by mouse, whereas the proportion of cross-regional HIP-EHC edges remains near $50\%$ across all mice, strata, and ages, as shown in Supplementary Figure~\ref{fig:regional-proportion}.

\begin{figure}[t!]
\centering
\includegraphics[width=0.9\textwidth]{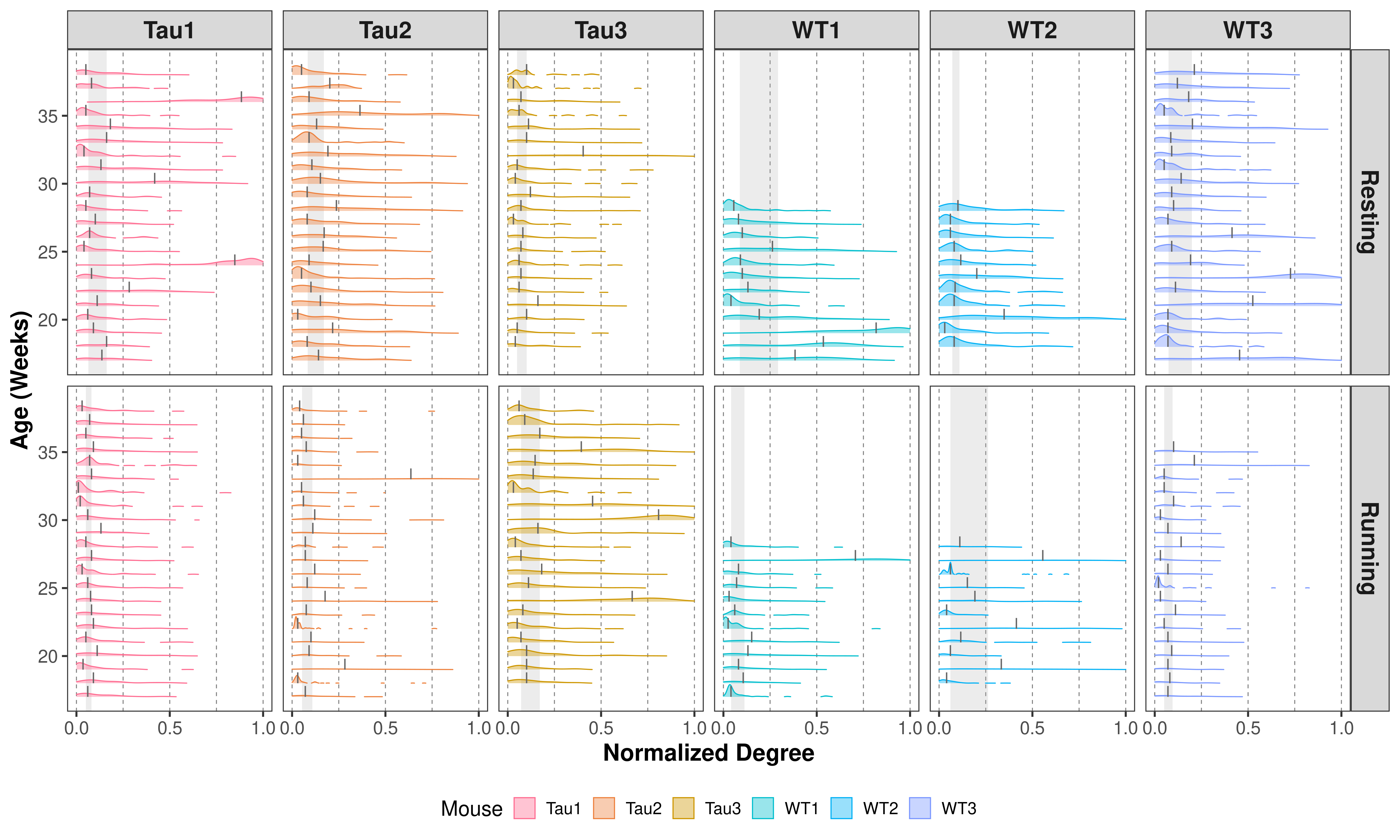}
\caption{Distributions of normalized node degrees across ages, mice (columns), and behavioral states (rows), excluding isolated nodes. Ticks mark weekly medians, and shaded bands indicate their interquartile ranges across weeks.}
\label{fig:degree}
\end{figure}

Figure~\ref{fig:degree} shows the distribution of normalized node degrees in the estimated graphs for all six mice across ages and behavioral states. The normalized degree of a neuron is its number of edges divided by $p-1=99$, the number of other neurons, so that it lies in $[0,1]$. Normalized degree provides a summary of connectivity that is less sensitive to changes in individual edges and facilitates comparisons across mice. We exclude isolated nodes from the distributions, so these summaries characterize the connected neurons rather than the entire network. To assess temporal stability, we compute the median normalized degree at each week for each mouse and stratum, and report the interquartile range, or IQR, of the weekly medians, shown by the gray bands. Smaller IQRs indicate greater stability in median normalized degree across the recording period. Within individual mice, the degree distributions show no consistent directional difference between the resting and running strata. The two groups, however, exhibit different patterns of temporal variability. Across the three Tau mice, the IQRs are consistently low, with values of 0.09, 0.09, and 0.05 in the resting stratum and 0.03, 0.06, and 0.10 in the running stratum. WT mice exhibit greater heterogeneity. WT3 resembles the Tau mice, with IQRs of 0.12 in the resting stratum and 0.05 in the running stratum. In contrast, WT1 exhibits substantial variability in the resting stratum and WT2 in the running stratum, both with an IQR of 0.20, while each remains comparatively stable in the other stratum. These observations contrast with our initial hypothesis, as connectivity among the Tau mice appears relatively stable in both behavioral states, whereas its temporal variability among the WT mice depends on the individual animal and behavioral state. Among the WT mice in the resting stratum, the highest weekly medians occur in early weeks (Supplementary Figure~\ref{fig:wt-adjacency-resting}), a pattern not seen in the running stratum or among the Tau mice.

These results illustrate the utility of the proposed method in characterizing changes in estimated neuronal functional connectivity with age and behavioral state. An edge in the estimated graph represents evidence of conditional dependence between the retained KL coordinates of two log-intensity functions given those of the remaining neurons and the covariates, rather than necessarily a direct synaptic connection. Given the small number of mice and unequal observation windows, the observed differences between genotypes warrant further investigation in a larger cohort.

%%%%%%%%%%%%%%%%%%%%%%%%%%%%%%%%%%%%%%%%%%%%%%%%%%%%%%%%%%%%%%%%%%%%%%%%%%%%%%
\vspace{-0.1in}
\section{Discussion}
\label{sec:main-discussion}

In this article, motivated by recent advances in longitudinal neural recording technologies, we have developed a conditional graphical modeling framework for replicated multivariate Cox processes. The proposed method characterizes how the conditional dependence among latent intensity functions varies with external covariates, without requiring estimation of individual intensity trajectories. It thus provides a statistical framework for studying the evolution of neuronal functional connectivity from repeated spike train recordings. Several directions for future research merit further investigation.

One important direction is to pool information across mice to investigate how the evolution of neuronal connectivity differs between genotypes. Two possible approaches are to develop a hierarchical graphical model that relates individual graphs to a common population graph, or to jointly estimate graphs across mice through regularization of their precision operators \citep{guo2011joint,danaher2014joint}. A major challenge, however, is that individual neurons cannot be matched across mice, as the identities and numbers of recorded neurons differ between mice, and neurons of the same class, such as brain region or cell type, are not interchangeable. It would therefore be of interest to compare connectivity across mice through network characteristics that do not require node correspondence, such as inter-regional coupling strength, degree distributions, and hub structure. Neuron class labels may also inform the model directly, for example through class-specific penalty weights, priors on within- and between-class coupling, or class-dependent smoothing bandwidths, so that the estimated graphs reflect known differences among neuron classes \citep{zwang2025tau}.

Another direction is to accommodate dependence among replicates, such as the temporal dependence of recording windows from the same session, in the estimation procedure and the asymptotic theory. Moreover, our current method relies on smoothness of the conditional intensity moments with respect to continuous covariates. Developing adaptive smoothing procedures that accommodate both gradual and abrupt changes in the underlying dependence structure is another direction for future research.

Finally, the neural recording technologies in our motivating study yield not only spike trains but also local field potentials. These two types of signals provide complementary information about neuronal activity at different spatial and temporal scales. It would be of interest to develop a conditional graphical modeling framework that jointly models point processes and continuous functional data, and characterizes how their within- and cross-modality dependencies vary with external covariates. Such a model would also extract more information about the dependence structure from a given number of replicates, which may reduce the data demands of kernel smoothing in time and in the covariates.

%%%%%%%%%%%%%%%%%%%%%%%%%%%%%%%%%%%%%%%%%%%%%%%%%%%%%%%%%%%%%%%%%%%%%%%%%%%%%%
\vspace{-0.1in}
\section*{Data Availability Statement}
The code used in this article is available at \url{https://github.com/jasenzhang1/conditional-graphical-cox-process}, and the version used here is archived on Zenodo at \url{https://doi.org/10.5281/zenodo.25023629}. The data are available on Zenodo at \url{https://doi.org/10.5281/zenodo.22924735}.

\noindent\textbf{Generative AI statement.} Claude (Fable 5.1, Fable 5.2, and Opus 5.5), \mbox{ChatGPT} (GPT-6 Astra), and \mbox{Codex} assisted with coding and debugging for the numerical experiments, checking the mathematical proofs, and copyediting, proofreading, formatting, and language refinement. The authors verified all output, checked the tools' terms of use, and take full responsibility for the originality, accuracy, and integrity of the content, including references.

\noindent\textbf{Disclosure statement.} The authors report there are no competing interests to declare.

%%%%%%%%%%%%%%%%%%%%%%%%%%%%%%%%%%%%%%%%%%%%%%%%%%%%%%%%%%%%%%%%%%%%%%%%%%%%%%
\clearpage
\pdfbookmark[1]{Supplementary Appendix}{supplementary-appendix}
\begin{center}
{\Large\textbf{Supplementary Appendix}}
\end{center}
\bigskip

% Numbering restarts here with an ``S'' prefix, as in the stand-alone supplement. The \theH... names
% keep the hyperref link targets of the appendix distinct from those of the main paper.
\setcounter{section}{0}
\setcounter{theorem}{0}
\setcounter{lemma}{0}
\setcounter{corollary}{0}
\setcounter{proposition}{0}
\setcounter{definition}{0}
\setcounter{remark}{0}
\setcounter{assumption}{0}
\setcounter{figure}{0}
\setcounter{table}{0}
\setcounter{equation}{0}
\renewcommand{\thesection}{S\arabic{section}}
\renewcommand{\thetheorem}{S\arabic{theorem}}
\renewcommand{\thelemma}{S\arabic{lemma}}
\renewcommand{\thecorollary}{S\arabic{corollary}}
\renewcommand{\theproposition}{S\arabic{proposition}}
\renewcommand{\thedefinition}{S\arabic{definition}}
\renewcommand{\theremark}{S\arabic{remark}}
\renewcommand{\theassumption}{S\arabic{assumption}}
\renewcommand{\thefigure}{S\arabic{figure}}
\renewcommand{\thetable}{S\arabic{table}}
\renewcommand{\theequation}{S\arabic{equation}}
\def\theHsection{S\arabic{section}}
\def\theHtheorem{S\arabic{theorem}}
\def\theHlemma{S\arabic{lemma}}
\def\theHcorollary{S\arabic{corollary}}
\def\theHproposition{S\arabic{proposition}}
\def\theHdefinition{S\arabic{definition}}
\def\theHremark{S\arabic{remark}}
\def\theHassumption{S\arabic{assumption}}
\def\theHfigure{S\arabic{figure}}
\def\theHtable{S\arabic{table}}
\def\theHequation{S\arabic{equation}}

Section~\ref{sec:proofs} states some additional regularity conditions deferred from the main paper and provides the proofs of the theoretical results. Section~\ref{app:implementation} gives the coordinate-level formulas and the tuning criterion of the estimation procedure, and comments on the choice of the bandwidths. Section~\ref{app:sim-details} gives the full specifications of the simulation designs. Section~\ref{sec:supp-figs} reports additional results for the spike train analysis.

%%%%%%%%%%%%%%%%%%%%%%%%%%%%%%%%%%%%%%%%%%%%%%%%%%%%%%%%%%%%%%%%%%%%%%%%%%%%%%
\section{Proofs}
\label{sec:proofs}

In this section, we state the regularity conditions deferred from Section~\ref{subsec:assumptions} of the main paper, record the conditions on the kernels, fix the notation, and provide the proofs of the theoretical results.

%%%%%%%%%%%%%%%%%%%%%%%%%%%%%%%%%%%%%%%%%%%%%%%%%%%%%%%%%%%%%%%%%%%%%%%%%%%%%%
\subsection{Preliminaries}
\label{app:prelim}
\label{app:assumptions} 

\begin{assumption}[Bounded and Lipschitz log-intensity moments]
\label{ass:X-second-moment}
There exists a constant $M>0$ such that, for all $i,j\in V$, all $\mathbf{y}$ in the support of $\mathbf{Y}$, and all $s,s',t,t'\in[0,T]$,
\begin{gather*}
|\mu_{X_i}^{(\mathbf{y})}(t)|\le M,
\qquad
|G_{i,j}^{(\mathbf{y})}(s,t)|\le M,
\\
|\mu_{X_i}^{(\mathbf{y})}(t)-\mu_{X_i}^{(\mathbf{y})}(t')|\le M|t-t'|,
\qquad
|G_{i,j}^{(\mathbf{y})}(s,t)-G_{i,j}^{(\mathbf{y})}(s',t')|\le M\bigl(|s-s'|+|t-t'|\bigr).
\end{gather*}
\end{assumption}

\begin{assumption}[Design of the continuous covariates]
\label{ass:design}
For each discrete level $\mathbf{y}_d$, $\mathbb{P}(\mathbf{Y}_d=\mathbf{y}_d)>0$, and the conditional density $f_{\mathbf{Y}_c\mid\mathbf{Y}_d}(\cdot\mid\mathbf{y}_d)$ is twice continuously differentiable and bounded away from zero and infinity in a neighborhood of the query value $\mathbf{y}_c$.
\end{assumption}

\noindent
Assumption~\ref{ass:X-second-moment} restricts the conditional mean and covariance functions of the log-intensities, which are the parameters of the conditional log-Gaussian model. Given $\mathbf{Y}=\mathbf{y}$, the variables $X_i(t)$ and $X_i(s)+X_j(t)$ are Gaussian, so, as in the derivation of~\eqref{eq:G-identity},
\begin{equation}
\label{eq:rho-lognormal}
\rho_i^{(\mathbf{y})}(t)=\exp\bigl\{\mu_{X_i}^{(\mathbf{y})}(t)+\tfrac12G_{i,i}^{(\mathbf{y})}(t,t)\bigr\},
\qquad
\rho_{i,j}^{(\mathbf{y})}(s,t)=\rho_i^{(\mathbf{y})}(s)\,\rho_j^{(\mathbf{y})}(t)\exp\bigl\{G_{i,j}^{(\mathbf{y})}(s,t)\bigr\}.
\end{equation}
By~\eqref{eq:rho-lognormal}, Assumption~\ref{ass:X-second-moment} yields three properties that the proofs use, with constants that depend only on $M$ and $T$. First, $e^{-4M}\le\rho_i^{(\mathbf{y})}(t)\le e^{4M}$ and $e^{-4M}\le\rho_{i,j}^{(\mathbf{y})}(s,t)\le e^{4M}$, so the logarithm in~\eqref{eq:G-identity} is evaluated away from zero. Second, $\rho_i^{(\mathbf{y})}$ and $\rho_{i,j}^{(\mathbf{y})}$ are Lipschitz on $[0,T]$ and $[0,T]^2$, which controls the bias of smoothing in time. Third, the event counts have bounded fourth moments, $\E\{(\xi_i^k)^4\mid\mathbf{Y}^k=\mathbf{y}\}\le C$. Indeed, $\xi_i^k$ is Poisson with mean $\Xi_i^k$ given $\boldsymbol{\Lambda}^k$, so $\E\{(\xi_i^k)^4\mid\boldsymbol{\Lambda}^k\}$ is a polynomial of degree four in $\Xi_i^k$, and for $m\le4$, $(\Xi_i^k)^m\le T^{m-1}\int_0^T\Lambda_i^k(t)^m\,dt$ with $\E\{\Lambda_i^k(t)^m\mid\mathbf{Y}^k=\mathbf{y}\}=\exp\{m\mu_{X_i}^{(\mathbf{y})}(t)+\tfrac{m^2}{2}G_{i,i}^{(\mathbf{y})}(t,t)\}\le e^{12M}$. Assumption~\ref{ass:design} is the standard design condition of Nadaraya-Watson regression \citep{fan1996local,li2007nonparametric}. It ensures that the expected number of replicates with covariates within distance $h_Y$ of $\mathbf{y}_c$ grows like $nh_Y^{q_c}$.

We also fix the kernels. The time kernel $K$ in $\kappa_h$ is a bounded, symmetric probability density on $\mathbb{R}$ with a nonnegative Fourier transform and a finite first absolute moment, and we let $M_K>0$ satisfy $\|K\|_\infty\le M_K$ and $\int_{\mathbb{R}}|u|K(u)\,du\le M_K$. By Bochner's theorem, $\kappa_h$ is then a reproducing kernel on $[0,T]$. The covariate kernel $K_c$ in~\eqref{eq:kappa-c} is bounded, nonnegative, and satisfies $K_c(r)\le C_K\exp(-r^2/C_K)$ for $r\ge0$ and some constant $C_K>0$, which covers compactly supported kernels. The Gaussian time kernel and the squared-exponential covariate kernel of our implementation satisfy both conditions.

We next discuss the assumptions of Section~\ref{subsec:assumptions} of the main paper. Assumption~\ref{ass:rho-smooth-y} ensures the validity of local smoothing over the continuous covariates. The assumption is local, so the jump design of Section~\ref{sec:studies} of the main paper satisfies it at every query point, since none lies at the discontinuity. The jump instead violates smoothness over the whole covariate range, and with a bandwidth that does not shrink, as in the simulations, the covariate kernel at a query point near the discontinuity gives weight to replicates on its other side. Assumption~\ref{ass:eig-separation} excludes ties among the leading eigenvalues, so that each retained mode is well defined and its estimate is stable, and the eigengap enters the rates through $\nu_{\bm{d}}^{(\mathbf{y})}$. Assumption~\ref{ass:correlation-precision}(i) requires the correlation between any two components to be square integrable, a mild condition whose unconditional version is standard \citep{sun2025graphical}. Assumption~\ref{ass:correlation-precision}(ii) prevents any component from being perfectly predictable from the others. Assumption~\ref{ass:correlation-precision}(iii) bounds the spectrum of $C_{XX}^{(\mathbf{y})}$ away from zero, and it follows from (i) and (ii) by a Fredholm argument, as shown in Lemma~\ref{lem:fredholm}. Its constants $c$ and $c'$ enter the proofs of Theorem~\ref{thm:precision-graph} of the main paper and of Lemma~\ref{lem:psd}. Finite-rank models, including the simulation designs of Section~\ref{sec:studies} of the main paper, satisfy Assumption~\ref{ass:eig-separation} and Assumption~\ref{ass:correlation-precision}(ii) and (iii) on the retained subspace, which is all that the analysis at a fixed truncation level uses. Assumptions~\ref{ass:X-second-moment} and~\ref{ass:design} are of the kind commonly imposed in kernel density estimation and Nadaraya-Watson regression. Finally, the conditions on $(h,h_Y,\tau_c,\tau_p)$ in Theorems~\ref{thm:intensity-covariance} to~\ref{thm:precision-graph} of the main paper can be met simultaneously. For fixed $\bm{d}$ and $q_c=1$, the choices $h\asymp h_Y\asymp n^{-1/10}$, $\tau_c\asymp n^{-1/20}$, and $\tau_p\asymp n^{-1/40}$ satisfy every requirement of Theorems~\ref{thm:correlation} and~\ref{thm:precision-graph}.

Throughout the proofs, we fix a covariate value $\mathbf{y}=(\mathbf{y}_c,\mathbf{y}_d)$ and condition on the observed covariates $\{\mathbf{Y}^k\}_{k=1}^n$, so that the kernel weights $w_k(\mathbf{y})$ in~\eqref{eq:weights} are deterministic, with $w_k(\mathbf{y})=0$ for replicates outside the stratum $\mathcal{S}_{\mathbf{y}_d}$. Recall the effective local sample size $n_{\mathrm{eff}}(\mathbf{y})=\{\sum_{k=1}^n w_k(\mathbf{y})^2\}^{-1}$ of Section~\ref{subsec:precision-graph} of the main paper. If $h_Y\to0$ and $nh_Y^{q_c}\to\infty$, Assumption~\ref{ass:design}, the conditions on $K_c$, and the law of large numbers for kernel sums \citep[Chapter~1]{li2007nonparametric} give constants $0<c_1\le c_2<\infty$ such that, with probability tending to one,
\begin{equation}
\label{eq:neff-vs-n}
c_1\,n h_Y^{q_c}
\le
n_{\mathrm{eff}}(\mathbf{y})
\le
c_2\,n h_Y^{q_c}.
\end{equation}
We work on the event on which~\eqref{eq:neff-vs-n} holds, so that the bounds derived conditionally on the design imply the stated rates in probability. Intermediate rates are expressed through $n_{\mathrm{eff}}(\mathbf{y})$ and are rewritten in terms of $n$ and $h_Y$ by~\eqref{eq:neff-vs-n}. Throughout, $C$ denotes a positive constant that depends only on the constants in the assumptions and the kernels, and its value may change from line to line.

%%%%%%%%%%%%%%%%%%%%%%%%%%%%%%%%%%%%%%%%%%%%%%%%%%%%%%%%%%%%%%%%%%%%%%%%%%%%%%
\subsection{Correlation and precision operators}
\label{subsec:proof-baker}

\begin{lemma}[Correlation operator and precision]
\label{lem:baker}
For each $i,j\in V$, there is a unique bounded operator $C_{X_iX_j}^{(\mathbf{y})}:\mathcal{H}_{X_j}\to\mathcal{H}_{X_i}$ with $\|C_{X_iX_j}^{(\mathbf{y})}\|_{\mathrm{op}}\le1$ and $C_{X_iX_j}^{(\mathbf{y})}=P_iC_{X_iX_j}^{(\mathbf{y})}P_j$, where $P_i$ is the orthogonal projection onto the closure of the range of $\Sigma_{X_iX_i}^{(\mathbf{y})}$, such that
\[
\Sigma_{X_iX_j}^{(\mathbf{y})}
=
(\Sigma_{X_iX_i}^{(\mathbf{y})})^{1/2}\,C_{X_iX_j}^{(\mathbf{y})}\,(\Sigma_{X_jX_j}^{(\mathbf{y})})^{1/2}.
\]
Assembling the blocks gives $C_{XX}^{(\mathbf{y})}$, and under Assumption~\ref{ass:correlation-precision}(iii) the operator $\Theta^{(\mathbf{y})}=(C_{XX}^{(\mathbf{y})})^{-1}$ is bounded. Writing $D^{(\mathbf{y})}=\mathrm{blockdiag}((\Sigma_{X_iX_i}^{(\mathbf{y})})^{1/2})$, one has $\Sigma_X^{(\mathbf{y})}=D^{(\mathbf{y})}C_{XX}^{(\mathbf{y})}D^{(\mathbf{y})}$. Consequently, for $i\neq j$, the conditional independence $X_i\perp X_j\mid(X_{-(i,j)},\mathbf{Y}=\mathbf{y})$ holds if and only if $[\Theta^{(\mathbf{y})}]_{ij}=0$.
\end{lemma}

\outline We construct each block of the correlation operator by Baker's factorization, assemble the blocks into $C_{XX}^{(\mathbf{y})}$, and then read the conditional independence relations off the precision operator through the criterion for jointly Gaussian random elements.

\proofhead
\textbf{Step 1:} We construct the blocks of the correlation operator by Baker's theorem. Each $\Sigma_{X_iX_i}^{(\mathbf{y})}$ is trace-class, because $\Sigma_X^{(\mathbf{y})}$ is (Section~\ref{subsec:clgcp} of the main paper). Let $P_i$ be the orthogonal projection onto the closure of the range of $\Sigma_{X_iX_i}^{(\mathbf{y})}$. Baker's theorem \citep{baker1973joint} gives, for each $i,j\in V$, a unique bounded operator $C_{X_iX_j}^{(\mathbf{y})}$ with $\|C_{X_iX_j}^{(\mathbf{y})}\|_{\mathrm{op}}\le1$ and $C_{X_iX_j}^{(\mathbf{y})}=P_iC_{X_iX_j}^{(\mathbf{y})}P_j$ that satisfies the displayed factorization. In particular, $C_{X_iX_i}^{(\mathbf{y})}=P_i$.

\textbf{Step 2:} We assemble the blocks and record the factorization of the covariance operator. We set $C_{XX}^{(\mathbf{y})}=(C_{X_iX_j}^{(\mathbf{y})})_{i,j=1}^p$, and the blockwise factorizations of Step~1 give $\Sigma_X^{(\mathbf{y})}=D^{(\mathbf{y})}C_{XX}^{(\mathbf{y})}D^{(\mathbf{y})}$. Under Assumption~\ref{ass:correlation-precision}(iii), the operator $\Theta^{(\mathbf{y})}=(C_{XX}^{(\mathbf{y})})^{-1}$ is bounded, with $\|\Theta^{(\mathbf{y})}\|_{\mathrm{op}}\le1/c$.

\textbf{Step 3:} We characterize the edges through the precision operator. The operator $D^{(\mathbf{y})}$ is block-diagonal and injective on $\mathrm{ran}(D^{(\mathbf{y})})$, so standardization does not change which off-diagonal blocks vanish. For jointly Gaussian random elements, $X_i\perp X_j\mid(X_{-(i,j)},\mathbf{Y}=\mathbf{y})$ holds if and only if the $(i,j)$ block of the precision operator vanishes \citep{solea2022copula}, and by Step~2 the precision operator is $\Theta^{(\mathbf{y})}=(C_{XX}^{(\mathbf{y})})^{-1}$.

This completes the proof of Lemma~\ref{lem:baker}.
\eop

\begin{lemma}[Bounded invertibility of the correlation operator]
\label{lem:fredholm}
Suppose parts (i) and (ii) of Assumption~\ref{ass:correlation-precision} hold. Then $c=\inf\sigma(C_{XX}^{(\mathbf{y})})>0$, so that part (iii) of Assumption~\ref{ass:correlation-precision} holds with $c$ and $c'=\|C_{XX}^{(\mathbf{y})}\|_{\mathrm{op}}$, and $\|(C_{XX}^{(\mathbf{y})})^{-1}\|_{\mathrm{op}}=1/c$.
\end{lemma}

\outline We show that the diagonal blocks of $C_{XX}^{(\mathbf{y})}$ are identity operators, write $C_{XX}^{(\mathbf{y})}$ as a compact perturbation of the identity, locate its essential spectrum by Weyl's theorem, and use injectivity to exclude zero from the spectrum.

\proofhead
\textbf{Step 1:} We show that the diagonal blocks of $C_{XX}^{(\mathbf{y})}$ are identity operators. By Step~1 of the proof of Lemma~\ref{lem:baker}, $C_{X_iX_i}^{(\mathbf{y})}=P_i$, and every block $C_{X_jX_i}^{(\mathbf{y})}$ vanishes on the orthogonal complement of $\mathrm{ran}(P_i)$. If $\Sigma_{X_iX_i}^{(\mathbf{y})}$ had a nonzero null vector $g$, the element of $\mathcal{H}_{\mathbf{X}}$ with $i$th component $g$ and all other components zero would lie in $\ker(C_{XX}^{(\mathbf{y})})$, which part (ii) excludes. Hence $P_i=I$ and $C_{X_iX_i}^{(\mathbf{y})}=I$ for every $i\in V$.

\textbf{Step 2:} We write $C_{XX}^{(\mathbf{y})}$ as a compact perturbation of the identity. By Step~1, $C_{XX}^{(\mathbf{y})}=I+K$, where the operator $K$ has zero diagonal blocks and off-diagonal blocks $C_{X_iX_j}^{(\mathbf{y})}$, $i\neq j$. By part (i), the off-diagonal blocks are Hilbert-Schmidt, and there are finitely many of them, so $K$ is compact. The operator $K$ is self-adjoint because $C_{XX}^{(\mathbf{y})}$ is.

\textbf{Step 3:} We locate the spectrum of $C_{XX}^{(\mathbf{y})}$ and conclude. When $\mathcal{H}_{\mathbf{X}}$ is finite-dimensional, the conclusion follows directly from part (ii). Otherwise, by Weyl's theorem, the essential spectrum of $I+K$ equals that of $I$, which is $\{1\}$, so every point of $\sigma(C_{XX}^{(\mathbf{y})})$ other than $1$ is an isolated eigenvalue of finite multiplicity. The operator $C_{XX}^{(\mathbf{y})}$ is positive semidefinite and, by part (ii), injective, so zero is not an eigenvalue, and hence $0\notin\sigma(C_{XX}^{(\mathbf{y})})$. The spectrum is closed and contained in $[0,\infty)$, so $c=\inf\sigma(C_{XX}^{(\mathbf{y})})>0$, and $\|(C_{XX}^{(\mathbf{y})})^{-1}\|_{\mathrm{op}}=1/c$ because $C_{XX}^{(\mathbf{y})}$ is self-adjoint. Finally, $c'=\|C_{XX}^{(\mathbf{y})}\|_{\mathrm{op}}$ is finite because every block has operator norm at most one.

This completes the proof of Lemma~\ref{lem:fredholm}.
\eop

\noindent
Lemma~\ref{lem:fredholm} also gives the approximation of the full correlation operator by its truncations, which Section~\ref{subsec:precision-graph} of the main paper uses without partial separability. By Step~1 of the proof, $P_i=I$, so the population eigenfunctions of $\Sigma_{X_iX_i}^{(\mathbf{y})}$ form an orthonormal basis of $\mathcal{H}_{X_i}$, and the projection $P_i^{d_i}$ onto the span of the first $d_i$ of them converges strongly to the identity as $d_i\to\infty$. Because each off-diagonal block $C_{X_iX_j}^{(\mathbf{y})}$ is Hilbert-Schmidt, the dominated convergence theorem applied to $\|(P_i^{d_i}-I)C_{X_iX_j}^{(\mathbf{y})}\|_{\HS}^2=\sum_{k}\|(P_i^{d_i}-I)C_{X_iX_j}^{(\mathbf{y})}e_k\|^2$, for an orthonormal basis $\{e_k\}$, and to its adjoint gives $\|P_i^{d_i}C_{X_iX_j}^{(\mathbf{y})}P_j^{d_j}-C_{X_iX_j}^{(\mathbf{y})}\|_{\HS}\to0$ as $d_i,d_j\to\infty$.

%%%%%%%%%%%%%%%%%%%%%%%%%%%%%%%%%%%%%%%%%%%%%%%%%%%%%%%%%%%%%%%%%%%%%%%%%%%%%%
\subsection{Proof of Proposition~\ref{prop:campbell}}
\label{subsec:proof-campbell}

\outline Conditional on the intensity path, the counts are Poisson and the normalized intensities are fixed. We compute the conditional factorial moments of the counts, and then take expectations by the tower property.

\proofhead
\textbf{Step 1:} We record the conditional distribution of the counts given the intensity path. Fix $k$ and condition on the entire path $\boldsymbol{\Lambda}^k$. By the definition of a Cox process (Section~\ref{sec:framework} of the main paper), $N_1^k,\ldots,N_p^k$ are conditionally independent inhomogeneous Poisson processes with intensities $\Lambda_1^k,\ldots,\Lambda_p^k$. In particular, $\xi_i^k=N_i^k(T)$ is conditionally Poisson with mean $\Xi_i^k=\int_0^T\Lambda_i^k(s)\,ds$, and for $i\neq j$ the counts $\xi_i^k$ and $\xi_j^k$ are conditionally independent. The first two factorial moments of the Poisson distribution give
\[
\E\bigl[\xi_i^k \mid \boldsymbol{\Lambda}^k\bigr]=\Xi_i^k,
\qquad
\E\bigl[\xi_i^k(\xi_i^k-1)\mid \boldsymbol{\Lambda}^k\bigr]=(\Xi_i^k)^2,
\qquad
\E\bigl[\xi_i^k\xi_j^k \mid \boldsymbol{\Lambda}^k\bigr]=\Xi_i^k\,\Xi_j^k .
\]

\textbf{Step 2:} We prove \eqref{eq:campbell-1} by the tower property. The function $\Gamma_i^k$ is $\sigma(\boldsymbol{\Lambda}^k)$-measurable, so Step~1 gives
\[
\E\bigl[\xi_i^k\,\Gamma_i^k(t)\bigr]
=
\E\Bigl[\Gamma_i^k(t)\,\E\bigl(\xi_i^k\mid\boldsymbol{\Lambda}^k\bigr)\Bigr]
=
\E\Bigl[\Xi_i^k\,\frac{\Lambda_i^k(t)}{\Xi_i^k}\Bigr]
=
\E\bigl[\Lambda_i^k(t)\bigr].
\]

\textbf{Step 3:} We prove \eqref{eq:campbell-2} and \eqref{eq:campbell-3} in the same way, using the second factorial moment for $i=j$ and conditional independence for $i\neq j$. The functions $\Gamma_{i,i}^k$ and $\Gamma_{i,j}^k$ are $\sigma(\boldsymbol{\Lambda}^k)$-measurable, so Step~1 gives
\[
\E\bigl[\xi_i^k(\xi_i^k-1)\,\Gamma_{i,i}^k(s,t)\bigr]
=
\E\Bigl[(\Xi_i^k)^2\,\frac{\Lambda_i^k(s)\Lambda_i^k(t)}{(\Xi_i^k)^2}\Bigr]
=
\E\bigl[\Lambda_i^k(s)\Lambda_i^k(t)\bigr],
\]
\[
\E\bigl[\xi_i^k\xi_j^k\,\Gamma_{i,j}^k(s,t)\bigr]
=
\E\Bigl[\Xi_i^k\Xi_j^k\,\frac{\Lambda_i^k(s)\Lambda_j^k(t)}{\Xi_i^k\Xi_j^k}\Bigr]
=
\E\bigl[\Lambda_i^k(s)\Lambda_j^k(t)\bigr].
\]
The three identities are the first- and second-order Campbell formulas for a Cox process, as in \citet[\S3.2]{kingman1993poisson}, \citet{daley2003introduction}, and \citet{moller2004statistical}.

This completes the proof of Proposition~\ref{prop:campbell}.
\eop

%%%%%%%%%%%%%%%%%%%%%%%%%%%%%%%%%%%%%%%%%%%%%%%%%%%%%%%%%%%%%%%%%%%%%%%%%%%%%%
\subsection{Proof of Proposition~\ref{prop:separability}}
\label{subsec:proof-separability}

\outline We order the truncated coordinates mode by mode, so that partial separability makes their covariance block diagonal. We invert blockwise, return to the component-major order, and standardize to obtain the truncated precision blocks. The same argument, applied to the full sequence of coordinates, yields the full precision operator.

\proofhead
\textbf{Step 1:} We compute the covariance of the truncated coordinates and its inverse. Under partial separability, $\eta_i^{(\mathbf{y}),m}=\phi_m^{(\mathbf{y})}$, so the population KL coefficients are $\alpha_i^{(\mathbf{y}),m}=a_{i,m}^{(\mathbf{y})}$. Order the coordinates by mode, $\beta=(\beta_1,\ldots,\beta_d)$ with $\beta_m=(a_{1,m}^{(\mathbf{y})},\ldots,a_{p,m}^{(\mathbf{y})})\in\mathbb{R}^p$. By partial separability, $\mathrm{Cov}(\beta_m,\beta_{m'})=\delta_{mm'}Q_m^{(\mathbf{y})}$, so
\[
\mathrm{Cov}(\beta)=\mathrm{blockdiag}\bigl(Q_1^{(\mathbf{y})},\ldots,Q_d^{(\mathbf{y})}\bigr),
\qquad
\mathrm{Cov}(\beta)^{-1}=\mathrm{blockdiag}\bigl((Q_1^{(\mathbf{y})})^{-1},\ldots,(Q_d^{(\mathbf{y})})^{-1}\bigr).
\]

\textbf{Step 2:} We return to the component-major order and standardize to obtain the truncated precision blocks. With the coordinates ordered as $\alpha=(\bm{\alpha}_1,\ldots,\bm{\alpha}_p)$, the $(i,j)$ block of $\{\mathrm{Cov}(\alpha)\}^{-1}$ is the $d\times d$ diagonal matrix with entries $[(Q_m^{(\mathbf{y})})^{-1}]_{ij}$ for $m=1,\ldots,d$. Passing from covariance to correlation replaces $\mathrm{Cov}(\alpha)$ by $C_{XX}^{(\mathbf{y}),\bm{d}}=(D^{\bm{d}})^{-1}\mathrm{Cov}(\alpha)(D^{\bm{d}})^{-1}$ with $D^{\bm{d}}=\mathrm{diag}_{(i,m)}(\mu_i^{(\mathbf{y}),m})^{1/2}$, so that $\Theta^{(\mathbf{y}),\bm{d}}=D^{\bm{d}}\{\mathrm{Cov}(\alpha)\}^{-1}D^{\bm{d}}$, and its $(i,j)$ block is
\[
\mathrm{diag}_m\bigl\{(\mu_i^{(\mathbf{y}),m}\mu_j^{(\mathbf{y}),m})^{1/2}[ (Q_m^{(\mathbf{y})})^{-1}]_{ij}\bigr\}
=
\mathrm{diag}_m[ (R_m^{(\mathbf{y})})^{-1}]_{ij},
\]
because $\mu_i^{(\mathbf{y}),m}=[Q_m^{(\mathbf{y})}]_{ii}$ and $(R_m^{(\mathbf{y})})^{-1}=D_m\,(Q_m^{(\mathbf{y})})^{-1}D_m$ with $D_m=\mathrm{diag}([Q_m^{(\mathbf{y})}]_{ii})^{1/2}$. The positive diagonal scaling preserves zero patterns, so
\[
E^{(\mathbf{y}),\bm{d}}
=
\bigl\{(i,j):\exists\,m\le d,\ [ (R_m^{(\mathbf{y})})^{-1}]_{ij}\neq0\bigr\}
=
\bigcup_{m=1}^d\mathcal{E}\bigl((R_m^{(\mathbf{y})})^{-1}\bigr)
=
\bigcup_{m=1}^d\mathcal{E}\bigl((Q_m^{(\mathbf{y})})^{-1}\bigr).
\]

\textbf{Step 3:} We treat the full precision operator in the same way. The common basis $\{\phi_m^{(\mathbf{y})}\}$ induces the orthogonal decomposition $\mathcal{H}_{\mathbf{X}}\cong\bigoplus_{m\ge1}\mathbb{R}^p$, and by partial separability $C_{XX}^{(\mathbf{y})}$ is block diagonal with respect to it, with $m$th block $R_m^{(\mathbf{y})}$. Since $\inf_m\lambda_{\min}(R_m^{(\mathbf{y})})\ge c>0$, the operator $\Theta^{(\mathbf{y})}=(C_{XX}^{(\mathbf{y})})^{-1}$ is block diagonal with blocks $(R_m^{(\mathbf{y})})^{-1}$, and its $(i,j)$ component block is the operator $\sum_{m\ge1}[ (R_m^{(\mathbf{y})})^{-1}]_{ij}\,(\phi_m^{(\mathbf{y})}\otimes\phi_m^{(\mathbf{y})})$. The block vanishes if and only if $[ (R_m^{(\mathbf{y})})^{-1}]_{ij}=0$ for every $m$, and, as in Step~2, $[ (R_m^{(\mathbf{y})})^{-1}]_{ij}=0$ if and only if $[ (Q_m^{(\mathbf{y})})^{-1}]_{ij}=0$. Hence $E^{(\mathbf{y})}=\bigcup_{m\ge1}\mathcal{E}((R_m^{(\mathbf{y})})^{-1})=\bigcup_{m\ge1}\mathcal{E}((Q_m^{(\mathbf{y})})^{-1})$, and the final claim follows by comparing the expressions for $E^{(\mathbf{y}),\bm{d}}$ and $E^{(\mathbf{y})}$.

This completes the proof of Proposition~\ref{prop:separability}.
\eop

%%%%%%%%%%%%%%%%%%%%%%%%%%%%%%%%%%%%%%%%%%%%%%%%%%%%%%%%%%%%%%%%%%%%%%%%%%%%%%
\subsection{Proof of Theorem~\ref{thm:intensity-covariance}}
\label{subsec:proofs-intensity}
\label{subsec:proofs-aux}

Throughout this proof, we fix $i,j\in V$, suppress the superscript ${}^{(\mathbf{y})}$ when no confusion arises, and write $n_{\mathrm{eff}}=n_{\mathrm{eff}}(\mathbf{y})$. Following \citet{sun2025graphical}, we represent the moment estimators in the reproducing kernel Hilbert space $\mathcal{H}_T$ on $[0,T]$ with kernel $\kappa_h$, which exists by the conditions on $K$ in Section~\ref{app:prelim}, and in the space $\mathcal{H}_{T^2}$ on $[0,T]^2$ with kernel $\kappa_h^{(2)}((s,t),(s',t'))=\kappa_h(s,s')\kappa_h(t,t')$. For a density $\Gamma$ on $[0,T]$, let $\mu(\Gamma)=\int_0^T\kappa_h(\cdot,u)\Gamma(u)\,du\in\mathcal{H}_T$ denote its kernel mean embedding, and let $\mu^{(2)}(\Gamma\times\Gamma')\in\mathcal{H}_{T^2}$ denote the embedding of a product density. Define the weighted sums
\[
\tilde{\rho}_i
=
\sum_{k=1}^n w_k(\mathbf{y})
\sum_{\ell=1}^{\xi_i^k}
\kappa_h\bigl(\cdot,T_i^{k,\ell}\bigr),
\qquad
\tilde{\rho}_{i,j}
=
\sum_{k=1}^n w_k(\mathbf{y})
\sum_{(\ell,\ell')}
\kappa_h^{(2)}\bigl(\cdot,(T_i^{k,\ell},T_j^{k,\ell'})\bigr),
\]
where, as in~\eqref{eq:gamma-hat-biv}, the inner sum runs over all $\ell\le\xi_i^k$ and $\ell'\le\xi_j^k$, with $\ell\neq\ell'$ when $i=j$. The sums are elements of $\mathcal{H}_T$ and $\mathcal{H}_{T^2}$, respectively, and by \eqref{eq:gamma-hat}--\eqref{eq:rho-hat-2} of the main paper and the reproducing property,
\begin{equation}
\label{eq:rho-hat-rkhs}
\hat{\rho}_i(t)=w_h(t)\,\langle\tilde{\rho}_i,\kappa_h(\cdot,t)\rangle_{\mathcal{H}_T},
\qquad
\hat{\rho}_{i,j}(s,t)=w_h(s)w_h(t)\,\langle\tilde{\rho}_{i,j},\kappa_h^{(2)}(\cdot,(s,t))\rangle_{\mathcal{H}_{T^2}}.
\end{equation}
The smoothed conditional means $\bar{\rho}_i$ and $\bar{\rho}_{i,j}$ are defined by~\eqref{eq:rho-hat-rkhs} with $\tilde{\rho}_i$ and $\tilde{\rho}_{i,j}$ replaced by their conditional expectations $\E(\tilde{\rho}_i\mid\{\mathbf{Y}^k\})$ and $\E(\tilde{\rho}_{i,j}\mid\{\mathbf{Y}^k\})$.

\medskip
\outline Each moment estimator is a boundary-corrected evaluation of a weighted sum $\tilde{\rho}_i$ or $\tilde{\rho}_{i,j}$, which we treat as a random element of $\mathcal{H}_T$ or $\mathcal{H}_{T^2}$. We split the error of the estimator into a stochastic part (the deviation of the weighted sum from its conditional mean given the covariates) and a bias part (the deviation of the smoothed conditional mean from the target moment). Lemma~\ref{lem:mean-embeddings} identifies the conditional mean, Lemma~\ref{lem:embedding-fluctuation} bounds the stochastic part by a second-moment calculation in which the effective local sample size $n_{\mathrm{eff}}$ appears, and Lemma~\ref{lem:intensity-bias} bounds the bias by Taylor expansions in time and in the covariates. The proof of the theorem then evaluates the stochastic part pointwise by the reproducing property, adds the bias, and derives the rates for the covariance kernels and operators by a Taylor expansion of the logarithm in the definition of $\hat{G}_{i,j}$.

\begin{lemma}[Weighted mean embeddings]
\label{lem:mean-embeddings}
Suppose Assumption~\ref{ass:X-second-moment} holds. Then
\vspace{-0.01in}
\begin{align*}
\E\bigl(\tilde{\rho}_i\mid\{\mathbf{Y}^k\}\bigr)
&=
\sum_{k=1}^n w_k(\mathbf{y})\,
\E\bigl[\xi_i^k\,\mu(\Gamma_i^k)\mid\mathbf{Y}^k\bigr],
\\
\E\bigl(\tilde{\rho}_{i,j}\mid\{\mathbf{Y}^k\}\bigr)
&=
\sum_{k=1}^n w_k(\mathbf{y})\,
\E\bigl[\xi_i^k(\xi_j^k-\mathbf{1}\{i=j\})\,\mu^{(2)}(\Gamma_i^k\times\Gamma_j^k)\mid\mathbf{Y}^k\bigr],
\end{align*}
and the $\mathcal{H}_T$- and $\mathcal{H}_{T^2}$-norms of the conditional means are bounded uniformly in $n$, $i$, $j$, and $\mathbf{y}$.
\end{lemma}

\outline We compute the conditional mean of each replicate's sum by the reproducing property, average over replicates with the deterministic weights, and bound the norms of the embeddings using the boundedness of the intensity moments.

\proofhead
\textbf{Step 1:} We compute the conditional mean of one replicate's first-order sum. Fix $k$. Conditional on $\Lambda_i^k$ and $\xi_i^k$, the event times $\{T_i^{k,\ell}\}_{\ell=1}^{\xi_i^k}$ are i.i.d.\ with density $\Gamma_i^k$. For $f\in\mathcal{H}_T$, the reproducing property gives $\langle f,\sum_{\ell}\kappa_h(\cdot,T_i^{k,\ell})\rangle_{\mathcal{H}_T}=\sum_{\ell}f(T_i^{k,\ell})$, so that
\[
\E\Bigl[
  \Bigl\langle
    f,
    \sum_{\ell=1}^{\xi_i^k}\kappa_h(\cdot,T_i^{k,\ell})
  \Bigr\rangle_{\mathcal{H}_T}
  \Bigm|
  \Lambda_i^k,\xi_i^k
\Bigr]
=
\xi_i^k\,\E_{U\sim\Gamma_i^k}[f(U)]
=
\xi_i^k\,\langle f,\mu(\Gamma_i^k)\rangle_{\mathcal{H}_T}.
\]
Taking conditional expectations given $\mathbf{Y}^k$ and summing over $k$ with the weights $w_k(\mathbf{y})$ yields the first identity.

\textbf{Step 2:} We treat the second-order sums in the same way. Conditional on $\boldsymbol{\Lambda}^k$, $\xi_i^k$, and $\xi_j^k$, each of the $\xi_i^k(\xi_j^k-\mathbf{1}\{i=j\})$ pairs $(T_i^{k,\ell},T_j^{k,\ell'})$ in the inner sum has density $\Gamma_i^k\times\Gamma_j^k$. The reproducing property of $\kappa_h^{(2)}$ then gives the second identity, as in Step~1.

\textbf{Step 3:} We bound the norms of the conditional means. For a bounded function $g$ on $[0,T]$, write $\mu(g)=\int_0^T\kappa_h(\cdot,u)g(u)\,du$. By Step~1, Fubini's theorem, and the conditional form of~\eqref{eq:campbell-1}, for $f\in\mathcal{H}_T$,
\[
\E\bigl[\xi_i^k\langle f,\mu(\Gamma_i^k)\rangle_{\mathcal{H}_T}\bigm|\mathbf{Y}^k\bigr]
=
\int_0^Tf(u)\,\E\bigl[\xi_i^k\Gamma_i^k(u)\mid\mathbf{Y}^k\bigr]\,du
=
\bigl\langle f,\mu\bigl(\rho_i^{(\mathbf{Y}^k)}\bigr)\bigr\rangle_{\mathcal{H}_T},
\]
so that $\E[\xi_i^k\mu(\Gamma_i^k)\mid\mathbf{Y}^k]=\mu(\rho_i^{(\mathbf{Y}^k)})$. Since $K$ is a probability density, $\int_0^T\kappa_h(s,u)\,du\le1$ for every $s$, and hence
\[
\bigl\|\mu(g)\bigr\|_{\mathcal{H}_T}^2
=
\iint_{[0,T]^2}\kappa_h(s,u)\,g(s)\,g(u)\,ds\,du
\le
T\,\|g\|_\infty^2.
\]
By the first property following Assumption~\ref{ass:X-second-moment}, $\|\rho_i^{(\mathbf{Y}^k)}\|_\infty\le e^{4M}$, so the $\mathcal{H}_T$-norm of $\E(\tilde{\rho}_i\mid\{\mathbf{Y}^k\})$ is at most $T^{1/2}e^{4M}$, because the weights sum to one. In the same way, \eqref{eq:campbell-2} and~\eqref{eq:campbell-3} give $\E[\xi_i^k(\xi_j^k-\mathbf{1}\{i=j\})\mu^{(2)}(\Gamma_i^k\times\Gamma_j^k)\mid\mathbf{Y}^k]=\mu^{(2)}(\rho_{i,j}^{(\mathbf{Y}^k)})$, whose $\mathcal{H}_{T^2}$-norm is at most $T\|\rho_{i,j}^{(\mathbf{Y}^k)}\|_\infty\le Te^{4M}$.

This completes the proof of Lemma~\ref{lem:mean-embeddings}.
\eop

\begin{lemma}[Fluctuations of weighted mean embeddings]
\label{lem:embedding-fluctuation}
Suppose Assumption~\ref{ass:X-second-moment} holds. Then
\[
\bigl\|
  \tilde{\rho}_i
  - \E\bigl(\tilde{\rho}_i\mid\{\mathbf{Y}^k\}\bigr)
\bigr\|_{\mathcal{H}_T}
=
O_P\bigl(n_{\mathrm{eff}}^{-1/2}h^{-1/2}\bigr),
\qquad
\bigl\|
  \tilde{\rho}_{i,j}
  - \E\bigl(\tilde{\rho}_{i,j}\mid\{\mathbf{Y}^k\}\bigr)
\bigr\|_{\mathcal{H}_{T^2}}
=
O_P\bigl(n_{\mathrm{eff}}^{-1/2}h^{-1}\bigr).
\]
\end{lemma}

\outline The centered weighted sum is a sum of independent, mean-zero random elements of $\mathcal{H}_T$. Its second moment is the weighted sum of the replicate-level second moments, which we bound using the boundedness of $K$ and the fourth moments of the event counts, and Markov's inequality gives the rate.

\proofhead
\textbf{Step 1:} We write the centered sum as a weighted sum of independent, mean-zero random elements. Let $Z_{i,k}=\sum_{\ell=1}^{\xi_i^k}\kappa_h(\cdot,T_i^{k,\ell})$, so that
\[
\tilde{\rho}_i-\E\bigl(\tilde{\rho}_i\mid\{\mathbf{Y}^k\}\bigr)
=
\sum_{k=1}^n w_k(\mathbf{y})
\bigl\{Z_{i,k}-\E(Z_{i,k}\mid\mathbf{Y}^k)\bigr\}.
\]
Conditional on the covariates, the summands are independent across replicates and have mean zero.

\textbf{Step 2:} We bound the second moment of the centered sum. By independence, and since the variance of a random element is at most its second moment,
\begin{align*}
\E\Bigl[
  \bigl\|
    \tilde{\rho}_i-\E(\tilde{\rho}_i\mid\{\mathbf{Y}^k\})
  \bigr\|_{\mathcal{H}_T}^2
  \Bigm|
  \{\mathbf{Y}^k\}
\Bigr]
&=
\sum_{k=1}^n w_k(\mathbf{y})^2\,
\E\Bigl[
  \bigl\|Z_{i,k}-\E(Z_{i,k}\mid\mathbf{Y}^k)\bigr\|_{\mathcal{H}_T}^2
  \Bigm|
  \mathbf{Y}^k
\Bigr]
\\
&\le
\sum_{k=1}^n w_k(\mathbf{y})^2\,
\E\bigl[\|Z_{i,k}\|_{\mathcal{H}_T}^2\mid\mathbf{Y}^k\bigr].
\end{align*}
Because $\|K\|_\infty\le M_K$, $\|Z_{i,k}\|_{\mathcal{H}_T}^2=\sum_{\ell,\ell'}\kappa_h(T_i^{k,\ell},T_i^{k,\ell'})\le(\xi_i^k)^2M_Kh^{-1}$, and $\E\{(\xi_i^k)^2\mid\mathbf{Y}^k\}\le C$ by the third property following Assumption~\ref{ass:X-second-moment}. Hence the second moment is at most $Ch^{-1}\sum_kw_k(\mathbf{y})^2=Ch^{-1}/n_{\mathrm{eff}}$.

\textbf{Step 3:} We conclude by Markov's inequality, and treat the second-order sums in the same way. Markov's inequality and Step~2 give the first bound. For the second bound, the element $Z_{i,j,k}=\sum_{(\ell,\ell')}\kappa_h^{(2)}(\cdot,(T_i^{k,\ell},T_j^{k,\ell'}))$ satisfies $\|Z_{i,j,k}\|_{\mathcal{H}_{T^2}}^2\le(\xi_i^k\xi_j^k)^2M_K^2h^{-2}$, and $\E\{(\xi_i^k\xi_j^k)^2\mid\mathbf{Y}^k\}\le C$ by the Cauchy-Schwarz inequality and the third property following Assumption~\ref{ass:X-second-moment}. Steps~1 and~2 with $Z_{i,j,k}$ in place of $Z_{i,k}$ then give the rate $n_{\mathrm{eff}}^{-1/2}h^{-1}$.

This completes the proof of Lemma~\ref{lem:embedding-fluctuation}.
\eop

\begin{lemma}[Bias of kernel-smoothed conditional intensities]
\label{lem:intensity-bias}
Suppose Assumption~\ref{ass:rho-smooth-y} of the main paper and Assumptions~\ref{ass:X-second-moment} and~\ref{ass:design} hold. Then
\[
\bigl\|\bar{\rho}_i-\rho_i^{(\mathbf{y})}\bigr\|_\infty
=
O_P\{h+h_Y^2+h_Y(nh_Y^{q_c})^{-1/2}\},
\qquad
\bigl\|\bar{\rho}_{i,j}-\rho_{i,j}^{(\mathbf{y})}\bigr\|_\infty
=
O_P\{h+h_Y^2+h_Y(nh_Y^{q_c})^{-1/2}\}.
\]
\end{lemma}

\outline By Lemma~\ref{lem:mean-embeddings} and Proposition~\ref{prop:campbell}, the smoothed conditional mean is a kernel average in time of a covariate-weighted average of the conditional moments. We split its deviation from the target into a covariate part and a temporal part, and we bound the two parts by Taylor expansions in the covariate and in time.

\proofhead
\textbf{Step 1:} We express the smoothed conditional mean through the conditional moments. By Lemma~\ref{lem:mean-embeddings}, the reproducing property, and the conditional form of~\eqref{eq:campbell-1},
\begin{align*}
\bigl\langle\E(\tilde{\rho}_i\mid\{\mathbf{Y}^k\}),\kappa_h(\cdot,t)\bigr\rangle_{\mathcal{H}_T}
&=
\sum_{k=1}^nw_k(\mathbf{y})\int_0^T\kappa_h(t,u)\,\E\bigl[\xi_i^k\Gamma_i^k(u)\mid\mathbf{Y}^k\bigr]\,du
\\
&=
\int_0^T\kappa_h(t,u)\,\bar{m}(u)\,du,
\end{align*}
where $\bar{m}(u)=\sum_kw_k(\mathbf{y})\,\rho_i^{(\mathbf{Y}^k)}(u)$. Since $w_h(t)\int_0^T\kappa_h(t,u)\,du=1$,
\begin{align*}
\bar{\rho}_i(t)-\rho_i^{(\mathbf{y})}(t)
&=
w_h(t)\int_0^T\kappa_h(t,u)\bigl\{\bar{m}(u)-\rho_i^{(\mathbf{y})}(u)\bigr\}\,du
\\
&\quad+
w_h(t)\int_0^T\kappa_h(t,u)\bigl\{\rho_i^{(\mathbf{y})}(u)-\rho_i^{(\mathbf{y})}(t)\bigr\}\,du.
\end{align*}

\textbf{Step 2:} We bound the first (covariate) term by a Taylor expansion in $\mathbf{y}_c$. Because $\kappa_h\ge0$ and $w_h(t)\int_0^T\kappa_h(t,u)\,du=1$, the first term is at most $\sup_u|\bar{m}(u)-\rho_i^{(\mathbf{y})}(u)|$. Fix $u$ and write $m(\mathbf{y}_c)=\rho_i^{(\mathbf{y}_c,\mathbf{y}_d)}(u)$. Let $\mathcal{N}$ be the neighborhood of $\mathbf{y}_c$ in Assumption~\ref{ass:rho-smooth-y}, and let $\delta$ be its radius. On $\mathcal{N}$, $m$ is twice continuously differentiable with second derivatives bounded uniformly in $u$, so a second-order Taylor expansion of $m$ around $\mathbf{y}_c$ gives
\begin{align*}
\sum_{k\in\mathcal{S}_{\mathbf{y}_d}:\,\mathbf{Y}_c^k\in\mathcal{N}} w_k(\mathbf{y})\bigl\{m(\mathbf{Y}_c^k)-m(\mathbf{y}_c)\bigr\}
&=
\nabla m(\mathbf{y}_c)^\top \sum_{k\in\mathcal{S}_{\mathbf{y}_d}:\,\mathbf{Y}_c^k\in\mathcal{N}} w_k(\mathbf{y})\bigl(\mathbf{Y}_c^k-\mathbf{y}_c\bigr)
\\
&\quad+O\Bigl(\sum_{k\in\mathcal{S}_{\mathbf{y}_d}} w_k(\mathbf{y})\bigl\|\mathbf{Y}_c^k-\mathbf{y}_c\bigr\|^2\Bigr).
\end{align*}
The replicates with covariates outside $\mathcal{N}$ contribute at most $2e^{4M}\sum_{k:\mathbf{Y}_c^k\notin\mathcal{N}}w_k(\mathbf{y})$ to $\bar{m}(u)-m(\mathbf{y}_c)$, because $\rho_i^{(\mathbf{y})}$ is bounded by $e^{4M}$ for every $\mathbf{y}$. Under Assumption~\ref{ass:design} and the conditions on $K_c$, the second-order term is $O_P(h_Y^2)$. The first-order term is a kernel-weighted average of $\mathbf{Y}_c^k-\mathbf{y}_c$ over a random design, with mean $O(h_Y^2)$ and standard deviation $O\{h_Y(nh_Y^{q_c})^{-1/2}\}$, so it is $O_P\{h_Y^2+h_Y(nh_Y^{q_c})^{-1/2}\}$. Both bounds hold uniformly in $u$, because the derivatives of $m$ are bounded uniformly in $u$, as in the bias analysis of the Nadaraya-Watson estimator \citep[Chapter~3]{fan1996local}. The Gaussian tails of $K_c$ make the total weight outside $\mathcal{N}$ of order $h_Y^{-q_c}\exp\{-\delta^2/(C_Kh_Y^2)\}=o(h_Y^2)$.

\textbf{Step 3:} We bound the second (temporal) term by a Taylor expansion in time. By the second property following Assumption~\ref{ass:X-second-moment}, $|\rho_i^{(\mathbf{y})}(u)-\rho_i^{(\mathbf{y})}(t)|\le C|u-t|$. Because $K$ is symmetric, $w_h(t)\le3$ for all $t\in[0,T]$ once $h$ is small, and $\int_0^T\kappa_h(t,u)|u-t|\,du\le h\int_{\mathbb{R}}|v|K(v)\,dv\le M_Kh$. Hence the second term is at most $3CM_Kh$, uniformly in $t$.

\textbf{Step 4:} We treat the second-order moments in the same way. With $\bar{m}$ replaced by $\sum_kw_k(\mathbf{y})\,\rho_{i,j}^{(\mathbf{Y}^k)}(u,v)$, Steps~1 to~3 apply to $\bar{\rho}_{i,j}$. Indeed, Assumption~\ref{ass:rho-smooth-y} covers $\rho_{i,j}^{(\mathbf{y})}$, and by the second property following Assumption~\ref{ass:X-second-moment}, $\rho_{i,j}^{(\mathbf{y})}(u,v)$ is Lipschitz in $(u,v)$. Both parts then have the orders of Steps~2 and~3, uniformly in $(s,t)$.

This completes the proof of Lemma~\ref{lem:intensity-bias}.
\eop

\medskip
\noindent
{\bf Proof of the theorem:}
\textbf{Step 1:} We bound the stochastic part of $\hat{\rho}_i$ uniformly in time. By~\eqref{eq:rho-hat-rkhs}, $\hat{\rho}_i(t)-\bar{\rho}_i(t)=w_h(t)\langle\tilde{\rho}_i-\E(\tilde{\rho}_i\mid\{\mathbf{Y}^k\}),\kappa_h(\cdot,t)\rangle_{\mathcal{H}_T}$. Since $\|\kappa_h(\cdot,t)\|_{\mathcal{H}_T}^2=\kappa_h(t,t)\le M_Kh^{-1}$ and $w_h(t)\le3$, the Cauchy-Schwarz inequality gives
\[
\|\hat{\rho}_i-\bar{\rho}_i\|_\infty
\le
Ch^{-1/2}\,
\bigl\|
  \tilde{\rho}_i-\E(\tilde{\rho}_i\mid\{\mathbf{Y}^k\})
\bigr\|_{\mathcal{H}_T}
=
O_P(n_{\mathrm{eff}}^{-1/2}h^{-1}),
\]
where the last equality is Lemma~\ref{lem:embedding-fluctuation}.

\textbf{Step 2:} We add the bias and prove part (i). By Step~1, Lemma~\ref{lem:intensity-bias}, and~\eqref{eq:neff-vs-n},
\[
\|\hat{\rho}_i-\rho_i\|_\infty
\le
\|\hat{\rho}_i-\bar{\rho}_i\|_\infty
+
\|\bar{\rho}_i-\rho_i\|_\infty
=
O_P\Bigl(
  (n h_Y^{q_c})^{-1/2} h^{-1}
  + h
  + h_Y^2
\Bigr).
\]

The term $h_Y(nh_Y^{q_c})^{-1/2}$ of Lemma~\ref{lem:intensity-bias} is absorbed in $(nh_Y^{q_c})^{-1/2}h^{-1}$, because $h_Y\le h^{-1}$ for all large $n$.

\textbf{Step 3:} We prove the rate for $\hat{\rho}_{i,j}$ in part (ii) in the same way, working in $\mathcal{H}_{T^2}$. Here $\|\kappa_h^{(2)}(\cdot,(s,t))\|_{\mathcal{H}_{T^2}}=\{\kappa_h(s,s)\kappa_h(t,t)\}^{1/2}\le M_Kh^{-1}$, so Lemma~\ref{lem:embedding-fluctuation} gives $\|\hat{\rho}_{i,j}-\bar{\rho}_{i,j}\|_\infty=O_P(n_{\mathrm{eff}}^{-1/2}h^{-2})$. Lemma~\ref{lem:intensity-bias} and~\eqref{eq:neff-vs-n} then give the rate in part (ii).

\textbf{Step 4:} We derive the rates for the covariance kernels and operators from the moment rates. The first property following Assumption~\ref{ass:X-second-moment} and parts (i) and (ii) imply that, with probability tending to one, all moments and moment estimates inside the logarithms in~\eqref{eq:G-identity} and in the definition of $\hat{G}_{i,j}$ are bounded away from zero, uniformly in $(s,t)$. A first-order Taylor expansion of the logarithm then gives
\[
\|\hat{G}_{i,j}-G_{i,j}\|_\infty
\le
C
\Bigl(
  \|\hat{\rho}_{i,j}-\rho_{i,j}\|_\infty
  +
  \|\hat{\rho}_i-\rho_i\|_\infty
  +
  \|\hat{\rho}_j-\rho_j\|_\infty
\Bigr),
\]
which yields the rate for $\hat{G}_{i,j}$. Finally, by the kernel representation~\eqref{eq:sigma-operator},
\[
\bigl\|\hat{\Sigma}_{X_iX_i}-\Sigma_{X_iX_i}\bigr\|_{\HS}^2
=
\int_0^T\!\!\int_0^T
\bigl\{
  \hat{G}_{i,i}(s,t)-G_{i,i}(s,t)
\bigr\}^2\,ds\,dt
\le
T^2 \|\hat{G}_{i,i}-G_{i,i}\|_\infty^2,
\]
and the same computation with $\hat{G}_{i,j}$ in place of $\hat{G}_{i,i}$ gives $\|\hat{\Sigma}_{X_iX_j}-\Sigma_{X_iX_j}\|_{\HS}\le T\|\hat{G}_{i,j}-G_{i,j}\|_\infty$ for every pair $(i,j)$, which gives the rate for the covariance operators.

This completes the proof of Theorem~\ref{thm:intensity-covariance}.
\eop

%%%%%%%%%%%%%%%%%%%%%%%%%%%%%%%%%%%%%%%%%%%%%%%%%%%%%%%%%%%%%%%%%%%%%%%%%%%%%%
\subsection{Proof of Theorem~\ref{thm:correlation}}
\label{subsec:proofs-precision}

Throughout this subsection, write $\alpha_i^m=\alpha_i^{(\mathbf{y}),m}$, $\eta_i^m=\eta_i^{(\mathbf{y}),m}$, $\hat{\eta}_i^m=\hat{\eta}_i^{(\mathbf{y}),m}$, $\mu_i^m=\mu_i^{(\mathbf{y}),m}$, and $\hat{\mu}_i^m=\hat{\mu}_i^{(\mathbf{y}),m}$, and recall $r_n=(nh_Y^{q_c})^{-1/2}h^{-2}+h+h_Y^2$. Following Section~\ref{subsec:precision-graph} of the main paper, we identify the estimated and population truncated operators with their coordinate matrices in the bases of retained estimated and population eigenfunctions, respectively, so the Hilbert-Schmidt distance between $\hat{C}_{XX}^{(\mathbf{y}),\nu}$ and $C_{XX}^{(\mathbf{y}),\bm{d}}$ is the Frobenius distance between their coordinate matrices. The sign of each $\hat{\eta}_i^m$ is chosen so that $\langle\hat{\eta}_i^m,\eta_i^m\rangle\ge0$. A sign change of an estimated eigenfunction changes the signs of one row and one column of the coordinate matrix, so it changes neither the block norms nor the estimated graph.

\medskip
\outline We first prove Lemma~\ref{thm:KL-covariance}, which bounds the errors of the estimated KL covariances and correlations entrywise. Part (i) of the theorem follows by summing the entrywise errors over the finitely many retained coordinates. For part (ii), we compare each thresholded block with the corresponding block of $C_{XX}^{(\mathbf{y}),\bm{d}}$, separately for retained and for zeroed blocks.

\begin{lemma}[Local KL covariance estimation]
\label{thm:KL-covariance}
Suppose the conditions of Theorem~\ref{thm:intensity-covariance} and Assumption~\ref{ass:eig-separation} of the main paper hold. Let $\widehat{\mathrm{Cov}}(\alpha_i^{m},\alpha_j^{m'})$ denote the empirical covariance defined in \eqref{eq:cov-alpha}, and let $\widehat{\mathrm{Cor}}(\alpha_i^{m},\alpha_j^{m'})=\widehat{\mathrm{Cov}}(\alpha_i^{m},\alpha_j^{m'})/(\hat{\mu}_i^{m}\hat{\mu}_j^{m'})^{1/2}$. Assume in addition that $r_n = o(\nu_{\bm{d}}^{(\mathbf{y})})$ and $r_n = o(\mu_{\bm{d}}^{(\mathbf{y})})$. Then, for each $(i,j)\in V\times V$,
\[
\max_{1\le m\le d_i,\,1\le m'\le d_j}
\bigl|
  \widehat{\mathrm{Cov}}(\alpha_i^{m},\alpha_j^{m'})
  -
  \mathrm{Cov}(\alpha_i^{m},\alpha_j^{m'})
\bigr|
=
O_P\Bigl(
  (\nu_{\bm{d}}^{(\mathbf{y})})^{-1}\, r_n
\Bigr),
\]
and consequently
\[
\max_{1\le m\le d_i,\,1\le m'\le d_j}
\bigl|
  \widehat{\mathrm{Cor}}(\alpha_i^{m},\alpha_j^{m'})
  -
  \mathrm{Cor}(\alpha_i^{m},\alpha_j^{m'})
\bigr|
=
O_P\Bigl(
  (\nu_{\bm{d}}^{(\mathbf{y})})^{-1}
  (\mu_{\bm{d}}^{(\mathbf{y})})^{-1}\, r_n
\Bigr).
\]
\end{lemma}

\outline We split the error of each estimated KL covariance into a kernel part and an eigenfunction part. We bound the first by Theorem~\ref{thm:intensity-covariance} and the second by perturbation theory for eigenfunctions, and we then pass from covariances to correlations by bounding the estimated eigenvalues away from zero.

\proofhead
\textbf{Step 1:} We decompose the error of each estimated KL covariance into a kernel part and an eigenfunction part. By~\eqref{eq:cov-alpha},
\begin{align*}
\widehat{\mathrm{Cov}}(\alpha_i^m,\alpha_j^{m'})
&=
\iint_{[0,T]^2}
\hat{G}_{i,j}(s,t)\,
\hat{\eta}_i^m(s)\hat{\eta}_j^{m'}(t)\,ds\,dt,
\\
\mathrm{Cov}(\alpha_i^m,\alpha_j^{m'})
&=
\iint_{[0,T]^2}
G_{i,j}(s,t)\,
\eta_i^m(s)\eta_j^{m'}(t)\,ds\,dt,
\end{align*}
so that
\begin{align}
&\bigl|
  \widehat{\mathrm{Cov}}(\alpha_i^m,\alpha_j^{m'})
  -
  \mathrm{Cov}(\alpha_i^m,\alpha_j^{m'})
\bigr|
\nonumber\\
&\qquad{\le}\;
\iint
\bigl|
  \hat{G}_{i,j}(s,t)-G_{i,j}(s,t)
\bigr|\,
\bigl|
  \hat{\eta}_i^m(s)\hat{\eta}_j^{m'}(t)
\bigr|\,ds\,dt
\nonumber\\
&\qquad{+}\;
\iint
\bigl|
  G_{i,j}(s,t)
\bigr|\,
\bigl|
  \hat{\eta}_i^m(s)\hat{\eta}_j^{m'}(t)-\eta_i^m(s)\eta_j^{m'}(t)
\bigr|\,ds\,dt
\nonumber\\
&\qquad{\equiv}\;
\Psi_1 + \Psi_2.
\label{eq:KLcov-decomposition}
\end{align}

\textbf{Step 2:} We bound the kernel part $\Psi_1$ by Theorem~\ref{thm:intensity-covariance}. By the Cauchy-Schwarz inequality and the unit norm of the eigenfunctions, $\int_0^T|\hat{\eta}_i^m(s)|\,ds\le T^{1/2}$, so that
\[
\Psi_1
\le
T\,\|\hat{G}_{i,j}-G_{i,j}\|_\infty
=
O_P(r_n),
\]
where the last equality is Theorem~\ref{thm:intensity-covariance}(ii).

\textbf{Step 3:} We bound the eigenfunction part $\Psi_2$ by a perturbation bound for the eigenfunctions. By the Cauchy-Schwarz inequality,
\begin{align*}
\Psi_2
&\le
\Bigl(
  \iint G_{i,j}(s,t)^2\,ds\,dt
\Bigr)^{1/2}
\bigl\|
  \hat{\eta}_i^m\otimes\hat{\eta}_j^{m'}
  -
  \eta_i^m\otimes\eta_j^{m'}
\bigr\|_{\HS}
\\
&\le
\|\Sigma_{X_iX_j}\|_{\HS}
\Bigl(
\|\hat{\eta}_i^m-\eta_i^m\|_{\mathcal{H}_{X_i}}
+
\|\hat{\eta}_j^{m'}-\eta_j^{m'}\|_{\mathcal{H}_{X_j}}
\Bigr),
\end{align*}
where $\|\Sigma_{X_iX_j}\|_{\HS}$ is finite because $\Sigma_X^{(\mathbf{y})}$ is trace-class. Under Assumption~\ref{ass:eig-separation}, perturbation bounds for eigenfunctions of compact self-adjoint operators \citep[e.g., Lemma~S4 of][]{lee2023nonparametric} give
\[
\max_{1\le m\le d_i}
\|\hat{\eta}_i^m-\eta_i^m\|_{\mathcal{H}_{X_i}}
\le
\frac{4}{\nu_{\bm{d}}^{(\mathbf{y})}}\,
\|\hat{\Sigma}_{X_iX_i}-\Sigma_{X_iX_i}\|_{\mathrm{op}},
\]
and similarly for $\hat{\eta}_j^{m'}-\eta_j^{m'}$. The operator norm is at most the Hilbert-Schmidt norm, which is $O_P(r_n)$ by Theorem~\ref{thm:intensity-covariance}(ii). Hence $\max_{m\le d_i,\,m'\le d_j}\Psi_2=O_P\{(\nu_{\bm{d}}^{(\mathbf{y})})^{-1}r_n\}$, and Steps~1 to~3 give the bound for the covariances.

\textbf{Step 4:} We pass from covariances to correlations by bounding the estimated eigenvalues away from zero. Write
\[
\widehat{\mathrm{Cor}}-\mathrm{Cor}
=
\frac{\widehat{\mathrm{Cov}}-\mathrm{Cov}}
     {(\hat{\mu}_i^m\hat{\mu}_j^{m'})^{1/2}}
+
\mathrm{Cov}\cdot
\Bigl\{
  (\hat{\mu}_i^m\hat{\mu}_j^{m'})^{-1/2}-(\mu_i^m\mu_j^{m'})^{-1/2}
\Bigr\}.
\]
By Weyl's inequality, $|\hat{\mu}_i^m-\mu_i^m|\le\|\hat{\Sigma}_{X_iX_i}-\Sigma_{X_iX_i}\|_{\mathrm{op}}=O_P(r_n)$, and the condition $r_n=o(\mu_{\bm{d}}^{(\mathbf{y})})$ ensures $\hat{\mu}_i^m\ge\mu_i^m/2$ for all $m\le d_i$ with probability tending to one. The first term is therefore $O_P\{(\mu_{\bm{d}}^{(\mathbf{y})})^{-1}(\nu_{\bm{d}}^{(\mathbf{y})})^{-1}r_n\}$. For the second term, $|\mathrm{Cov}(\alpha_i^m,\alpha_j^{m'})|\le(\mu_i^m\mu_j^{m'})^{1/2}$ by the Cauchy-Schwarz inequality, and a first-order expansion of $x\mapsto x^{-1/2}$ gives
\[
(\mu_i^m\mu_j^{m'})^{1/2}
\Bigl|(\hat{\mu}_i^m\hat{\mu}_j^{m'})^{-1/2}-(\mu_i^m\mu_j^{m'})^{-1/2}\Bigr|
\le
C\Bigl(
\frac{|\hat{\mu}_i^m-\mu_i^m|}{\mu_i^m}
+
\frac{|\hat{\mu}_j^{m'}-\mu_j^{m'}|}{\mu_j^{m'}}
\Bigr)
=
O_P\bigl\{(\mu_{\bm{d}}^{(\mathbf{y})})^{-1} r_n\bigr\}.
\]
Adding the two bounds yields the bound for the correlations.

This completes the proof of Lemma~\ref{thm:KL-covariance}.
\eop

\medskip
\noindent
{\bf Proof of the theorem:}
\textbf{Step 1:} We prove part (i) by summing the entrywise bounds of Lemma~\ref{thm:KL-covariance}. At a fixed truncation level, $\nu_{\bm{d}}^{(\mathbf{y})}$ and $\mu_{\bm{d}}^{(\mathbf{y})}$ are fixed positive constants by Assumption~\ref{ass:eig-separation}, and $r_n\to0$, so the conditions of Lemma~\ref{thm:KL-covariance} hold. The diagonal blocks of $\hat{C}_{XX}^{(\mathbf{y}),\nu}$ and $C_{XX}^{(\mathbf{y}),\bm{d}}$ are both identities, and the entries of each off-diagonal $(i,j)$ block of the difference are $\widehat{\mathrm{Cor}}(\alpha_i^m,\alpha_j^{m'})-\mathrm{Cor}(\alpha_i^m,\alpha_j^{m'})$, $m\le d_i$, $m'\le d_j$. The difference has at most $p^2d_{\max}^2$ entries, so Lemma~\ref{thm:KL-covariance} gives
\begin{align*}
\|\hat{C}_{XX}^{(\mathbf{y}),\nu}-C_{XX}^{(\mathbf{y}),\bm{d}}\|_{\HS}
&\le
p\,d_{\max}\max_{i\neq j}\max_{m\le d_i,\,m'\le d_j}
\bigl|\widehat{\mathrm{Cor}}(\alpha_i^m,\alpha_j^{m'})-\mathrm{Cor}(\alpha_i^m,\alpha_j^{m'})\bigr|
\\
&=
O_P\bigl\{p\,d_{\max}(\nu_{\bm{d}}^{(\mathbf{y})}\mu_{\bm{d}}^{(\mathbf{y})})^{-1}r_n\bigr\},
\end{align*}
which is part (i). With $\bm{d}$ and $p$ fixed, the prefactor is a constant, so the bound is $O_P(r_n)$.

\textbf{Step 2:} We prove part (ii) by comparing each thresholded block with the corresponding block of $C_{XX}^{(\mathbf{y}),\bm{d}}$. Write $[\hat{C}]_{ij}$ and $[C]_{ij}$ for the off-diagonal $(i,j)$ blocks of $\hat{C}_{XX}^{(\mathbf{y}),\nu}$ and $C_{XX}^{(\mathbf{y}),\bm{d}}$, and $e_{ij}=\|[\hat{C}]_{ij}-[C]_{ij}\|_{\HS}$. A retained block, with $\|[\hat{C}]_{ij}\|_{\HS}\ge\tau_c$, has error $e_{ij}$. A zeroed block, with $\|[\hat{C}]_{ij}\|_{\HS}<\tau_c$, has error $\|[C]_{ij}\|_{\HS}\le\|[\hat{C}]_{ij}\|_{\HS}+e_{ij}<\tau_c+e_{ij}$. The diagonal blocks are identities in both operators. Summing the squared errors over the at most $p^2$ off-diagonal blocks and using $(a+b)^2\le2a^2+2b^2$, we obtain
\[
\bigl\|
  \hat{C}_{XX}^{(\mathbf{y}),\nu,\tau_c}
  - C_{XX}^{(\mathbf{y}),\bm{d}}
\bigr\|_{\HS}
\le
\sqrt{2}\,\|\hat{C}_{XX}^{(\mathbf{y}),\nu}-C_{XX}^{(\mathbf{y}),\bm{d}}\|_{\HS}
+
\sqrt{2}\,p\,\tau_c.
\]
By part (i) and the condition $\tau_c^{-1}r_n\to0$, the first term is $o_P(\tau_c)$, so the right-hand side is $O_P(\tau_c)$, which is part (ii).

This completes the proof of Theorem~\ref{thm:correlation}.
\eop

%%%%%%%%%%%%%%%%%%%%%%%%%%%%%%%%%%%%%%%%%%%%%%%%%%%%%%%%%%%%%%%%%%%%%%%%%%%%%%
\subsection{Proof of Theorem~\ref{thm:precision-graph}}
\label{subsec:proof-psd}

\outline Lemma~\ref{lem:psd} shows that $C_{XX}^{(\mathbf{y}),\bm{d}}$ and its thresholded estimate are uniformly positive definite, so that the Moore-Penrose inverse is an ordinary inverse with probability tending to one. Part (i) of the theorem then follows from the resolvent identity and Theorem~\ref{thm:correlation}(ii). For part (ii), we show that the blocks of the estimated precision operator on non-edges fall below $\tau_p$ and that those on edges stay above it, and we combine the two by a union bound over the finitely many pairs.

\begin{lemma}[Positive-definiteness and invertibility]
\label{lem:psd}
Fix a truncation level $\bm{d}$, and let $C_{XX}^{(\mathbf{y}),\bm{d}}$ be the compression of $C_{XX}^{(\mathbf{y})}$ to the retained subspace. Under Assumption~\ref{ass:correlation-precision}(iii):
\begin{enumerate}[label=(\roman*),leftmargin=*]
\item $\lambda_{\min}(C_{XX}^{(\mathbf{y}),\bm{d}})\ge c$, so $C_{XX}^{(\mathbf{y}),\bm{d}}$ is
invertible with $\|(C_{XX}^{(\mathbf{y}),\bm{d}})^{-1}\|_{\mathrm{op}}\le 1/c$;
\item under the conditions of Theorem~\ref{thm:correlation},
$\lambda_{\min}(\hat{C}_{XX}^{(\mathbf{y}),\nu,\tau_c})\ge c/2$ with probability tending to one, so $\hat{C}_{XX}^{(\mathbf{y}),\nu,\tau_c}$ is positive definite and its Moore-Penrose inverse equals its ordinary inverse with probability tending to one;
\item under the conditions of Theorem~\ref{thm:intensity-covariance} and Assumption~\ref{ass:eig-separation}, $\hat{\mu}_i^{(\mathbf{y}),m}\ge\mu_i^{(\mathbf{y}),m}/2>0$
for all $i\in V$ and $m\le d_i$ with probability tending to one, so each scaling matrix $\hat{D}_i^{(\mathbf{y})}=\mathrm{diag}\{(\hat{\mu}_i^{(\mathbf{y}),1})^{1/2},\ldots,(\hat{\mu}_i^{(\mathbf{y}),\hat{d}_i})^{1/2}\}$ of Section~\ref{subsec:coord-formulas} is invertible with probability tending to one;
\item under the conditions of Theorem~\ref{thm:precision-graph}, $\lambda_{\min}(\hat{\Theta}^{(\mathbf{y}),\nu,\tau_c,\tau_p})\ge1/(2c')$ with probability tending to one, so the thresholded precision matrix entering the criterion~\eqref{eq:lw-gic} is positive definite with probability tending to one.
\end{enumerate}
\end{lemma}

\outline For part (i), we restrict the quadratic form of $C_{XX}^{(\mathbf{y})}$ to the retained subspace. For parts (ii) and (iii), we apply Weyl's inequality to the smallest eigenvalue of the thresholded estimate and to the retained eigenvalues of the covariance operators, using Theorems~\ref{thm:correlation} and~\ref{thm:intensity-covariance}. Part (iv) applies Weyl's inequality once more, to the precision matrix after the $\tau_p$-threshold, using Theorem~\ref{thm:precision-graph}.

\proofhead
\textbf{Step 1:} We prove part (i) by restricting the quadratic form of $C_{XX}^{(\mathbf{y})}$ to the retained subspace. Let $P^{\bm{d}}$ be the orthogonal projection onto the retained subspace. For $f$ in its range, $P^{\bm{d}}f=f$, so $\langle f,C_{XX}^{(\mathbf{y}),\bm{d}}f\rangle=\langle P^{\bm{d}}f,C_{XX}^{(\mathbf{y})}P^{\bm{d}}f\rangle=\langle f,C_{XX}^{(\mathbf{y})}f\rangle\ge c\|f\|^2$, because $\sigma(C_{XX}^{(\mathbf{y})})\subset[c,c']$ by Assumption~\ref{ass:correlation-precision}(iii). Hence $\lambda_{\min}(C_{XX}^{(\mathbf{y}),\bm{d}})\ge c$, and the inverse is bounded by $1/c$.

\textbf{Step 2:} We prove part (ii) by applying Weyl's inequality to the smallest eigenvalue. By Weyl's inequality and Theorem~\ref{thm:correlation}(ii),
\[
\bigl|\lambda_{\min}(\hat{C}_{XX}^{(\mathbf{y}),\nu,\tau_c})-\lambda_{\min}(C_{XX}^{(\mathbf{y}),\bm{d}})\bigr|
\le
\bigl\|\hat{C}_{XX}^{(\mathbf{y}),\nu,\tau_c}-C_{XX}^{(\mathbf{y}),\bm{d}}\bigr\|_{\mathrm{op}}
\le
\bigl\|\hat{C}_{XX}^{(\mathbf{y}),\nu,\tau_c}-C_{XX}^{(\mathbf{y}),\bm{d}}\bigr\|_{\HS}
=O_P(\tau_c).
\]
Since $\lambda_{\min}(C_{XX}^{(\mathbf{y}),\bm{d}})\ge c$ by Step~1 and $\tau_c\to0$, the smallest eigenvalue of the estimate exceeds $c/2$ with probability tending to one. On the corresponding event, the estimate is positive definite, hence invertible, and its Moore-Penrose inverse coincides with its ordinary inverse.

\textbf{Step 3:} We prove part (iii) by applying Weyl's inequality to the retained eigenvalues. By Weyl's inequality and Theorem~\ref{thm:intensity-covariance}(ii), $|\hat{\mu}_i^{(\mathbf{y}),m}-\mu_i^{(\mathbf{y}),m}|\le\|\hat{\Sigma}_{X_iX_i}^{(\mathbf{y})}-\Sigma_{X_iX_i}^{(\mathbf{y})}\|_{\mathrm{op}}=O_P(r_n)\to0$. For $m\le d_i$, $\mu_i^{(\mathbf{y}),m}\ge\mu_{\bm{d}}^{(\mathbf{y})}>0$, so $\hat{\mu}_i^{(\mathbf{y}),m}\ge\mu_i^{(\mathbf{y}),m}/2$ with probability tending to one.

\textbf{Step 4:} We prove part (iv) by comparing the thresholded estimate with $\Theta^{(\mathbf{y}),\bm{d}}$. Part (iv) uses Theorem~\ref{thm:precision-graph}, whose proof uses only parts (i) to (iii). Because $C_{XX}^{(\mathbf{y}),\bm{d}}$ is a compression of $C_{XX}^{(\mathbf{y})}$ and $\sigma(C_{XX}^{(\mathbf{y})})\subset[c,c']$, $\lambda_{\max}(C_{XX}^{(\mathbf{y}),\bm{d}})\le c'$, so $\lambda_{\min}(\Theta^{(\mathbf{y}),\bm{d}})\ge1/c'$. By Theorem~\ref{thm:precision-graph}(ii), with probability tending to one the $\tau_p$-threshold sets to zero exactly the off-diagonal blocks $(i,j)\notin E^{(\mathbf{y}),\bm{d}}$, on which $[\Theta^{(\mathbf{y}),\bm{d}}]_{ij}=0$. On this event, $\hat{\Theta}^{(\mathbf{y}),\nu,\tau_c,\tau_p}-\Theta^{(\mathbf{y}),\bm{d}}$ is obtained from $\hat{\Theta}^{(\mathbf{y}),\nu,\tau_c}-\Theta^{(\mathbf{y}),\bm{d}}$ by setting some of its blocks to zero, so its Hilbert-Schmidt norm is at most $\|\hat{\Theta}^{(\mathbf{y}),\nu,\tau_c}-\Theta^{(\mathbf{y}),\bm{d}}\|_{\HS}=O_P(\tau_c)$ by Theorem~\ref{thm:precision-graph}(i). Weyl's inequality and $\tau_c\to0$ then give $\lambda_{\min}(\hat{\Theta}^{(\mathbf{y}),\nu,\tau_c,\tau_p})\ge1/(2c')$ with probability tending to one.

This completes the proof of Lemma~\ref{lem:psd}.
\eop

\medskip
\noindent
{\bf Proof of the theorem:}
\textbf{Step 1:} We prove part (i) by the resolvent identity. Write $\hat{C}=\hat{C}_{XX}^{(\mathbf{y}),\nu,\tau_c}$, $C=C_{XX}^{(\mathbf{y}),\bm{d}}$, $\hat{\Theta}=\hat{\Theta}^{(\mathbf{y}),\nu,\tau_c}$, and $\Theta=\Theta^{(\mathbf{y}),\bm{d}}$. By Lemma~\ref{lem:psd}(i), $\|\Theta\|_{\mathrm{op}}\le1/c$, and by Lemma~\ref{lem:psd}(ii), with probability tending to one, $\hat{C}$ is invertible with $\|\hat{\Theta}\|_{\mathrm{op}}\le2/c$. On the corresponding event, $\hat{\Theta}-\Theta=-\hat{\Theta}(\hat{C}-C)\Theta$, so
\[
\|\hat{\Theta}-\Theta\|_{\HS}
\le
\|\hat{\Theta}\|_{\mathrm{op}}\,\|\hat{C}-C\|_{\HS}\,\|\Theta\|_{\mathrm{op}}
\le
\frac{2}{c^2}\,\|\hat{C}-C\|_{\HS}
=
O_P(\tau_c),
\]
where the last equality is Theorem~\ref{thm:correlation}(ii).

\textbf{Step 2:} We show that non-edges are excluded with probability tending to one. If $(i,j)\notin E^{(\mathbf{y}),\bm{d}}$, then $[\Theta]_{ij}=0$, and by Step~1, $\|[\hat{\Theta}]_{ij}\|_{\HS}\le\|\hat{\Theta}-\Theta\|_{\HS}=O_P(\tau_c)$. Since $\tau_c/\tau_p\to0$, it follows that $\mathbb{P}(\|[\hat{\Theta}]_{ij}\|_{\HS}\ge\tau_p)\to0$.

\textbf{Step 3:} We show that edges are retained with probability tending to one. Let $\theta_{\min}(\mathbf{y})=\min_{(i,j)\in E^{(\mathbf{y}),\bm{d}}}\|[\Theta]_{ij}\|_{\HS}$, which is positive because the minimum is over finitely many nonzero blocks. For $(i,j)\in E^{(\mathbf{y}),\bm{d}}$, the triangle inequality and Step~1 give $\bigl|\|[\hat{\Theta}]_{ij}\|_{\HS}-\|[\Theta]_{ij}\|_{\HS}\bigr|\le\|\hat{\Theta}-\Theta\|_{\HS}=O_P(\tau_c)$, so $\|[\hat{\Theta}]_{ij}\|_{\HS}\ge\theta_{\min}(\mathbf{y})/2$ with probability tending to one. Since $\tau_p\to0$, we have $\tau_p<\theta_{\min}(\mathbf{y})/2$ for all large $n$, so $\mathbb{P}(\|[\hat{\Theta}]_{ij}\|_{\HS}\ge\tau_p)\to1$.

\textbf{Step 4:} We combine Steps~2 and~3 to prove part (ii) and the final claim. A union bound over the $p(p-1)/2$ pairs gives $\mathbb{P}(\hat{E}^{(\mathbf{y}),\nu,\tau_c,\tau_p}\neq E^{(\mathbf{y}),\bm{d}})\to0$, which is part (ii). Under the additional conditions, Proposition~\ref{prop:separability} gives $E^{(\mathbf{y}),\bm{d}}=E^{(\mathbf{y})}$, which yields the final claim.

This completes the proof of Theorem~\ref{thm:precision-graph}.
\eop

%%%%%%%%%%%%%%%%%%%%%%%%%%%%%%%%%%%%%%%%%%%%%%%%%%%%%%%%%%%%%%%%%%%%%%%%%%%%%%
\section{Implementation Details}
\label{app:implementation}

In this section, we give the coordinate-level formulas behind the correlation operator of Section~\ref{subsec:precision-graph} of the main paper, and the locally weighted generalized information criterion that selects the thresholds $(\tau_c,\tau_p)$. We also comment on the choice of the bandwidths. Algorithm~\ref{alg:clgcp} of the main paper combines these steps into the complete procedure.

%%%%%%%%%%%%%%%%%%%%%%%%%%%%%%%%%%%%%%%%%%%%%%%%%%%%%%%%%%%%%%%%%%%%%%%%%%%%%%
\subsection{Coordinate-level formulas}
\label{subsec:coord-formulas}

The estimated covariances of the KL coefficients are computed from the kernels $\hat{G}_{i,j}^{(\mathbf{y})}$ and the estimated eigenfunctions. For $i,j\in V$, $m\in\{1,\ldots,\hat{d}_i\}$, and $m'\in\{1,\ldots,\hat{d}_j\}$,
\begin{align}
\widehat{\mathrm{var}}\bigl(\alpha_i^{(\mathbf{y}),m}\bigr)
=
\bigl\langle
  \hat{\eta}_i^{(\mathbf{y}),m},
  \hat{\Sigma}_{X_i X_i}^{(\mathbf{y})}\hat{\eta}_i^{(\mathbf{y}),m}
\bigr\rangle_{\mathcal{H}_{X_i}}
=
\iint_{[0,T]^2}
\hat{G}_{i,i}^{(\mathbf{y})}(s,t)\,
\hat{\eta}_i^{(\mathbf{y}),m}(s)\,
\hat{\eta}_i^{(\mathbf{y}),m}(t)\,ds\,dt
= \hat{\mu}_i^{(\mathbf{y}),m},
\label{eq:var-alpha}
\\
\widehat{\mathrm{Cov}}\bigl(\alpha_i^{(\mathbf{y}),m},\alpha_j^{(\mathbf{y}),m'}\bigr)
=
\bigl\langle
  \hat{\eta}_i^{(\mathbf{y}),m},
  \hat{\Sigma}_{X_i X_j}^{(\mathbf{y})}\hat{\eta}_j^{(\mathbf{y}),m'}
\bigr\rangle_{\mathcal{H}_{X_i}}
=
\iint_{[0,T]^2}
\hat{G}_{i,j}^{(\mathbf{y})}(s,t)\,
\hat{\eta}_i^{(\mathbf{y}),m}(s)\,
\hat{\eta}_j^{(\mathbf{y}),m'}(t)\,ds\,dt,
\label{eq:cov-alpha}
\end{align}
where the last equality in~\eqref{eq:var-alpha} holds because $\hat{\eta}_i^{(\mathbf{y}),m}$ is a unit-norm eigenfunction of $\hat{\Sigma}_{X_i X_i}^{(\mathbf{y})}$. Let $\hat{\Sigma}_{\bm{\alpha}\bm{\alpha}}^{(\mathbf{y})}\in\mathbb{R}^{D_p\times D_p}$ collect these entries, so that its $(i,j)$ block is the $\hat{d}_i\times \hat{d}_j$ matrix of estimated covariances between $\bm{\alpha}_i^{(\mathbf{y})}$ and $\bm{\alpha}_j^{(\mathbf{y})}$. With $\hat{D}_i^{(\mathbf{y})}=\mathrm{diag}\{(\hat{\mu}_i^{(\mathbf{y}),1})^{1/2},\ldots,(\hat{\mu}_i^{(\mathbf{y}),\hat{d}_i})^{1/2}\}$ and $\hat{D}^{(\mathbf{y})}=\mathrm{blockdiag}(\hat{D}_1^{(\mathbf{y})},\ldots,\hat{D}_p^{(\mathbf{y})})$, the coordinate matrix of the truncated empirical correlation operator is
\[
[\hat{C}_{XX}^{(\mathbf{y}),\nu}]
=
\bigl(\hat{D}^{(\mathbf{y})}\bigr)^{-1}\,
\hat{\Sigma}_{\bm{\alpha}\bm{\alpha}}^{(\mathbf{y})}\,
\bigl(\hat{D}^{(\mathbf{y})}\bigr)^{-1}.
\]
Because the functions $\hat{\eta}_i^{(\mathbf{y}),m}$ are orthonormal eigenfunctions of $\hat{\Sigma}_{X_i X_i}^{(\mathbf{y})}$, the diagonal blocks of $[\hat{C}_{XX}^{(\mathbf{y}),\nu}]$ are identity matrices, and the $(m,m')$ entry of its $(i,j)$ block is $\widehat{\mathrm{Cov}}(\alpha_i^{(\mathbf{y}),m},\alpha_j^{(\mathbf{y}),m'})/(\hat{\mu}_i^{(\mathbf{y}),m}\hat{\mu}_j^{(\mathbf{y}),m'})^{1/2}$. The thresholding and inversion of Section~\ref{subsec:precision-graph} of the main paper operate on this matrix, and the Hilbert-Schmidt norm of each block is the Frobenius norm of the corresponding submatrix.

%%%%%%%%%%%%%%%%%%%%%%%%%%%%%%%%%%%%%%%%%%%%%%%%%%%%%%%%%%%%%%%%%%%%%%%%%%%%%%
\subsection{Locally weighted generalized information criterion}
\label{subsec:lwgic}

For given $(\tau_c,\tau_p)$, let $\hat{\Theta}^{(\mathbf{y}),\nu,\tau_c,\tau_p}$ be the operator obtained from $\hat{\Theta}^{(\mathbf{y}),\nu,\tau_c}$ by setting to zero every off-diagonal block whose Hilbert-Schmidt norm is below $\tau_p$, so that its nonzero off-diagonal blocks are indexed by $\hat{E}^{(\mathbf{y}),\nu,\tau_c,\tau_p}$. We select the thresholds with a Gaussian working model for the standardized KL coefficients, in which each replicate enters with its kernel weight $w_k(\mathbf{y})$ in~\eqref{eq:weights}. Let $W(\mathbf{y})=\sum_{k\in\mathcal{S}_{\mathbf{y}_d}}\kappa_c(\mathbf{y}_c,\mathbf{Y}_c^k)$ be the local kernel mass of Section~\ref{subsec:precision-graph} of the main paper, which equals $n_{\mathbf{y}_d}$ when every replicate in $\mathcal{S}_{\mathbf{y}_d}$ has $\kappa_c=1$. Under the working model, the kernel-weighted local log-likelihood of a candidate precision matrix $\Theta\in\mathbb{R}^{D_p\times D_p}$ is \citep[cf.][]{solea2022copula}
\begin{equation}
\label{eq:local-loglik}
\ell_{\mathrm{loc}}(\Theta;\mathbf{y}) = \frac{W(\mathbf{y})}{2} \Bigl\{ \log\det(\Theta) - \mathrm{tr}\bigl(\Theta\,[\hat{C}_{XX}^{(\mathbf{y}),\nu}]\bigr) \Bigr\},
\end{equation}
up to an additive constant that does not depend on $\Theta$, where $\log\det(\Theta)$ is read as the log pseudo-determinant when $\Theta$ is singular. By Lemma~\ref{lem:psd}(iv), under the conditions of Theorem~\ref{thm:precision-graph} the thresholded matrix $\hat{\Theta}^{(\mathbf{y}),\nu,\tau_c,\tau_p}$ is positive definite with probability tending to one, so $\ell_{\mathrm{loc}}$ is then a genuine Gaussian log-likelihood on the retained subspace. Across the grid of $(\tau_c,\tau_p)$, however, a candidate can be singular or indefinite, because setting blocks to zero does not preserve positive definiteness. For such candidates, the implementation takes $\log\det(\Theta)$ to be the sum of the logarithms of the eigenvalues of $\Theta$ that exceed $10^{-8}$. The locally weighted generalized information criterion is
\begin{equation}
\label{eq:lw-gic}
\mathrm{lwGIC}(\tau_c,\tau_p;\mathbf{y})
=
-2\,\ell_{\mathrm{loc}}\bigl(
  [\hat{\Theta}^{(\mathbf{y}),\nu,\tau_c,\tau_p}];\mathbf{y}
\bigr)
+
a\bigl(W(\mathbf{y})\bigr)\,
\mathrm{df}\bigl(
  \hat{\Theta}^{(\mathbf{y}),\nu,\tau_c,\tau_p}
\bigr),
\end{equation}
where $a(\cdot)$ is a penalty weight and $\mathrm{df}(\cdot)$ measures the complexity of the selected graph. In our implementation, $\mathrm{df}(\hat{\Theta}^{(\mathbf{y}),\nu,\tau_c,\tau_p})=|\{(i,j)\in\hat{E}^{(\mathbf{y}),\nu,\tau_c,\tau_p}: i<j\}|$, the number of selected edges, and $a(n)=\sqrt{n}$. Counting edges rather than the $\hat{d}_i\hat{d}_j$ entries of each retained block charges every edge the same amount, whatever the truncation levels of its two components. Because $\sqrt{n}>\log n$ for every $n\ge1$, the penalty is heavier than that of BIC and favors sparser graphs. The choices $a(n)=2$ (AIC) and $a(n)=\log n$ (BIC) are also possible. At each $\mathbf{y}$, we evaluate the criterion on a grid of $(\tau_c,\tau_p)$ and take its minimizer $(\hat{\tau}_c,\hat{\tau}_p)$. Because the log-likelihood is built from the kernel-weighted estimates and both terms depend on $W(\mathbf{y})$, the selected thresholds adapt to the local density of observations in covariate space and to the local strength of dependence.

%%%%%%%%%%%%%%%%%%%%%%%%%%%%%%%%%%%%%%%%%%%%%%%%%%%%%%%%%%%%%%%%%%%%%%%%%%%%%%
\subsection{Bandwidth selection}
\label{subsec:bandwidth}

In practice, the bandwidths are chosen from the data and depart in two respects from the deterministic sequences assumed in the main paper. The median heuristic yields a covariate bandwidth $h_Y$ that stays bounded away from zero rather than a shrinking one, and the Sheather-Jones rule attains $h\to0$ only because event times are pooled across the local neighborhood. Both rules should therefore be read as finite-sample defaults.

%%%%%%%%%%%%%%%%%%%%%%%%%%%%%%%%%%%%%%%%%%%%%%%%%%%%%%%%%%%%%%%%%%%%%%%%%%%%%%
\section{Additional Simulation Details}
\label{app:sim-details}

As in Section~\ref{sec:studies} of the main paper, all replicates belong to a single discrete stratum, so we drop the discrete part of the covariate and write the scalar continuous covariate as $Y$ and its value as $y$. In this section, we give the full block specifications of the within-group precision matrices $\Theta_0^{(y)}$ in Section~\ref{sec:studies} of the main paper and illustrate the simulation designs. In all three topologies, for $i,j\in\{1,\ldots,v\}$,
\begin{equation*}
    [\Theta_0^{(y)}]_{ij} = \begin{cases}
        \begin{bmatrix}
            c_1(y) & 0\\
            0 & c_2(y)\\
        \end{bmatrix} & i = j,\\[14pt]
        \begin{bmatrix}
            c_3(y) & 0\\
            0 & c_4(y)\\
        \end{bmatrix} & i \neq j \text{ and processes } i \text{ and } j \text{ are connected},\\[14pt]
        \mathbf{0} & \text{otherwise},
    \end{cases}
\end{equation*}
where $c_1(y)=4$ and $c_2(y)=3$, and $c_3$ and $c_4$ follow the linear or the jump trend. The topologies differ only in which processes of a group are connected. In the banded topology, process $i$ is connected to processes $i-1$ and $i+1$ where they exist, so that $\Theta_0^{(y)}$ is block tridiagonal. In the hub topology, the first process of each group is connected to the other $v-1$ processes, which are not connected to one another. In the complete topology, all $v$ processes of each group are connected to one another.

\begin{figure}[t!]
\centering
\includegraphics[scale=0.5]{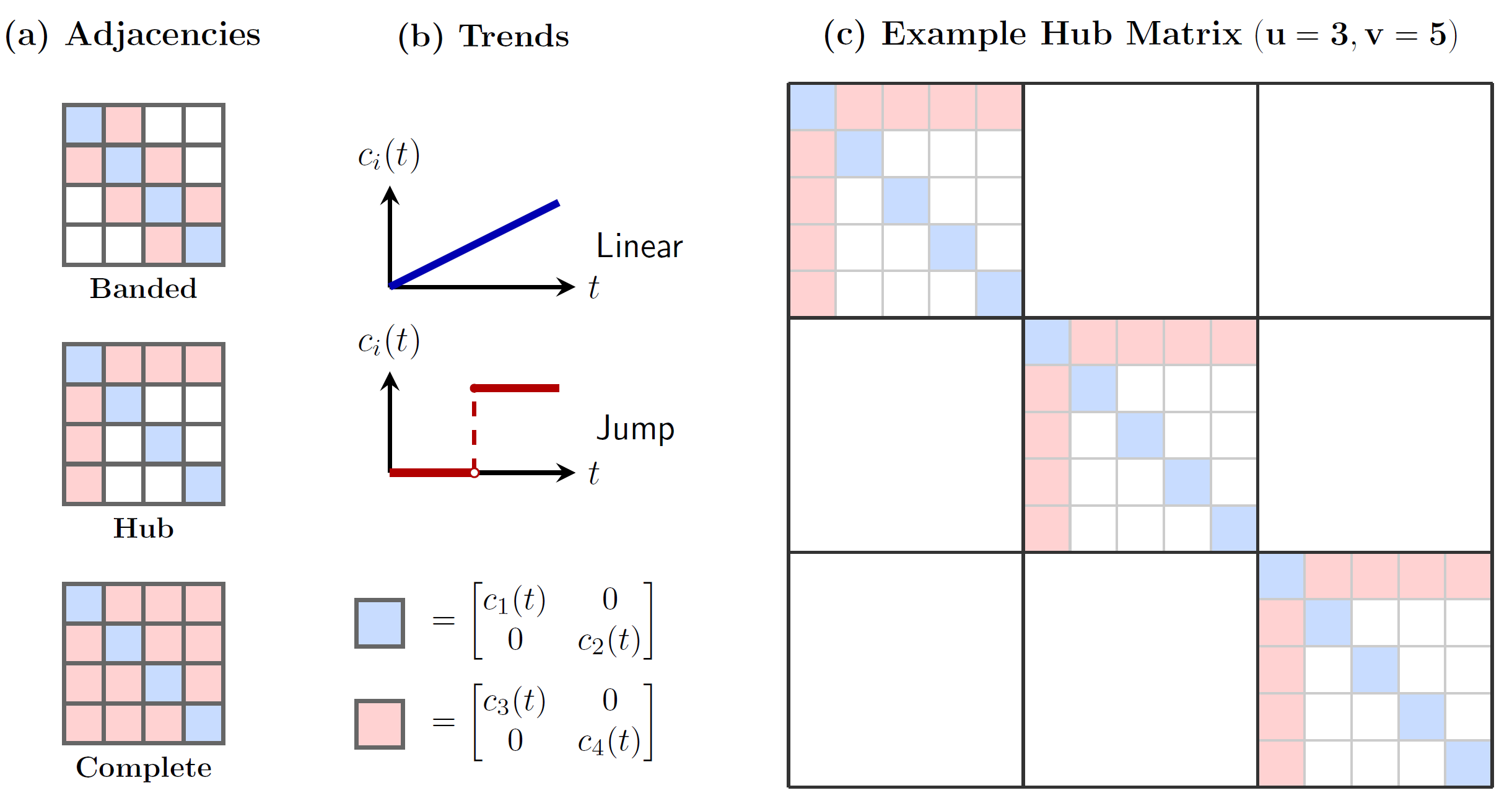}
\caption{Simulation designs. (a) Block patterns of the within-group precision matrix $\Theta_0^{(y)}$ in the banded, hub, and complete topologies with $v=4$. Blue cells are diagonal blocks, red cells are the off-diagonal blocks present in the topology, and white cells are zero blocks. (b) Entries of the blue and red $2\times2$ blocks, and the linear and jump trends of the off-diagonal entries $c_3$ and $c_4$ as functions of the covariate, which is denoted by $t$ in the panel. The diagonal entries $c_1=4$ and $c_2=3$ are constant. (c) Precision matrix $\Theta^{(y)}=I_u\otimes\Theta_0^{(y)}$ of a hub design with $u=3$ groups of $v=5$ processes, whose graph has $12$ edges and $3$ connected components.}
\label{fig:simu-setup}
\end{figure}

\begin{figure}[t!]
\centering
\includegraphics[width=0.7\textwidth]{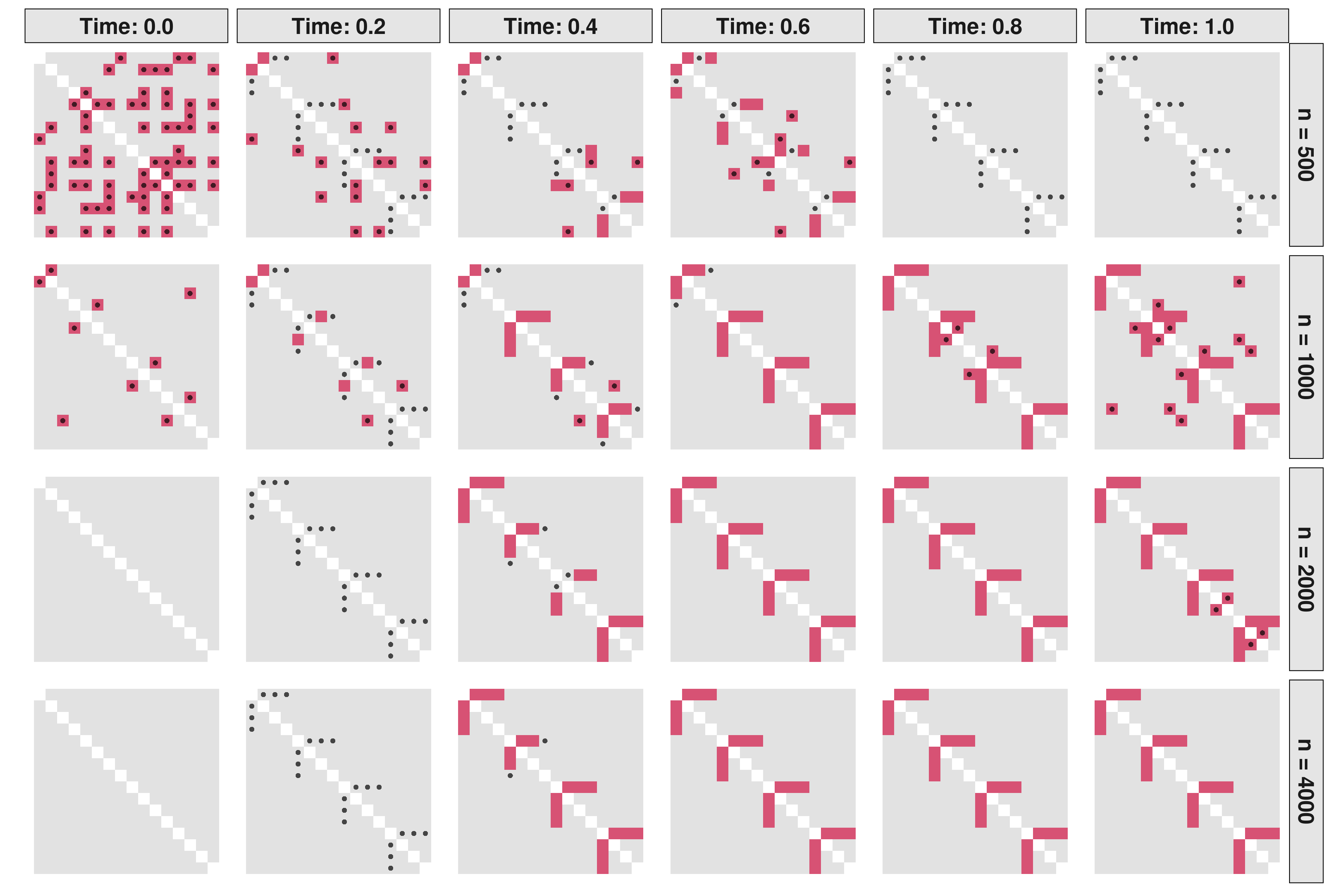}
\caption{Estimated edge sets in an example run of the hub design under the linear trend, at six query points $y$ (columns, labeled Time) and four sample sizes (rows). Red cells mark estimated edges, and black dots mark errors, which are false positives on red cells and false negatives on gray cells. The true graph is empty at $y=0$ and has $12$ edges, three per group, elsewhere.}
\label{fig:simu-heatmap}
\end{figure}

Figure~\ref{fig:simu-setup} illustrates the designs. Because $\Theta^{(y)}$ is block diagonal across groups, as in panel~(c), each group forms a separate connected component of the true graph whenever $c_3(y)$ and $c_4(y)$ are nonzero. Because every $2\times2$ block is diagonal, the coefficients of the two modes are uncorrelated given $Y=y$, and the precision matrix of each mode has nonzero off-diagonal entries exactly at the red blocks. The two modes therefore share the edge support of the true graph, as noted in Section~\ref{sec:studies} of the main paper. Figure~\ref{fig:simu-heatmap} shows the edge sets estimated in an example run of the hub design under the linear trend, referred to in Section~\ref{sec:studies} of the main paper.

We next give more detail on the results in Figure~\ref{fig:simu-accuracy} of the main paper. Under the linear trend with $n=1000$, accuracy also declines toward the boundary $y=1$, where the kernel weights are one-sided and the effective local sample size $n_{\mathrm{eff}}(y)$ is smaller than at interior points. In the example of Figure~\ref{fig:simu-heatmap}, the additional errors are false positives.

Under the jump trend, the true graph has no edges for $y<0.5$, so every error at $y\in\{0,0.2,0.4\}$ is a false positive. At $y=0.4$, the covariate kernel gives weight to replicates beyond the discontinuity, where the true graph has edges, and in the banded and hub designs the resulting false positives lower the accuracy, more for $n=4000$, with accuracy $0.92$ and $0.91$, respectively, than for $n\le2000$, with accuracy between $0.93$ and $0.96$. Under the bandwidth conditions of Section~\ref{sec:theory} of the main paper, this weight would vanish as $n\to\infty$, but the median-heuristic bandwidth stays bounded away from zero, so the smoothing bias does not decrease with $n$ while the variance does, and the spurious dependence is detected more often in larger samples. At $y=0.6$, the dependence remains detectable although the kernel also gives weight to replicates below the discontinuity, and accuracy is at least $0.99$ for $n\ge2000$ in all three designs. The complete design shows no decrease at $y=0.4$, whereas the hub design also loses accuracy at $y=1$ ($0.92$ for $n=4000$).

\FloatBarrier

%%%%%%%%%%%%%%%%%%%%%%%%%%%%%%%%%%%%%%%%%%%%%%%%%%%%%%%%%%%%%%%%%%%%%%%%%%%%%%
\section{Additional Results for the Spike Train Analysis}
\label{sec:supp-figs}

In this section, we first describe the data, the neuron selection and the covariate bandwidth of the spike train analysis of Section~\ref{sec:realdata} of the main paper, and report the number of replicates behind the estimated graphs. We then present additional results: the estimated graphs of all six mice, the overlap of the estimated edge sets across weeks and behavioral strata, the composition of the edge sets by brain region, and the estimated graphs of the WT mice in the resting stratum. We write HIP for the hippocampus and EHC for the entorhinal cortex. As in the main paper, each mouse has $p=100$ neurons, $50$ in each region.

\subsection{Data, neuron selection and covariate bandwidth}
\label{subsec:supp-preprocessing}

\begin{figure}[h!]
\centering
\includegraphics[width=0.62\textwidth]{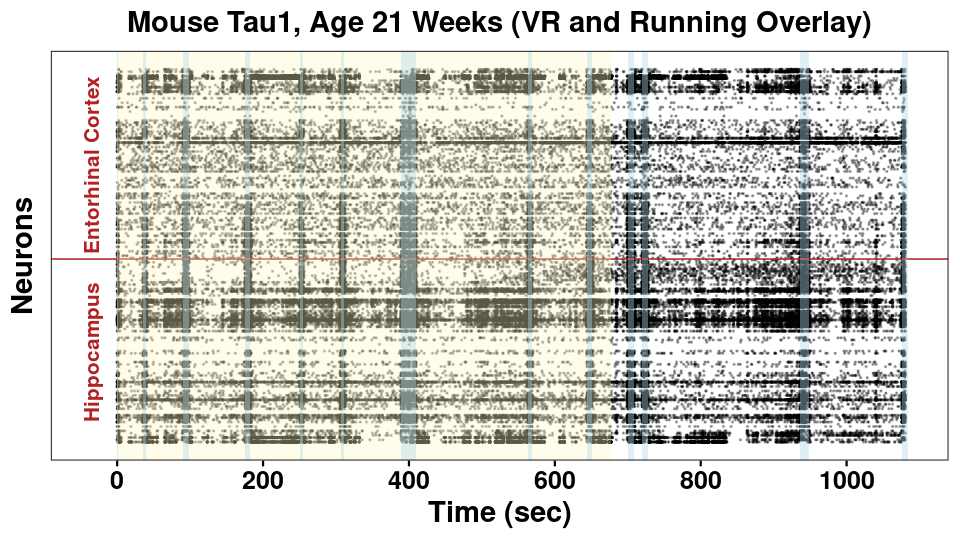}
\caption{Spike trains of the ThyTau22 mouse Tau1 at $21$ weeks of age over a single $15$-minute recording session, with one row of spikes per neuron and neurons from the same electrode adjacent. The red line separates the $169$ neurons into hippocampal and entorhinal cortex neurons. Yellow and blue shading mark the periods when the virtual reality environment is on and when the mouse is running, respectively.}
\label{fig:spiketrain-example}
\end{figure}

Figure~\ref{fig:spiketrain-example} shows a representative recording session.

The $10$-second window length of Section~\ref{sec:realdata} of the main paper balances the number of replicates against the information within each replicate. For each neuron, replicates with fewer than $5$ spikes are excluded from its first- and second-moment calculations. Two neurons are compatible if they share at least one replicate in which both have at least $5$ spikes, so that their second-order moments can be estimated. We start from the $75$ neurons per brain region with the largest spike counts over the whole recording. Within each behavioral state, we retain the largest set of these neurons in which every pair is compatible, and we keep the neurons retained in both states, so that the graphs of the two states are defined on the same neurons. For comparability across mice, we then select the $50$ kept neurons per brain region with the largest spike counts over the replicates of the two behavioral states, which yields $p=100$ neurons per mouse.

The common covariate bandwidth $h_Y=1/\sqrt{0.002}\approx22.4$ weeks was chosen from the range of about $2$ to $71$ weeks. With this bandwidth, a session $10$ weeks from the query week receives about $90\%$ of the weight of a session in the query week, so each estimated graph borrows strength from the whole recording period. The number of observed weeks differs across mice, so a rule-of-thumb choice would smooth each mouse's data to a different degree, whereas a common bandwidth keeps the estimated graphs comparable between mice. The caveats on data-driven tuning in Section~\ref{subsec:bandwidth} apply.

\begin{table}[t!]
\centering
\spacingset{1}\small
\setlength{\tabcolsep}{5pt}
\renewcommand{\arraystretch}{1.15}
\begin{tabular}{|c|rrr|rrr||rrr|rrr|}
\hline
\multirow{3}{*}{\textbf{Week}} & \multicolumn{6}{c||}{\textbf{Tau}} & \multicolumn{6}{c|}{\textbf{WT}} \\
\cline{2-13}
 & \multicolumn{3}{c|}{\textbf{Rest}} & \multicolumn{3}{c||}{\textbf{Run}} & \multicolumn{3}{c|}{\textbf{Rest}} & \multicolumn{3}{c|}{\textbf{Run}} \\
 & \textbf{1} & \textbf{2} & \textbf{3} & \textbf{1} & \textbf{2} & \textbf{3} & \textbf{1} & \textbf{2} & \textbf{3} & \textbf{1} & \textbf{2} & \textbf{3} \\
\hline
\textbf{17} & 43 & 43 & -- & 11 & 5 & -- & 7 & -- & 11 & 7 & -- & 10 \\
\textbf{18} & 63 & 35 & 12 & 9 & 2 & 16 & 17 & 1 & 5 & 4 & 37 & 23 \\
\textbf{19} & 78 & 47 & 4 & 2 & 1 & 56 & 14 & 0 & 5 & 38 & 95 & 38 \\
\textbf{20} & 76 & 41 & 14 & 0 & 1 & 24 & 13 & 1 & 2 & 36 & 68 & 36 \\
\textbf{21} & 53 & 41 & 9 & 1 & 0 & 24 & 1 & 5 & 5 & 34 & 17 & 22 \\
\textbf{22} & 55 & 38 & 18 & 5 & 12 & 9 & 6 & 4 & 3 & 36 & 23 & 20 \\
\textbf{23} & 31 & 31 & 14 & 8 & 3 & 8 & 2 & 2 & 8 & 23 & 33 & 28 \\
\textbf{24} & 32 & 13 & 12 & 8 & 9 & 14 & 16 & 11 & 0 & 18 & 23 & 38 \\
\textbf{25} & 18 & 57 & 21 & 7 & 0 & 7 & 9 & 20 & 6 & 25 & 7 & 21 \\
\textbf{26} & 22 & 44 & 9 & 1 & 0 & 27 & 17 & 4 & 6 & 21 & 25 & 37 \\
\textbf{27} & 34 & 11 & 24 & 1 & 2 & 14 & 19 & 9 & -- & 7 & 20 & -- \\
\textbf{28} & 0 & 12 & 43 & 63 & 22 & 2 & 26 & 11 & 25 & 15 & 23 & 5 \\
\textbf{29} & 0 & 21 & 14 & 26 & 4 & 8 & -- & -- & 17 & -- & -- & 22 \\
\textbf{31} & 10 & 10 & 12 & 15 & 18 & 22 & -- & -- & 19 & -- & -- & 10 \\
\textbf{33} & 7 & 10 & 11 & 29 & 9 & 16 & -- & -- & 4 & -- & -- & 40 \\
\textbf{35} & 35 & 27 & 37 & 1 & 0 & 2 & -- & -- & 8 & -- & -- & 5 \\
\textbf{38} & 35 & 22 & 10 & 2 & 2 & 3 & -- & -- & 24 & -- & -- & 0 \\
\hline
\textbf{Total} & 592 & 503 & 264 & 189 & 90 & 252 & 147 & 68 & 148 & 264 & 371 & 355 \\
\hline
\end{tabular}
\caption{Number of replicates used for estimation for each mouse, recorded week and behavioral state (Rest, Run), after the preprocessing of Section~\ref{sec:realdata} of the main paper. Columns 1--3 are Tau1--Tau3 under Tau and WT1--WT3 under WT. A dash marks a week without a session of the mouse. No mouse was recorded at weeks $30$, $32$, $34$, $36$, and $37$.}
\label{tab:replicates}
\end{table}

Table~\ref{tab:replicates} reports the number of replicates that enter estimation for each mouse, week and behavioral state. The counts vary widely across weeks and strata, from none to $95$. Running replicates are scarce for Tau2, with $90$ in total and at most $22$ in any week, and for Tau1 outside weeks $28$--$33$, whereas resting replicates are scarce for WT2 and WT3. At a week with few or no replicates in a stratum, including the weeks without a session, the estimated graph rests mostly on the replicates of other weeks, which receive substantial weight under the covariate bandwidth of Section~\ref{sec:realdata} of the main paper.

\FloatBarrier
\subsection{Additional results}
\label{subsec:supp-results}

\begin{figure}[t!]
\centering
\begin{subfigure}{\textwidth}
        \centering
        \includegraphics[width=0.95\linewidth]{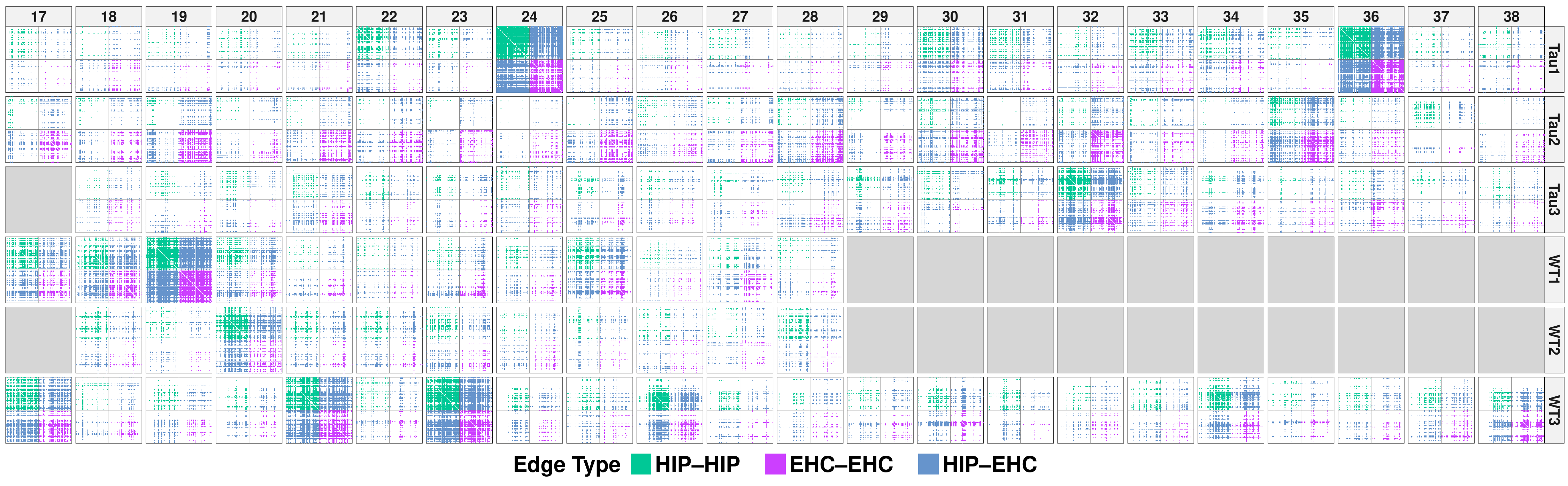}
        \caption{}
        \label{fig:supp-A2-resting}
\end{subfigure}

\bigskip

\begin{subfigure}{\textwidth}
        \centering
        \includegraphics[width=0.95\linewidth]{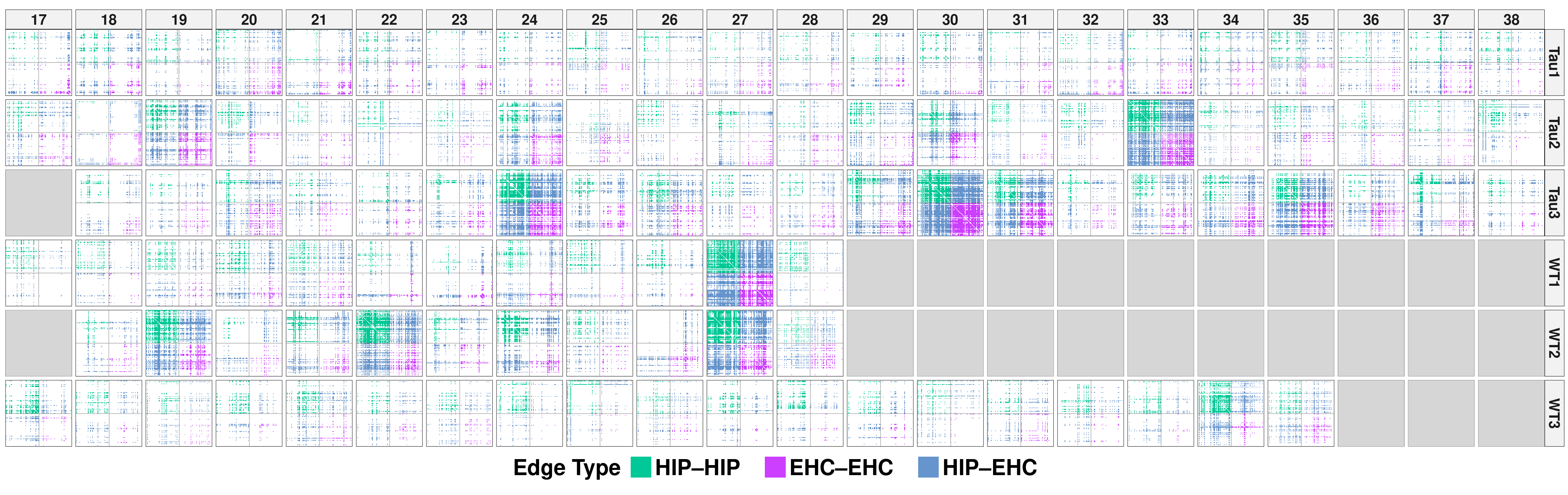}
        \caption{}
        \label{fig:supp-A2-running}
\end{subfigure}
\caption{Estimated adjacency matrices for all six mice (rows) across weeks of age (columns), in the resting stratum (a) and the running stratum (b). In each matrix, the HIP neurons precede the EHC neurons, and gray lines separate the two regions. Colors distinguish HIP-HIP (teal), EHC-EHC (purple), and cross-regional HIP-EHC (periwinkle) edges. Gray panels indicate weeks for which the mouse had insufficient spike train data to support estimation.}
\label{fig:supp-A2}
\end{figure}

\begin{figure}[t!]
\centering
\includegraphics[width=0.7\textwidth]{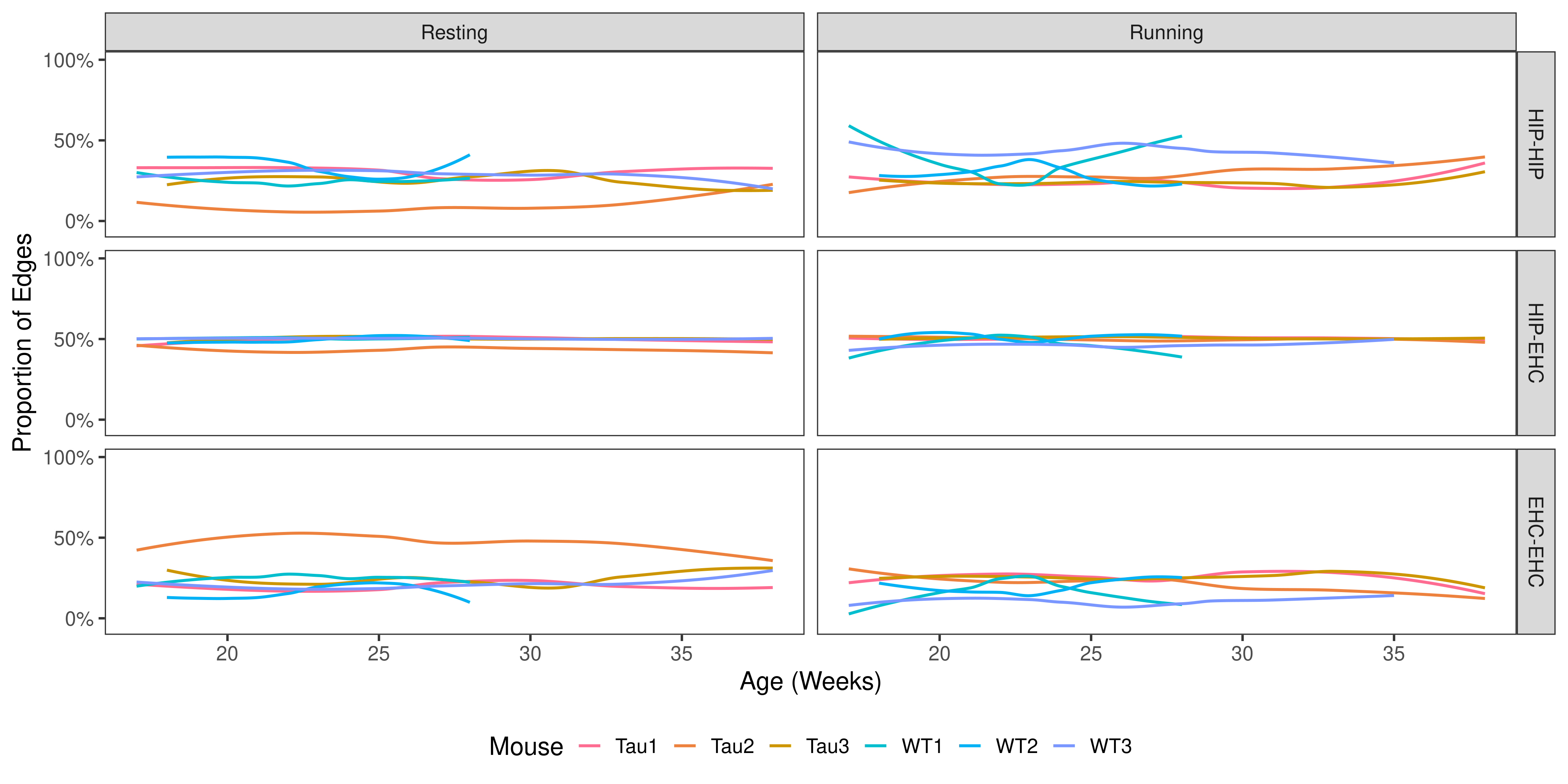}
\caption{Proportions of estimated edges of the three region-pair types, HIP-HIP, HIP-EHC, and EHC-EHC (rows), in the resting and running strata (columns), shown as LOESS-smoothed trajectories across weeks of age for each mouse. Tau mice are shown in warm colors and WT mice in cool colors.}
\label{fig:regional-proportion}
\end{figure}

Figure~\ref{fig:supp-A2} extends Figure~\ref{fig:tau2-strata} of the main paper, which shows mouse Tau2 over weeks $26$--$33$, to all six mice and all observed weeks. In every mouse and stratum, the estimated graphs change from week to week, and their density varies considerably, with markedly denser graphs at a few weeks, such as weeks $24$ and $36$ of Tau1 in the resting stratum and week $33$ of Tau2 in the running stratum. As discussed in Section~\ref{sec:realdata} of the main paper, edges are obtained by thresholding the estimated conditional dependence, so modest changes in the underlying estimates can produce larger changes in the edge sets. At the same week, the resting and running graphs of a mouse generally differ, as in Figure~\ref{fig:tau2-strata} of the main paper. The resting-stratum graphs of Tau2 also contain a larger share of EHC-EHC edges than those of the other mice, as quantified in Figure~\ref{fig:regional-proportion}.

\begin{figure}[t!]
\centering
\includegraphics[width=0.5\textwidth]{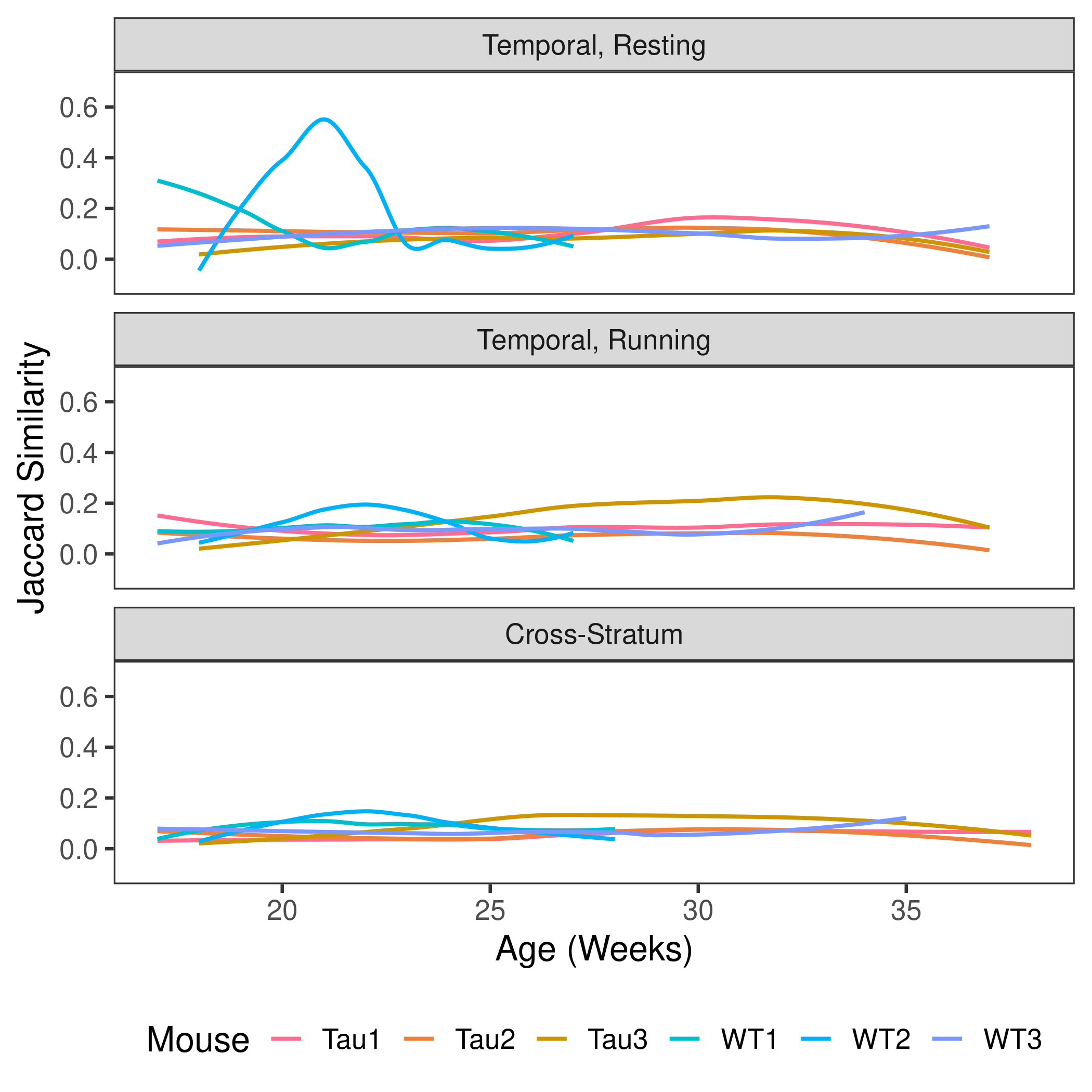}
\caption{Jaccard similarity of the estimated edge sets for each mouse, with LOESS curves fit to the per-week values. \textit{Temporal, Resting} and \textit{Temporal, Running}: similarity between the edge sets estimated at consecutive observed weeks within the resting and the running stratum, respectively. \textit{Cross-Stratum}: similarity between the resting and running edge sets estimated at the same week.}
\label{fig:jaccard}
\end{figure}

Figure~\ref{fig:jaccard} quantifies the overlap of the estimated edge sets. The Jaccard similarity of two edge sets is the number of edges they share divided by the number of edges in their union, so it equals one for identical edge sets and zero for disjoint ones. Between consecutive weeks within a stratum, the fitted similarity stays below about $0.25$ for all mice, except for WT1 and WT2 in the resting stratum before week $23$. Between the two strata at the same week, it stays below about $0.15$. Consecutive weeks therefore share a small fraction of their edges, which is the modest overlap noted in Section~\ref{sec:realdata} of the main paper, and the resting and running graphs of the same week are largely distinct.

Figure~\ref{fig:regional-proportion} shows how the estimated edges divide among the three region-pair types. With $50$ neurons in each region, $2500$ of the $4950$ neuron pairs are cross-regional and $1225$ pairs lie within each region. If every neuron pair were equally likely to be an edge, about $50\%$ of the edges would therefore be HIP-EHC edges, and about $25\%$ would be of each within-region type. The HIP-EHC proportion stays near the reference value of $50\%$ across all mice, strata, and ages, as noted in Section~\ref{sec:realdata} of the main paper, whereas the within-region proportions depart from $25\%$ in ways that vary across mice and strata. The clearest departure is Tau2 in the resting stratum, whose EHC-EHC proportion stays well above $25\%$ and whose HIP-HIP proportion stays well below it, in agreement with the denser entorhinal and sparser hippocampal connectivity of Tau2 at rest in Figure~\ref{fig:tau2-strata}. A larger EHC-EHC share and a smaller HIP-HIP share at rest also appear in WT3 and partly in WT1, but not in Tau1, Tau3 or WT2.

\begin{figure}[t!]
\centering
\includegraphics[width=0.95\textwidth]{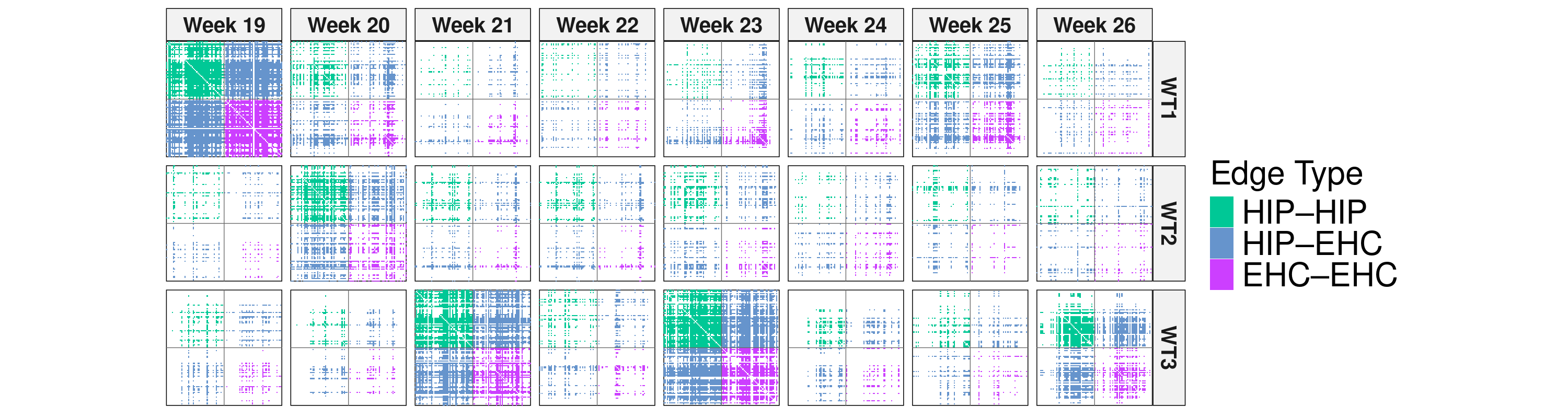}
\caption{Estimated adjacency matrices for the three WT mice (rows) over weeks $19$--$26$ of age (columns) in the resting stratum. Colors distinguish HIP-HIP (teal), EHC-EHC (purple), and HIP-EHC (periwinkle) edges, and gray lines separate the two regions.}
\label{fig:wt-adjacency-resting}
\end{figure}

Figure~\ref{fig:wt-adjacency-resting} displays the estimated graphs of the three WT mice in the resting stratum over weeks $19$--$26$. For each WT mouse, the densest graphs of the period occur in its earlier weeks, at week $19$ for WT1, week $20$ for WT2, and weeks $21$ and $23$ for WT3, and the graphs of the later weeks are mostly sparser. The dense early graphs are the ones behind the high early weekly medians of normalized degree of the WT mice in the resting stratum in Figure~\ref{fig:degree} of the main paper. The pattern is clearest for WT1 before week $21$.

%%%%%%%%%%%%%%%%%%%%%%%%%%%%%%%%%%%%%%%%%%%%%%%%%%%%%%%%%%%%%%%%%%%%%%%%%%%%%%
\setlength{\bibsep}{6pt}
\pdfbookmark[1]{References}{references}
\bibliographystyle{apa}
\bibliography{references}

\end{document}